\documentclass[reprint,aps,pre,superscriptaddress,amsmath,amssymb,floatfix,longbibliography]{revtex4-2}
\usepackage{graphicx}
\newsavebox{\cfMagPanelBox}
\newsavebox{\cfChiPanelBox}

\newlength{\cfPanelGroupHeight}
\newlength{\cfFigureWidth}
\usepackage{xcolor}

\usepackage{needspace}
\usepackage[ruled,vlined]{algorithm2e}
\SetKwInput{KwIn}{Input}
\SetKwInput{KwOut}{Output}
\SetKw{KwReturn}{return}
\usepackage[colorlinks=true,
 allcolors=blue]{hyperref}


\hypersetup{pdftitle={Probing Phase Transitions from Sparse Spin Configuration Data with Categorical Flow Matching}}
\begin{document}

\title{Probing Phase Transitions from Sparse Spin Configuration Data with~Categorical~Flow~Matching}

\author{Hsuan-Yu Wu}
\email[Corresponding author\space]{jimmyhywu@gmail.com}
\affiliation{
Department of Physics,
National Tsing Hua University,
Hsinchu 30013,
Taiwan
}

\author{Daw-Wei Wang}
\affiliation{
Department of Physics,
National Tsing Hua University,
Hsinchu 30013,
Taiwan
}
\affiliation{
Center for Theory and Computation,
National Tsing Hua University,
Hsinchu 30013,
Taiwan
}
\affiliation{
Center for Quantum Technology,
National Tsing Hua University,
Hsinchu 30013,
Taiwan
}

\begin{abstract}
\leftskip=0pt\rightskip=0pt\relax
Theoretical studies of phase transitions usually assume a model Hamiltonian and compute observables numerically for
comparison with experiment, a procedure limited to small sizes for many-body systems and able to test only the
assumed model. Generative models trained directly on measured configurations offer a complementary route that does
not commit to a particular model. We test this idea using Monte Carlo snapshots of two-dimensional classical Ising and Potts
models as proxies for experimental data, training a temperature-conditioned categorical flow matching model (CatFlow)
at a single lattice size and sparsely sampled temperatures. On the sparsest Ising grid, the mean absolute relative errors
in the susceptibility-peak temperature and height are $1.08\%$ and $19.04\%$
for CatFlow, compared with $8.64\%$ and $60.65\%$ for natural cubic splines. Without retraining, a model trained at $L=32$ on a denser temperature grid also generates
configurations at other lattice sizes, capturing the main size dependence of the Ising magnetization and susceptibility
across $L=16$, $32$, and $64$. For the six systems studied, extrapolating the generated susceptibility peaks over $16 \le L \le 32$ yields transition temperatures within $2\%$ of the exact values for all tested
shift exponents in $1\le p\le2$, without specifying the universality class.
Critical exponents are less reliable: the exponent $\nu$ from generated configurations differs noticeably
from Monte Carlo estimates and does not distinguish the Potts universality classes for $q=2,3,4$, which may
reflect an intrinsic limit or the small training sizes accessible here. These results delineate where generative models
can already help connect experimental data to theoretical models, and motivate their further development for
extracting critical behavior directly from large experimental samples to identify the underlying effective model.
\end{abstract}
\maketitle
\linespread{0.955}\selectfont
\section{Introduction}\label{sec:introduction}
Theoretical studies of phase transitions usually begin with a
model Hamiltonian and compute observables numerically, on as large a system as possible, for comparison
with experiment. Such calculations can test only the assumed model, while
inferring the Hamiltonian from measurements is itself an inverse problem
\cite{Bairey2019}. Moreover, except in special cases such as
one-dimensional systems \cite{White1992}, numerical calculations for interacting
many-body systems rarely reach sizes large enough for a reliable
extrapolation to the thermodynamic limit. 

Generative models developed in recent years suggest a
complementary route. Trained directly on data, they can produce
results at parameters beyond those in the training set.
 Configuration snapshots are increasingly available in experiments. Modern imaging techniques resolve individual lattice sites, atomic states, and magnetic moments across a range of platforms \cite{Bakr2009,Mazurenko2017,Ebadi2021,Wang2006}. Because repeated snapshots record both spatial structure and fluctuations, machine learning has used them to identify phases and to distinguish competing theoretical descriptions \cite{Carrasquilla2017,Bohrdt2019,Miles2023}.
An experimental group could therefore train a generative model on
its own snapshots and use it to predict physical quantities, without
specifying the underlying model in advance and without being limited
to the system sizes accessible to simulation.

\begin{figure*}[t]
\centering
\includegraphics[width=0.80\textwidth]{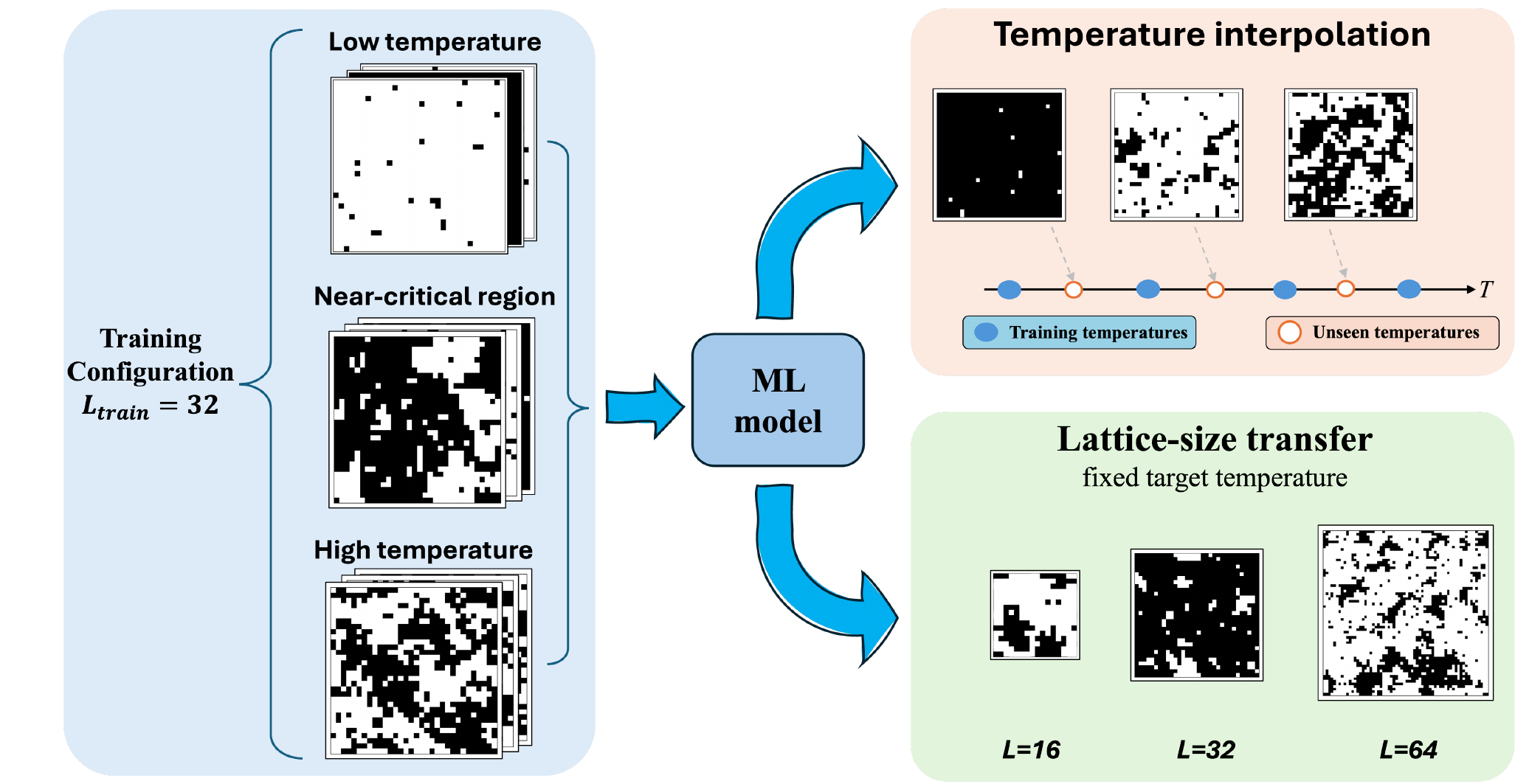}
\caption{Configuration-based data reconstruction with CatFlow.
Snapshots at a single training size, $L_{\mathrm{train}}=32$, and sampled
temperatures train a temperature-conditioned generator. The upper branch
illustrates temperature interpolation, with filled blue circles marking
training temperatures and open orange circles marking unseen temperatures.
The lower branch illustrates transfer to $L=16,32,64$ at a fixed target
temperature. Models are trained separately for different training conditions.
Within each test, the trained weights remain fixed as the target temperature or lattice size changes. Generated ensembles are then used to evaluate magnetization,
fluctuations, and transition information. Black and white denote the two
Ising states.}
\label{fig:catflow-overview}
\end{figure*}

For spin systems, many ingredients of this route already exist.
Generative models can learn equilibrium spin distributions and reconstruct
thermodynamic observables \cite{Torlai2016,LeeIsing2024}.
Averages such as energy and magnetization are reproduced well, whereas
the low-temperature specific heat and the critical correlations are
not \cite{LeeIsing2024}.
Temperature-conditioned networks sample across transitions
\cite{Singh2021} and can incorporate energy and correlation constraints during
training \cite{Kumar2025}. Inverse renormalization generates larger spin
configurations \cite{Efthymiou2019,Rancon2026} and reconstructs correlations
across scales \cite{ShiinaInverse2021}, from which critical behavior at sizes beyond those simulated can be
estimated. Flow matching has also enabled
sampling across temperatures and sizes \cite{Tuo2025,LeeWang2026}.
Tuo et al.~\cite{Tuo2025} found that unguided size transfer
deteriorated at low temperatures. Guidance conditioned on energy and
magnetization extended its applicability, except near criticality.
For the XY model, Lee and Wang~\cite{LeeWang2026} captured qualitative
features of the BKT transition from four training temperatures.
Size extrapolation used a dense temperature grid, with increasing
deviations at larger sizes.
However, these studies primarily use generative models as samplers for a known model, whose configurations can be checked or refined against the Hamiltonian.
Some methods use energies during training~\cite{Kumar2025,Tuo2025}
or are proposed as initializers for Monte Carlo sampling~\cite{LeeWang2026}.
It remains unclear what such generators can recover about a phase
transition when, as in experiments, the Hamiltonian is unknown and the
data cover only a few temperatures at a single size.

Here we take this question as our task: recovering transition
information from sparse configuration data alone. We use categorical flow
matching (CatFlow) \cite{Eijkelboom2024}, a variant of flow matching
\cite{Lipman2023} for categorical data, conditioned on temperature
through a U-Net classifier \cite{Ronneberger2015}.
Equilibrium Monte Carlo (MC) snapshots of two-dimensional
classical Ising and $q$-state Potts models, which span distinct
universality classes and first-order transitions, serve as proxies for measurements without
readout noise or temperature calibration errors.
We train on temperature-labeled snapshots at a few temperatures and a
single lattice size, including symmetry-related copies for some Ising
training sets. Generation requires no
Hamiltonian, configuration energies, or MC refinement. We use the trained
models in two ways: at fixed $L$, we reconstruct the susceptibility
between sampled temperatures, and at fixed $T$, we generate configurations at other lattice sizes without
retraining (Fig.~\ref{fig:catflow-overview}). Each generated ensemble
is compared with a separate MC ensemble at matched $T$ and $L$.
Since extrapolating finite-size peaks to the thermodynamic limit usually
relies on a shift law whose exponent $p$ is fixed by
the universality class of the
assumed model, we also test whether precise knowledge
of $p$ is needed to locate the transition, and we assess critical
exponents separately from transition temperatures.

On the sparsest Ising grid, CatFlow recovers the
susceptibility peak position and height more accurately than a
natural cubic spline. Across $L = 16, 32, 64$, a separate model
trained at $L = 32$ on a denser temperature grid captures
the main trends in magnetization and susceptibility without
retraining. Extrapolating the CatFlow peaks at $L = 16$--$32$
over the common range $1\le p\le2$ without specifying the universality class
gives transition temperatures within $1.97\%$ of the exact values for
Ising and Potts $q=2$--$6$ (Appendix~\ref{app:dm-fss}); with
each model's theoretical shift law the errors are within $1.54\%$.

Critical exponents are less reliable: CatFlow
estimates of $\nu$ deviate noticeably from MC and do not
distinguish the Potts universality classes for $q = 2, 3, 4$.
These results suggest that generative models trained on
experimental snapshots can already help map the boundaries of a phase
diagram, while resolving critical correlations and identifying the
underlying effective model will require further development.

The rest of this paper is organized as follows.
Section~\ref{sec:methods} describes the generative method, the observables computed
from snapshots, and the test data. Section~\ref{sec:results} examines temperature
interpolation at fixed size. Section~\ref{sec:size-results} tests size
transfer at matched temperatures and extrapolates the bulk transition
temperature, and Sec.~\ref{sec:fluct-results} examines the fluctuations and
critical exponents that size transfer does not preserve. Section~\ref{sec:discussion} discusses the experimental
implications of each test, and Sec.~\ref{sec:conclusion} summarizes
the findings. The appendices give implementation details, additional
diagnostics, and scaling fits.
\vspace{-0.28cm}
\section{Models, data, and methods}\label{sec:methods}\vspace{-0.21cm}

We first describe the generative method
(Sec.~\ref{back:catflow-theory}) and the observables computed from
snapshots (Sec.~\ref{sec:observables}), neither of which refers to a
Hamiltonian. The model systems enter only through the test data
(Sec.~\ref{back:training-data}), and Sec.~\ref{sec:metrics} defines how
CatFlow is compared with them.

\subsection{Temperature-conditioned categorical~flow~matching}
\phantomsection\label{back:catflow-theory}\label{back:implementation}
Flow matching learns a vector field that transports a simple prior
to the data distribution and is trained by regression, without
simulating the dynamics \cite{Lipman2023}. Because spins are discrete,
we use CatFlow, which keeps a continuous flow but predicts the category
probabilities at each site and is trained with a classification loss
\cite{Eijkelboom2024}. With temperature as a conditioning input and a
size-independent convolutional network, one trained model can generate
both other temperatures and other lattice sizes.
Because the model learns the distribution of configurations rather than
the values of selected observables, any quantity that can be computed
from a snapshot, such as magnetization moments, histograms, or
correlation functions, can be evaluated afterwards on the generated
ensemble without retraining. Each sample is obtained by integrating an
ordinary differential equation from independent Gaussian noise, so
successive samples carry no Markov-chain autocorrelation, and no
critical slowing down arises near the transition.

A configuration is represented as a one-hot endpoint $x_1$, with
$x_{1,i,k}=1$ if site $i$ is in category $k$ and zero otherwise (two
categories for Ising, $q$ for Potts).
With Gaussian prior noise $x_0$, training samples the linear path
$x_t=(1-t)x_0+tx_1$ and predicts endpoint category probabilities
$\mu^\theta_{t,i,k}(x_t,T)$. Along this path the conditional velocity
is $(x_1-x)/(1-t)$, which is affine in the endpoint. The velocity field
that transports the whole ensemble is its average over the endpoints
compatible with the current state, and therefore requires only the
conditional mean $\mathbb E[x_1\mid x_t,T]$. For one-hot endpoints this
mean is the vector of category probabilities, so the velocity can be
computed from a site-wise classifier \cite{Eijkelboom2024}. Flow time $t\in[0,1]$ and physical temperature
$T$ are separate conditioning variables. The generative dynamics are
\begin{align}
\frac{d x_t}{dt}&=v_t^\theta(x_t,T),\qquad x_0\sim\mathcal N(0,I),
\label{eq:catflow-main-ode}\\
v_t^\theta(x,T)&=\frac{\mu_t^\theta(x,T)-x}{1-t},\qquad t<1.
\label{eq:catflow-main-field}
\end{align}
The model is trained with site-wise cross entropy,
\begin{equation}
\mathcal L(\theta)=-\mathbb E\left[\sum_{i,k}x_{1,i,k}
\ln\mu^\theta_{t,i,k}(x_t,T)\right].\label{eq:catflow-main-loss}
\end{equation}
Thus the training targets are the observed endpoint categories rather
than configuration energies \cite{Lipman2023,Eijkelboom2024}.
The loss is minimized when each $\mu^\theta_{t,i}$ equals the true
conditional probability of the endpoint category given the entire
intermediate state, in which case Eq.~\eqref{eq:catflow-main-field}
reproduces the exact transport field. The categories at different sites
are predicted independently only given the full state $x_t$; because
each prediction depends on the whole state, the coupled dynamics of
Eq.~\eqref{eq:catflow-main-ode} build up correlations between sites, and
the generated configurations need not factorize.

The endpoint classifier is a temperature-conditioned U-Net with circular
convolutions, skip connections, and bottleneck spatial attention
\cite{Ronneberger2015,Vaswani2017}. It processes the lattice at
three resolutions, $L$, $L/2$, and $L/4$, so that local convolutions
at the coarser levels reach longer distances, while attention at the
bottleneck couples all coarse-grained positions. We encode flow time and
temperature separately using sinusoidal embeddings and multilayer
perceptrons. The combined conditioning vector modulates each residual
block through channel-wise scales, shifts, and gates. Temperature thus enters as a
continuous label, and generation at an untrained temperature relies on
the learned dependence of the classifier on this label. Periodic
boundary conditions are imposed by the circular padding. The same weights operate on different
lattice dimensions divisible by four, because every convolution
acts locally with shared weights. Temperature interpolation changes
$T$; size transfer changes the spatial dimensions. At inference we
integrate Eq.~\eqref{eq:catflow-main-ode} from $t=0$ to $1$ with ten
steps of a third-order Heun scheme, regularizing the denominator in
Eq.~\eqref{eq:catflow-main-field} as $1-t+\epsilon$ with
$\epsilon=0.005$. At $t=1$, we decode each site by selecting the
largest component of its final ODE state. No MC refinement is applied. The numerical field,
integration procedure, architecture, and training settings are given in
Appendix~\ref{app:implementation}; Appendix~\ref{app:catflow-theory}
derives the flow construction and its correlated outputs.

\subsection{Observables from configuration snapshots}\label{sec:observables}\vspace{-0.24cm}
\begingroup\setlength{\abovedisplayskip}{3.5pt plus 1pt minus 1pt}\setlength{\belowdisplayskip}{3.5pt plus 1pt minus 1pt}
All observables below are computed from configurations and
temperatures alone, as they would be from experimental snapshots; no
energy estimator enters the analysis. Configurations live on an
$L\times L$ periodic square lattice ($N=L^2$), with Ising spins
$s_i=\pm1$ and Potts spins $\sigma_i\in\{0,\ldots,q-1\}$.

For Ising, $m=N^{-1}\sum_i s_i$, and we compare the absolute magnetization
$\langle|m|\rangle$ and modified susceptibility, which avoid the
vanishing of $\langle m\rangle$ in a finite system at zero field,
\begin{equation}
\chi_{|m|}(T,L)=\frac{N}{T}\left(\langle m^2\rangle-\langle|m|\rangle^2\right).
\label{eq:chi}
\end{equation}
For Potts, $m_{\mathrm P}=(qf_{\max}-1)/(q-1)$, where $f_{\max}$ is the
largest observed color fraction, and the fluctuation observable is
$N[\langle m_{\mathrm P}^2\rangle-\langle m_{\mathrm P}\rangle^2]/T$.
We use these quantities to compare curves and finite-size peak positions.
The single-size exponent analysis uses the signed-magnetization
susceptibility $\chi_{\mathrm{signed}}=N\operatorname{Var}(m)/T$.

To follow the growth of correlations, we use the second-moment
correlation length, which requires no energies and is the length probed
in scattering experiments \cite{Cooper1982,SalasSokal2000}.
 We compute the Fourier amplitude $F$ of each Ising configuration and the connected structure factor $S_c$ defined by
\begin{equation}
\begin{aligned}
F(\mathbf k)&=\sum_j s_j e^{-i\mathbf k\cdot\mathbf r_j},\\
S_c(\mathbf k)&=\frac{1}{N}\left[\langle|F(\mathbf k)|^2\rangle
-|\langle F(\mathbf k)\rangle|^2\right].
\end{aligned}
\end{equation}
At fixed $T$ and $L$, $S_c$ is the variance of $F$ across configurations divided by $N$. Since $F(0)=Nm$, $S_c(0)=T\chi_{\mathrm{signed}}$. We obtain the second-moment correlation length by comparing $S_c(0)$ with the axial average at the smallest nonzero wave number $k_{\min}=2\pi/L$,
\begin{equation}\begin{aligned}
\overline S_c(k_{\min})&=\tfrac12\big[S_c(k_{\min},0)+S_c(0,k_{\min})\big],\\
\xi_2&=\frac{1}{2\sin(\pi/L)}\sqrt{\frac{S_c(0)}{\overline S_c(k_{\min})}-1}.
\end{aligned}\label{eq:second-moment-length}
\end{equation}
This follows from the Ornstein--Zernike form
$S_c(\mathbf k)\simeq S_c(0)/(1+\xi_2^2\hat k^2)$ with lattice momentum
$\hat k=2\sin(k_{\min}/2)$.
We average $S_c(0)$ and $\overline S_c(k_{\min})$ over runs before taking
their ratio. Fitting $\xi_2(T)$ above $T_c^{\mathrm{ex}}$ at fixed $L$
gives $\nu_{\mathrm{eff}}$.
\par\endgroup\linespread{1}\selectfont

\subsection{Test systems, training data, and Monte Carlo benchmarks}\label{back:training-data}
\begin{figure*}[!t]
\centering
\makeatletter\def\fnum@figure{\figurename~\thefigure}\makeatother
\includegraphics[width=\textwidth]{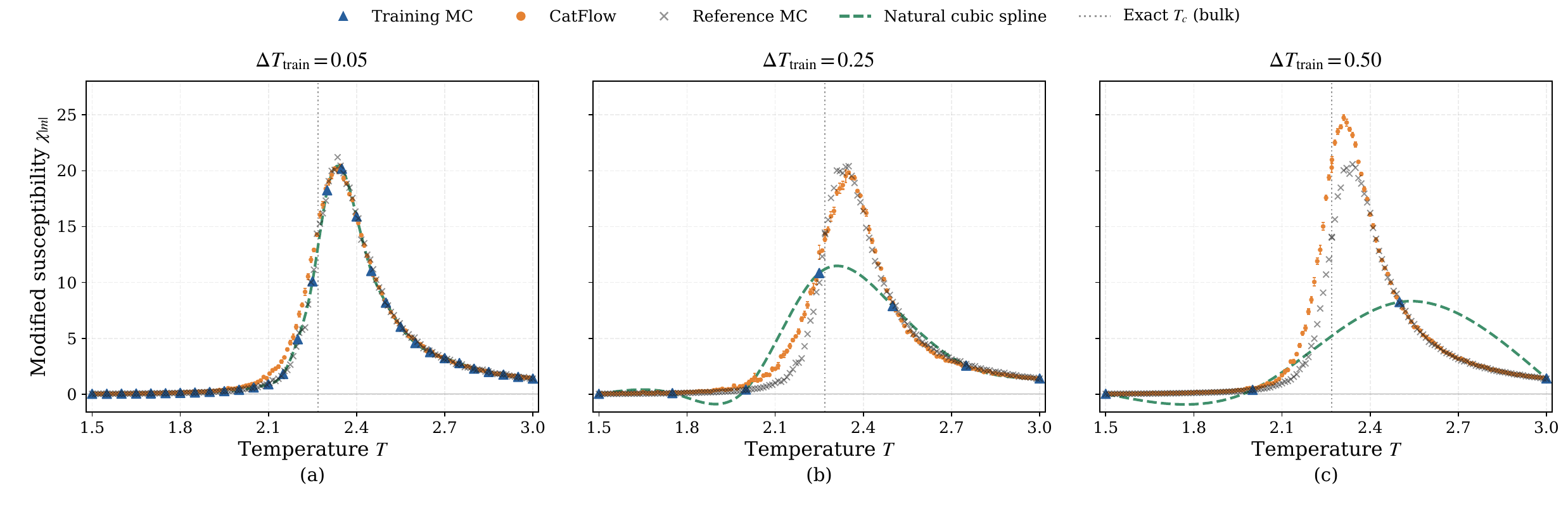}
\caption{Modified Ising susceptibility $\chi_{|m|}(T)$ at
$L=L_{\mathrm{train}}=32$. From left to right, the training-temperature
spacing increases from (a) $0.05$ to (b) $0.25$ and (c) $0.50$.
Blue triangles show the training MC means. Orange circles and error
bars give the CatFlow mean and SEM over six, four, and eight inference
runs in (a), (b), and (c), respectively. Gray crosses show the mean of
the corresponding dense MC runs in each panel. The three training sets
give 6,278, 6,650, and 6,450 mini-batches per epoch, respectively
(Table~\ref{tab:ising-augmentation}). Green dashed curves are natural cubic splines
through the training MC values, with zero second derivative at both
endpoints. The same interpolation rule is used in all panels, without
smoothing, extrapolation, or clipping of negative values. The gray
vertical dotted line marks the exact thermodynamic-limit temperature
$T_c^{\mathrm{ex}}\simeq2.269$, distinct from the finite-size MC peak.
All panels share the same axes.}
\label{fig:interpolation}
\end{figure*}

To test the procedure against known answers, we replace experimental
snapshots by MC snapshots of two two-dimensional classical
models with exactly known transition temperatures
\cite{Onsager1944,Baxter1973,Wu1982}: the Ising model and the $q$-state
Potts model, whose transition is continuous for $q\le4$ and first order
for $q=5,6$. The data are generated from the zero-field Hamiltonians~\cite{Potts1952}
\begin{equation*} H_{\mathrm{Ising}}=-J\sum_{\langle ij\rangle}s_i s_j,\qquad H_{\mathrm{Potts}}=-J\sum_{\langle ij\rangle}\delta_{\sigma_i,\sigma_j}. \end{equation*}
Each sum counts every nearest-neighbor bond once, $\delta$ is the Kronecker delta, and we set $J=k_{\mathrm B}=1$.
These Hamiltonians generate the proxy data and the references only;
CatFlow never uses them. For selected Ising training sets in Figs.~\ref{fig:interpolation}
and~\ref{fig:paired-errors}, we
exploit the spatial symmetries of the periodic square lattice
(translations, rotations, and reflections) and the global
$\mathbb{Z}_2$ spin-reversal symmetry of the zero-field ensemble.
At fixed temperature, spatial symmetries can be tested by comparing
spin correlations on symmetry-related bonds in the original snapshots.
An even distribution of the signed magnetization provides a consistency
check for global spin reversal.
The Potts models used for finite-size extrapolation, including $q=2$,
were trained without augmentation (Appendix~\ref{app:implementation-root}).

MC data play two roles: training sets stand in for experimental
snapshots, and independent MC ensembles at matched $T$ and $L$ serve as
references. The cost of these references limits the lattices to
$L\le128$ ($L_{\mathrm{train}}\le64$), far below experimental sizes, so
we test the procedure rather than its ultimate reach.

Each physical model is trained at a single
size. The temperature-reconstruction comparisons (Sec.~\ref{sec:results}) use
$L=L_{\mathrm{train}}=32$ and spacings $0.05$, $0.25$, and $0.50$;
the sparsest grid contains $T=1.5,2.0,2.5,3.0$. The sample-size
comparison (Sec.~\ref{back:matched-errors}) additionally varies spacing and uses 1,600 or 6,450 training
configurations per temperature. For the effective exponents we use
the sparse $0.50$ setting and its paired evaluation runs.

The Ising size-transfer test uses a separate model trained at
$L_{\mathrm{train}}=32$ with spacing $0.05$. We compare the 
magnetic curves at $L=16,32,64$. For the main Ising $T_c^\infty$ estimate we
use six runs at $L=16,20,24,28,32$.

For each Potts model ($q=2,\ldots,6$), we train CatFlow
at $L_{\mathrm{train}}=32$ using 24 equally spaced temperatures.
The range is $0.8$--$1.4$ for $q=2$ and $0.6$--$1.2$ for $q=3,\ldots,6$.

The main transfer and transition tests use 1,500 configurations per evaluation ensemble.
We generate the reference MC data with sublattice Metropolis updates~\cite{Metropolis1953}.
Appendix~\ref{app:sampling} gives the training sample counts, evaluation grids, and MC sampling intervals.

For each training condition, all inference runs use the same trained model and differ only in the random seed for the Gaussian initial states; reference MC runs likewise use different seeds (Appendix~\ref{app:implementation}).
Unless noted otherwise, error bars on observable curves give the
standard error of the mean (SEM) across runs.

For effective exponents, we resample entire temperature scans.
For $T_c^\infty$ in Table~\ref{tab:critical-temperature-summary}, we
omit one Ising run at a time (jackknife) and enumerate all 27 ordered
bootstrap resamples of the three Potts runs. Each resample uses
the same run indices across sizes.

\subsection{Reconstruction errors and critical properties}\label{sec:metrics}
We compare each CatFlow ensemble with MC at the same $T$ and $L$:
whole curves by their mean absolute and squared differences, and
susceptibility peaks by the errors in position and height. Transition
temperatures and exponents are extracted from both sources by identical
procedures and compared with each other and with exact results.

Let $s\in\{\mathrm{MC},\mathrm{CF}\}$ denote the data source (reference MC or CatFlow). For each matched run $r$, that is, a
CatFlow run and an MC run at the same $T$ and $L$, we compute
\begin{align}
\mathrm{MAE}_r&=\frac{1}{n_T}\sum_j|Q_{\mathrm{CF},r}(T_j)-Q_{\mathrm{MC},r}(T_j)|,\\
\mathrm{MSE}_r&=\frac{1}{n_T}\sum_j[Q_{\mathrm{CF},r}(T_j)-Q_{\mathrm{MC},r}(T_j)]^2.
\end{align}
For each training setting, we average the run-level MAE and MSE
over matched pairs, giving each pair equal weight.
For each peak quantity $X$ (temperature or height), the absolute
relative error in percent is $100|X_{\mathrm{CF},r}-X_{\mathrm{MC},r}|/
X_{\mathrm{MC},r}$. We average each error over runs at fixed training
conditions. Figure~\ref{fig:interpolation} uses a natural cubic
spline through training MC susceptibility values with zero endpoint
second derivatives \cite{deBoor2001}. For each spacing, the spline interpolates the training MC means
without smoothing. We compare both reconstructions with the same MC
reference in each run and then average the errors over runs.

\begin{figure*}[t]

 \centering
 \includegraphics[width=\textwidth]{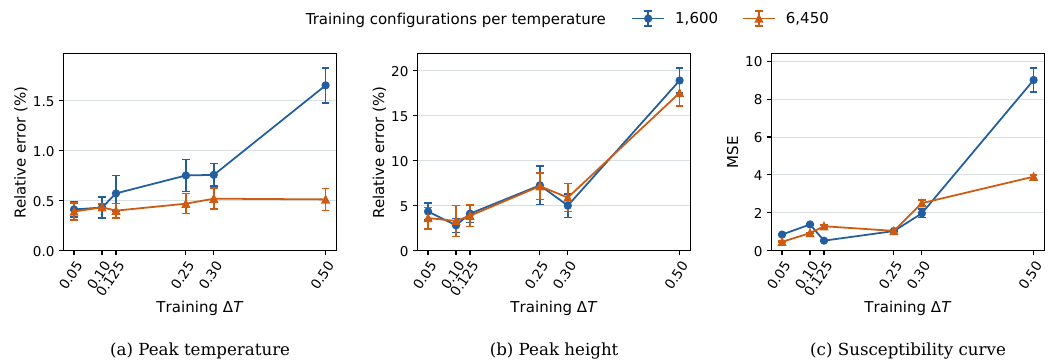}
 \caption{Errors in the reconstructed Ising susceptibility $\chi_{|m|}(T)$
 at $L=L_{\mathrm{train}}=32$ as a function of training-temperature
 spacing. Blue circles and orange triangles denote 1,600 and 6,450
 training configurations per temperature, respectively.
 Panels (a) and (b) show the absolute relative errors in peak
 temperature and peak height, each measured against the corresponding
 MC value. Both use the same 92 CatFlow--MC pairs evaluated at 72
 temperatures from $1.8$ to $2.5$. Panel (c) shows the mean
 squared error (MSE) for a separate set of 59 pairs covering 152
 temperatures from $1.5$ to $3.0$. Points and error bars give the mean and SEM of the
 errors across matched CatFlow--MC run pairs at each setting.
 The seed varies between runs.}
 \label{fig:paired-errors}
\end{figure*}

To locate a peak, we fit a quadratic through the grid maximum and its two neighbors.
For Figs.~\ref{fig:interpolation} and~\ref{fig:paired-errors}, we
locate the peak of each curve separately at the fitted vertex. We write
$T_\chi^*(L)$ for a finite-size peak temperature and $T_c^\infty$ for the extrapolated intercept.
\phantomsection\label{back:effective}
At $L=32$ we fit the logarithms of absolute magnetization, signed
susceptibility, and $\xi_2$ [Eq.~\eqref{eq:second-moment-length}] against $\ln|t|$, where
$t=(T-T_c^{\mathrm{ex}})/T_c^{\mathrm{ex}}$. The slopes over
$0.04\le|t|\le0.15$ give the effective exponents after accounting for
the sign of each power. Appendix~\ref{app:effective} describes the
paired temperature selection and bootstrap analysis.

\phantomsection\label{back:transfer-method}For size transfer we hold the model weights fixed and compare each
generated ensemble with MC at the same size and temperature. We examine
magnetic curves and the distribution of signed magnetization.
Appendix~\ref{app:observables} gives the distributional comparison,
Binder cumulants, and real-space correlations.

To extrapolate to the thermodynamic limit, for each source we fit the peak temperatures to
\begin{align}
T_{\chi,s}^*(L)&=T_{c,s}^\infty+a_s X(L),\label{eq:peak-shift-fit}\\
X(L)&=\begin{cases}
L^{-p_{\mathrm{th}}}(\ln L)^{3/4},&q=4\text{ Potts},\\
L^{-p_{\mathrm{th}}},&\text{otherwise}.
\end{cases}\label{eq:shift}
\end{align}
The fixed shift power $p_{\mathrm{th}}$ is 1 for Ising, $1,6/5,3/2$
for Potts $q=2,3,4$, respectively, and 2 for $q=5,6$
\cite{FisherBarber1972,SalasSokal1997,Challa1986}.
Because these powers presuppose the universality class, we also
refit the CatFlow peaks using $X(L)=L^{-p}$ for all six systems, focusing on the common range
$1\le p\le2$ (Sec.~\ref{sec:tc-results}).
We fit $T_{c,s}^\infty$ and $a_s$ at $L=16,20,24,28,32$.
For Ising we average per-run peak temperatures. For Potts we find the
peak of the mean curve.
We omit $s$ when the source is clear from the context.

The reference transition temperatures are
$T_{c,\mathrm I}^{\mathrm{ex}}=2/\ln(1+\sqrt2)$ and
$T_{c,\mathrm P}^{\mathrm{ex}}=1/\ln(1+\sqrt q)$
\cite{Onsager1944,Baxter1973,Wu1982}.
Relative deviations are $100|Q-Q_{\mathrm{ref}}|/|Q_{\mathrm{ref}}|$.
We compare CatFlow with matched MC to assess reconstruction and with exact values to assess the final estimate.

\section{\texorpdfstring{Results I: Temperature interpolation at fixed lattice size}{Results I: Temperature interpolation at fixed lattice size}}\label{sec:results}

This section asks how much of the temperature dependence CatFlow
can recover from a few sampled temperatures, following the upper branch
of Fig.~\ref{fig:catflow-overview} with
$L=L_{\mathrm{train}}=32$ throughout. We first locate the susceptibility
peak, comparing CatFlow with direct interpolation of the training
data (Sec.~\ref{sec:fixed}), then examine how the temperature
spacing and number of training configurations affect the reconstructed
curve (Sec.~\ref{back:matched-errors}), and finally test whether the scan yields
reliable effective exponents (Sec.~\ref{sec:single-size}).

\subsection{Susceptibility reconstruction from sparse~temperature~samples}
\label{sec:fixed}\label{back:interpolation-result}
We first ask whether CatFlow can locate the susceptibility peak when the
training temperatures miss it. CatFlow's advantage over a natural cubic spline is largest when the sampled
temperatures miss the susceptibility peak. Figure~\ref{fig:interpolation}
compares both reconstructions at $L=32$ for three training spacings, from
dense (a) to sparse (c). The spline uses only the training MC
susceptibility values.

At spacing $0.50$ [Fig.~\ref{fig:interpolation}(c)], the mean
CatFlow curve peaks near $T=2.31$, between training temperatures $2.0$
and $2.5$. The spline gives a broader, lower peak near $T=2.54$.
The mean peak-temperature errors are $1.08\%$ for CatFlow and $8.64\%$
for the spline. The corresponding peak-height errors are $19.04\%$
and $60.65\%$. The respective full-curve MAE values are $0.843$ and
$2.707$, and the MSE values are $3.903$ and $18.952$.

At spacing $0.25$ [Fig.~\ref{fig:interpolation}(b)], the spline
passes through all seven training points but underestimates the peak
between them. The mean peak-temperature errors are $0.53\%$ for CatFlow
and $1.23\%$ for the spline. The corresponding peak-height errors are
$3.47\%$ and $45.06\%$.

At spacing $0.05$ [Fig.~\ref{fig:interpolation}(a)], the spline locates the peak more
accurately than CatFlow ($0.08\%$ versus $0.37\%$),
although CatFlow still gives the smaller peak-height error.
Thus the benefit of learning from configurations depends on
how well the sampled temperatures resolve the peak.

\subsection{Effects of temperature spacing and sample size}
\label{back:matched-errors}

Figure~\ref{fig:interpolation} uses one training set per spacing. Figure~\ref{fig:paired-errors} compares matched CatFlow and MC runs at
$L=32$ for two sample sizes and six temperature spacings. Sample sizes count
the original MC configurations per temperature. We adjusted the augmentation factor to target
roughly 6,000--7,000 mini-batches per epoch. Table~\ref{tab:ising-augmentation} in Appendix~\ref{app:sampling}
lists the training sets for both figures. Panels (b) and (c) of
Fig.~\ref{fig:interpolation} use the same full-range runs as
Fig.~\ref{fig:paired-errors}(c).
The peak errors in Fig.~\ref{fig:paired-errors}(a,b) use a separate set
of runs over $1.8\le T\le2.5$. At the widest
spacing, $\Delta T_{\mathrm{train}}=0.50$, the mean peak-temperature
errors are $1.65\%$ and $0.51\%$ for 1,600 and 6,450 configurations per
temperature, respectively. The corresponding peak-height errors are
$18.9\%$ and $17.5\%$. Thus the larger ensemble locates the
peak to within $1\%$ on average even though a substantial discrepancy
in fluctuation amplitude remains.

At this spacing, the full-curve MSE falls from $9.01$ to
$3.90$. For the same pairs, the MAE decreases from $1.26$ to
$0.84$ (Appendix~\ref{app:matched},
Fig.~\ref{fig:matched-observable-curve-errors}(c)). At spacing
$0.125$, the peak-temperature error falls from $0.57\%$ to
$0.40\%$, yet the MSE rises from $0.52$ to $1.28$. Thus
improved peak localization need not improve the full curve.

\begin{figure*}[t]
\centering
\setlength{\cfFigureWidth}{\textwidth}
\sbox{\cfMagPanelBox}{\begin{minipage}[b]{0.37\cfFigureWidth}
 \centering\vspace*{0.000228330\cfFigureWidth}
 \includegraphics[height=0.282425330\cfFigureWidth]{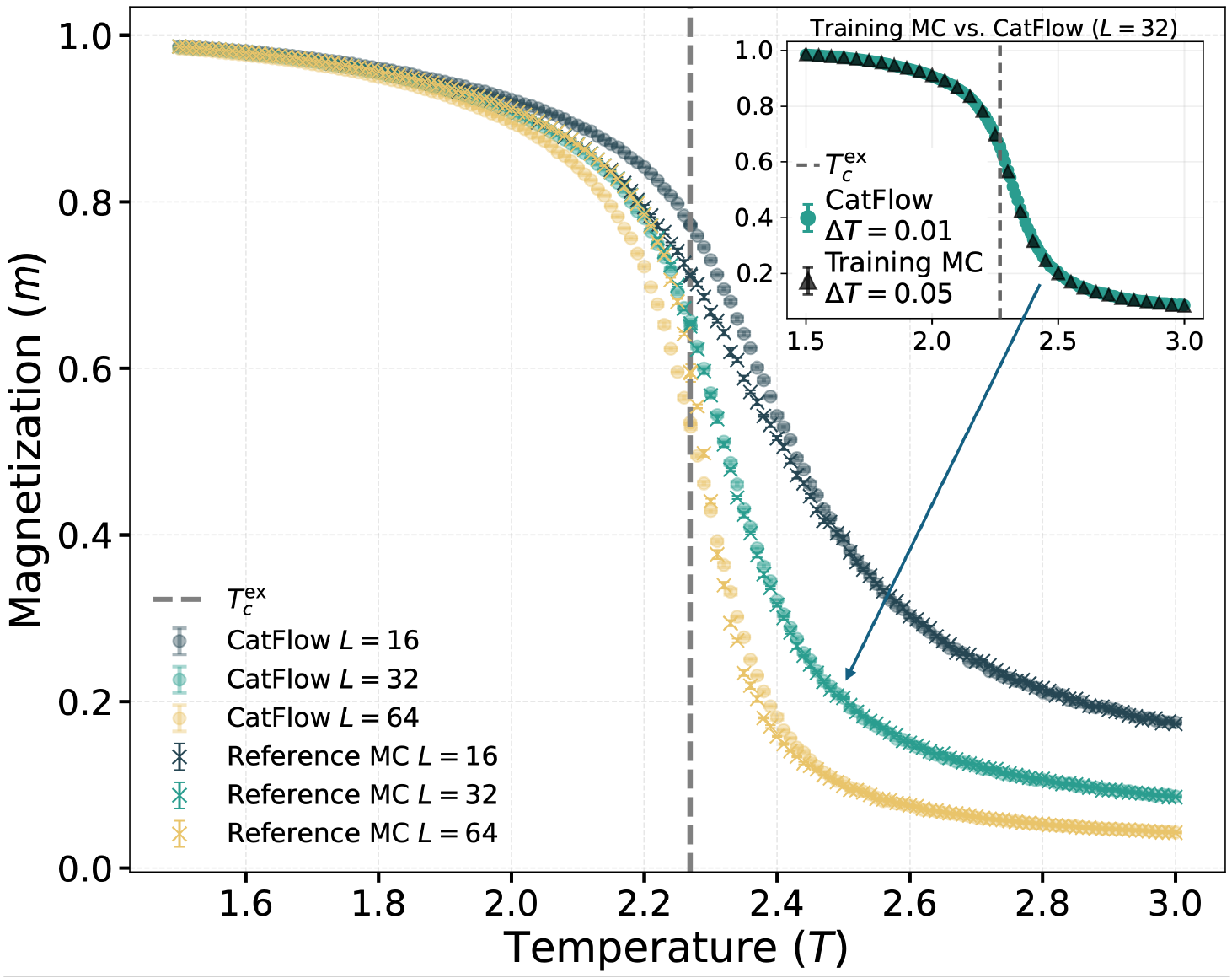}\par
 \vspace*{0.005048376\cfFigureWidth}
 {\small\strut (a) Absolute magnetization\par}
\end{minipage}}
\sbox{\cfChiPanelBox}{\begin{minipage}[b]{0.37\cfFigureWidth}
 \centering\vspace*{0.000000000\cfFigureWidth}
 \includegraphics[height=0.287702036\cfFigureWidth]{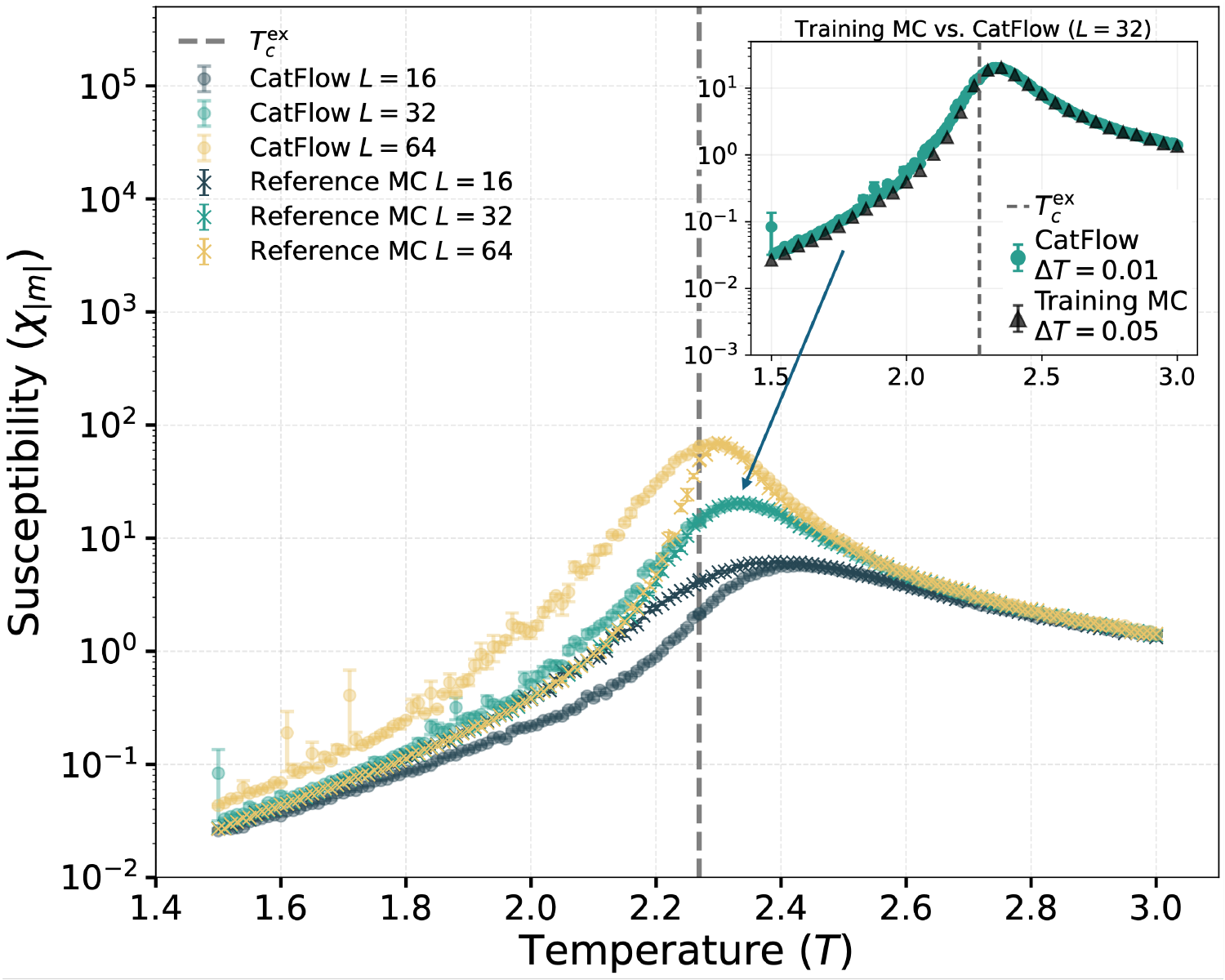}\par
 \vspace*{0.000000000\cfFigureWidth}
 {\small\strut (b) Modified susceptibility\par}
\end{minipage}}
\setlength{\cfPanelGroupHeight}{\dimexpr\ht\cfMagPanelBox+\dp\cfMagPanelBox\relax}
\usebox{\cfMagPanelBox}\hfill
\usebox{\cfChiPanelBox}\hfill
\begin{minipage}[b][\cfPanelGroupHeight][s]{0.24\cfFigureWidth}
 \centering
 \vspace*{-0.000257484\cfFigureWidth}
 \raisebox{-3.13pt}[\height][\depth]{\includegraphics[width=\linewidth]{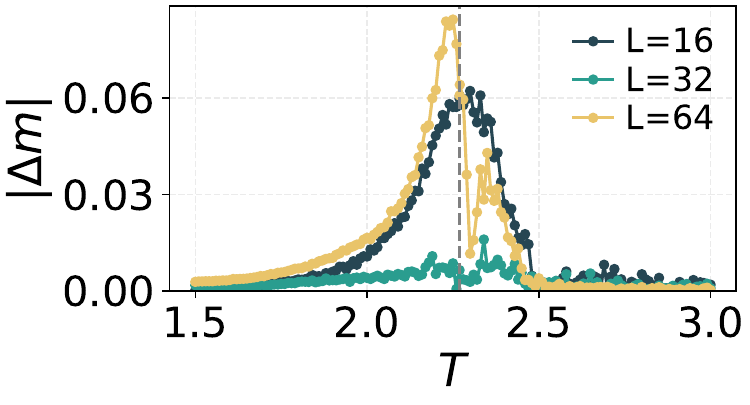}}\par
 {\small\strut (c) Absolute difference\par}
 \vfill
 \includegraphics[width=\linewidth]{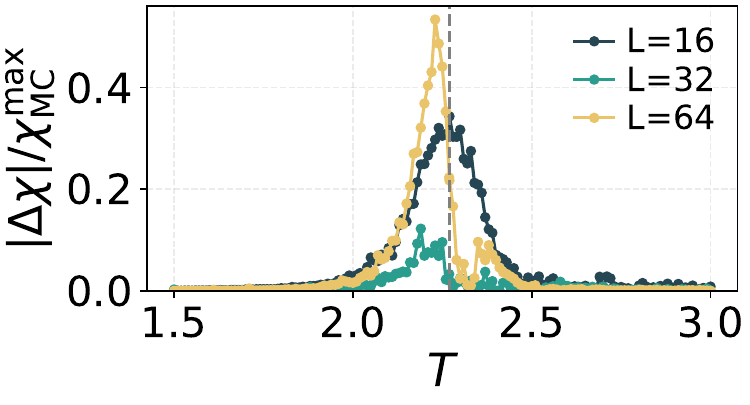}\par
 \vspace*{0.000401811\cfFigureWidth}
 {\small\strut (d) Normalized difference\par}
\end{minipage}
\caption{Ising magnetic observables and reconstruction differences for
CatFlow trained at $L_{\mathrm{train}}=32$ and evaluated at $L=16,32,64$.
(a) Mean absolute magnetization $m(T,L)=\langle|m|\rangle$.
(b) Modified susceptibility $\chi_{|m|}(T)$.
In (a),(b), circles and crosses show CatFlow and reference MC means
at matched sizes and temperatures. Bars give each source's SEM across
runs with different seeds. Insets compare CatFlow ($\Delta T_{\mathrm{eval}}=0.01$)
with training MC (triangles, $\Delta T_{\mathrm{train}}=0.05$) at $L=32$. (c) Absolute difference
$|\Delta m|=|m_{\mathrm{MC}}(T,L)-m_{\mathrm{CF}}(T,L)|$.
(d) Absolute susceptibility difference
$|\chi_{|m|,\mathrm{MC}}(T,L)-\chi_{|m|,\mathrm{CF}}(T,L)|$
divided by $\chi_{|m|,\mathrm{MC}}^{\max}(L)$, the maximum of the MC mean curve on that size's grid.
Panels (c),(d) join points from the same mean curves and temperature
grids as (a),(b). Colors denote $L$. Gray vertical
dashes mark $T_c^{\mathrm{ex}}$. The vertical scale is
logarithmic in (b) and linear in (c) and (d).}
\label{fig:ising-size-transfer}
\end{figure*}

\subsection{Effective critical exponents from~temperature~scans}
\label{sec:single-size}
Peak location tests only one point of the curve. A stricter test is
whether the scan reproduces the temperature dependence on either side of
the transition, which determines the effective exponents.
We next examine the temperature dependence on either side
of the transition using the sparsest Ising grid, $\Delta
T_{\mathrm{train}}=0.50$, at $L=L_{\mathrm{train}}=32$.
Table~\ref{tab:effective-main} compares the effective exponents obtained
from absolute magnetization below $T_c^{\mathrm{ex}}$ and from signed
susceptibility and second-moment correlation length [Eq.~\eqref{eq:second-moment-length}] above it, using the fits described in Sec.~\ref{sec:metrics}.
All three fits use $0.04\le|t|\le0.15$.

The CatFlow estimates differ from their MC counterparts by $6.0\%$
for $\beta_{\mathrm{eff}}$, $5.6\%$ for $\gamma_{\mathrm{eff}}$, and
$11.0\%$ for $\nu_{\mathrm{eff}}$. The magnetization exponent is
closer to theory for CatFlow than for MC in this window. Both the
susceptibility and correlation-length exponents fall below the MC
estimates. A constant rescaling changes the intercept of a logarithmic fit but leaves its slope unchanged. The slope differences thus reflect
the temperature dependence within this finite window at $L=32$ (Appendix~\ref{app:effective}, Fig.~\ref{fig:ising-fixed-size-effective}).
Together, these results show that at fixed size CatFlow locates the
transition more reliably than it reproduces fluctuation amplitudes or the
temperature dependence near criticality.
\begin{table}[tb]
\caption{Single-size effective exponents $x$ at $L=32$.
Numbers in parentheses give whole-run bootstrap standard deviations
in the last digits of each estimate. The final column gives
$100|x_{\mathrm{CF}}-x_{\mathrm{MC}}|/|x_{\mathrm{MC}}|$
(\%). See Appendix~\ref{app:effective}.}\label{tab:effective-main}
\centering\footnotesize\setlength{\tabcolsep}{4pt}
\begin{tabular}{@{}lcccc@{}}\hline\hline
Quantity&Theory&MC&CatFlow&\shortstack{CF vs MC\\error (\%)}\\\hline
$\beta_{\mathrm{eff}}$&$1/8$&$0.10477(26)$&$0.11106(28)$&6.0\\
$\gamma_{\mathrm{eff}}$&$7/4$&$1.620(69)$&$1.530(44)$&5.6\\
$\nu_{\mathrm{eff}}$&$1$&$0.902(90)$&$0.803(52)$&11.0\\\hline\hline
\end{tabular}\end{table}

\section{\texorpdfstring{Results II: Lattice-size transfer and the bulk transition temperature}{Results II: Lattice-size transfer and the bulk transition temperature}}\label{sec:size-results}
Section~\ref{sec:results} held the lattice size fixed. Here we keep
the trained weights fixed and change the lattice size, following the lower branch of Fig.~\ref{fig:catflow-overview}.
 We compare the resulting magnetization curves with MC at the same $T$
and $L$ (Sec.~\ref{sec:transfer}), then combine the temperature scans at several sizes to extrapolate the bulk transition
temperature (Sec.~\ref{sec:tc-results}). Section~\ref{sec:fluct-results} turns
to what size transfer does not preserve.

\subsection{Size dependence of magnetization~and~susceptibility}\label{sec:transfer}
Figure~\ref{fig:ising-size-transfer} compares
$L=16,32,64$ at each temperature
using a separate Ising
model trained at $L_{\mathrm{train}}=32$ with the
denser spacing $\Delta T_{\mathrm{train}}=0.05$. A
vertical slice through panels (a) and (b) shows how
halving or doubling $L$ changes the agreement with MC
relative to the training size. Panels (a) and (b) show the curves,
and panels (c) and (d) their deviations from MC.

At the training size, both curves closely follow matched MC. At $L=16$,
CatFlow gives higher magnetization and lower susceptibility in the
transition region. Under enlargement to $L=64$, magnetization is reduced,
while the susceptibility peak heights remain similar despite differences
in the surrounding curve.

Both deviations from MC are greatest near the
transition and larger at $L=16,64$ than at $L=32$
[Fig.~\ref{fig:ising-size-transfer}(c),(d)]. Both
curves closely follow MC away from this region (see
Appendix~\ref{app:matched} for matched-size errors).
Whether the positions of these peaks still carry the size dependence
needed to locate the transition is tested next.

\subsection{Extrapolating the bulk transition temperature}\label{sec:tc-results}

\begin{figure}[!tb]
\centering
\includegraphics[width=0.85\linewidth]{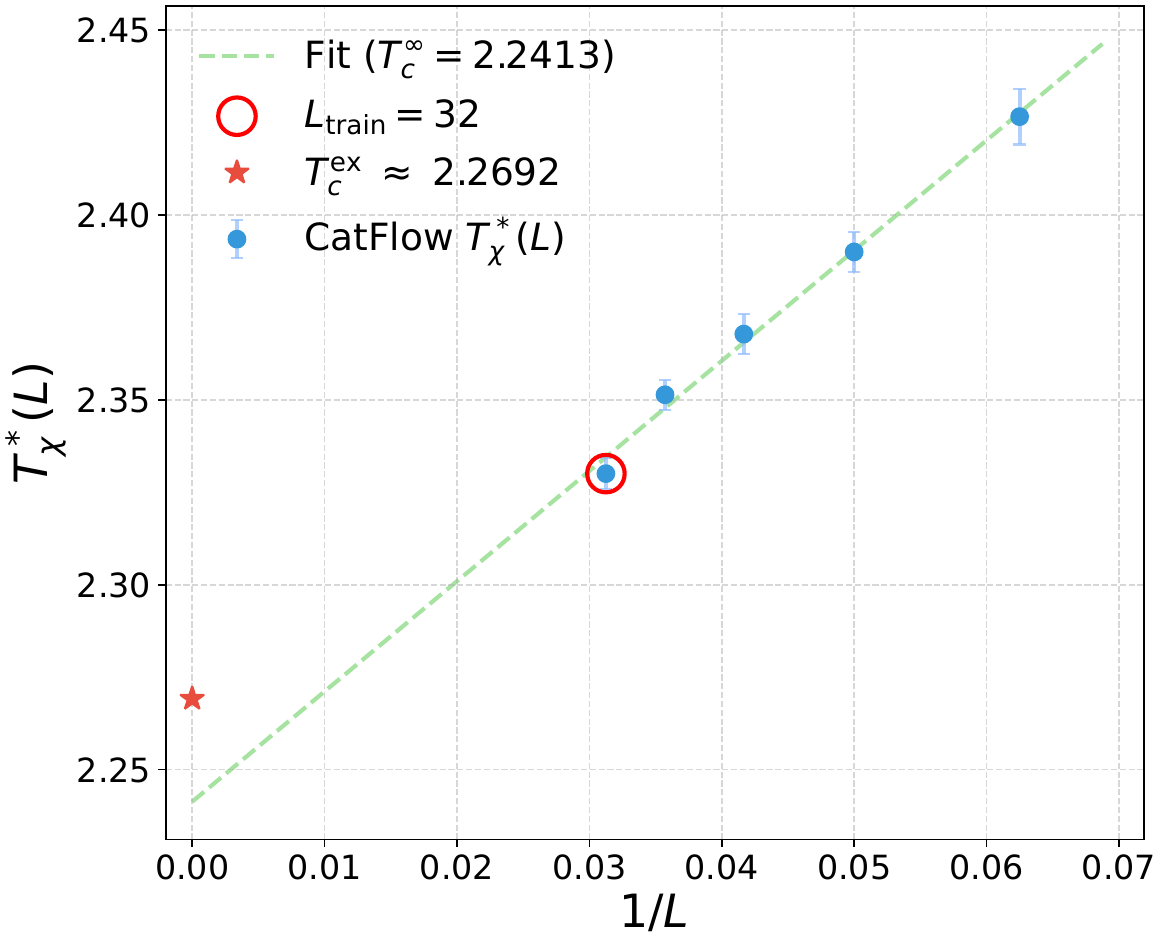}\par
{\footnotesize (a) Ising\par}
\includegraphics[width=0.85\linewidth]{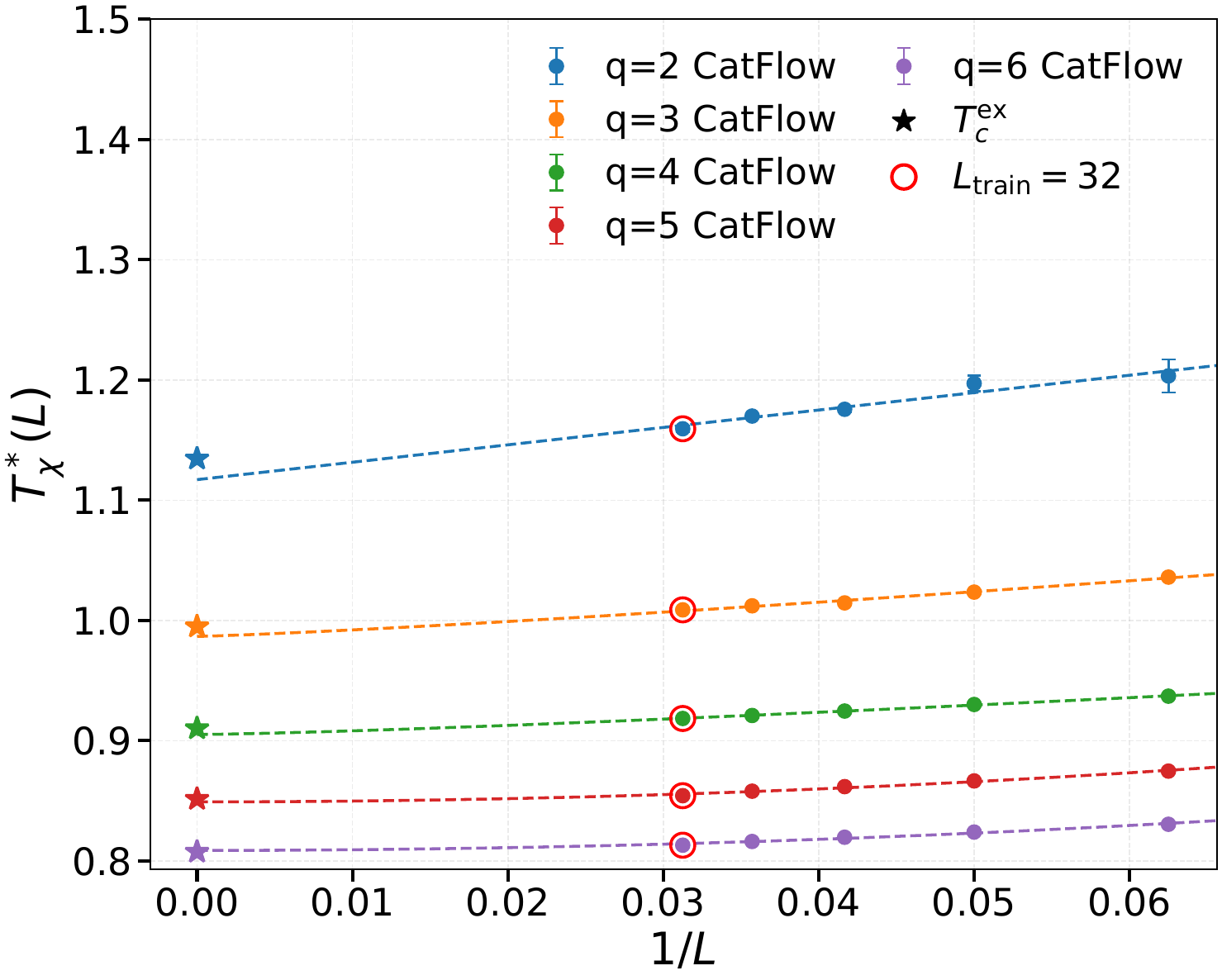}\par
{\footnotesize (b) Potts\par}
\caption{\footnotesize Theory-guided extrapolations from
CatFlow susceptibility peaks at $L=16,20,24,28,32$, with
$L_{\mathrm{train}}=32$. Inference seeds vary by run.
(a) Points and bars give the mean and SEM of six Ising peak estimates. The unweighted fit at $\nu_{\mathrm{th}}=1$ gives $T_{c,\mathrm{CF}}^\infty=2.2413$.
(b) Potts $q=2$--$6$ follow Eq.~\eqref{eq:shift}.
Bars show whole-run bootstrap standard deviations. Red circles mark the
training size. Stars denote exact values and dots CatFlow peaks.
See MC estimates and uncertainties in
Table~\ref{tab:critical-temperature-summary}.}
\label{fig:critical-temperatures}
\label{fig:ising-critical-temperature}
\label{fig:potts-critical-temperature}
\end{figure}

\begin{figure}[!tb]
\begin{minipage}{\linewidth}
\makeatletter\def\@captype{table}\makeatother
\caption{Ising and Potts ($q=2$--$6$) critical temperatures from
susceptibility peaks at $L=16$--$32$ using theoretical shift laws.
Numbers in parentheses give sampling errors for a fixed trained model in the last digits of each estimate. The final column gives
CatFlow's absolute relative error (\%) against matched MC estimates.}\label{tab:critical-temperature-summary}
\centering\footnotesize\setlength{\tabcolsep}{4pt}\renewcommand{\arraystretch}{1.12}
\begin{tabular}{@{}lrrrr@{}}\hline\hline
Model&$T_c^{\mathrm{ex}}$&MC&CatFlow&\shortstack{vs MC\\(\%)}\\\hline
Ising&2.26919&$2.2690(88)$&$2.241(12)$&1.22\\
$q=2$&1.13459&$1.1160(31)$&$1.117(14)$&0.11\\
$q=3$&0.99497&$0.9934(13)$&$0.9867(20)$&0.67\\
$q=4$&0.91024&$0.91094(72)$&$0.9052(11)$&0.63\\
$q=5$&0.85153&$0.85508(80)$&$0.84910(32)$&0.70\\
$q=6$&0.80761&$0.809694(39)$&$0.80873(20)$&0.12\\\hline\hline
\end{tabular}
\end{minipage}\par\smallskip
\begin{minipage}{\linewidth}
\makeatletter\def\@captype{figure}\makeatother
\centering
\includegraphics[width=0.85\linewidth]{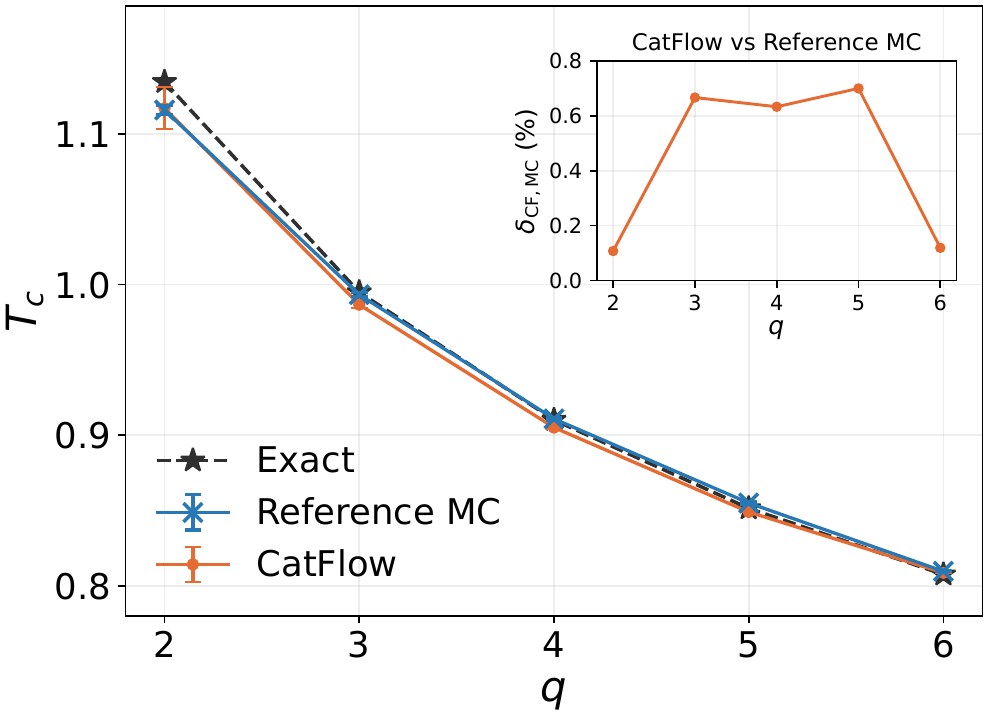}
\caption{Potts transition temperatures versus $q$, comparing exact
values (stars) with reference MC (crosses) and CatFlow (circles) from the fits in
Fig.~\ref{fig:critical-temperatures} and Table~\ref{tab:critical-temperature-summary}.
Bars show bootstrap standard deviations for each source
from resampling whole runs with different seeds. The inset gives
$\delta_{\mathrm{CF,MC}}=100|T_{c,\mathrm{CF}}^\infty-T_{c,\mathrm{MC}}^\infty|/|T_{c,\mathrm{MC}}^\infty|$
in percent. Lines guide the eye.}
\label{fig:potts-tc-vs-q}

\end{minipage}
\end{figure}
We locate $T_\chi^*(L)$ by scanning temperature at $L=16,20,24,28,32$. The
theoretical shift laws in Eqs.~\eqref{eq:peak-shift-fit} and~\eqref{eq:shift} (Sec.~\ref{sec:metrics})
give the bulk temperatures $T_c^\infty$ (Fig.~\ref{fig:critical-temperatures},
Table~\ref{tab:critical-temperature-summary}). Figure~\ref{fig:critical-temperatures}
shows the extrapolations for (a) Ising and (b) Potts, and
Fig.~\ref{fig:potts-tc-vs-q} compares the Potts results with MC and exact
values as functions of $q$.

For Ising, CatFlow gives $2.2413$, about $1.23\%$ below the exact value.
The MC estimate of $2.2690$ differs from the exact value by $0.01\%$. For
Potts, CatFlow errors relative to exact values span $0.14\%$--$1.54\%$. MC
is closer at $q=3,4$ and CatFlow at $q=5,6$. The Potts estimates differ by
$0.11\%$--$0.70\%$ relative to MC (Fig.~\ref{fig:potts-tc-vs-q},
Table~\ref{tab:critical-temperature-summary}). At $q=2$ they differ by only
$0.11\%$, yet both underestimate the exact temperature.

\phantomsection\label{back:tc-scan}These shift laws assume the universality
class, which is unknown in the experimental setting. We therefore ask how
sensitive $T_c^\infty$ is to the choice of $p$. To test this sensitivity, we refit
the CatFlow peak temperatures in Fig.~\ref{fig:critical-temperatures} using $L^{-p}$ for all six models,
including Potts $q=4$. We scan $p=0.6,0.7,\ldots,3.0$.

We focus on $1\le p\le2$, which spans the leading shift exponents
of the six systems. Over this range, the CatFlow estimates
for all six models lie within $1.97\%$ of the exact values, and for five
of the six models the interval spanned by $T_{c,\mathrm{CF}}^\infty(p)$
contains the exact temperature (Appendix~\ref{app:shift-scan},
Fig.~\ref{fig:tc-shift-sensitivity}).
The bulk transition temperature can thus be located without knowing
the universality class. Section~\ref{sec:fluct-results} examines whether
the critical exponents, which would identify that class, can be
recovered as well.

\section{\texorpdfstring{Results III: Fluctuations and critical exponents under size transfer}{Results III: Fluctuations and critical exponents under size transfer}}\label{sec:fluct-results}
Section~\ref{sec:size-results} showed that peak positions survive size
transfer. Here we examine what does not: the distribution of the
magnetization and its correlations (Sec.~\ref{sec:distribution-transfer}),
and the critical exponents that depend on them
(Sec.~\ref{sec:exponent-results}).

\subsection{Magnetization distributions across lattice sizes}\label{sec:distribution-transfer}

\begin{figure*}[t]
\centering
\begin{minipage}[t]{0.32\textwidth}
 \vspace{0pt}\centering
 \includegraphics[width=\linewidth]{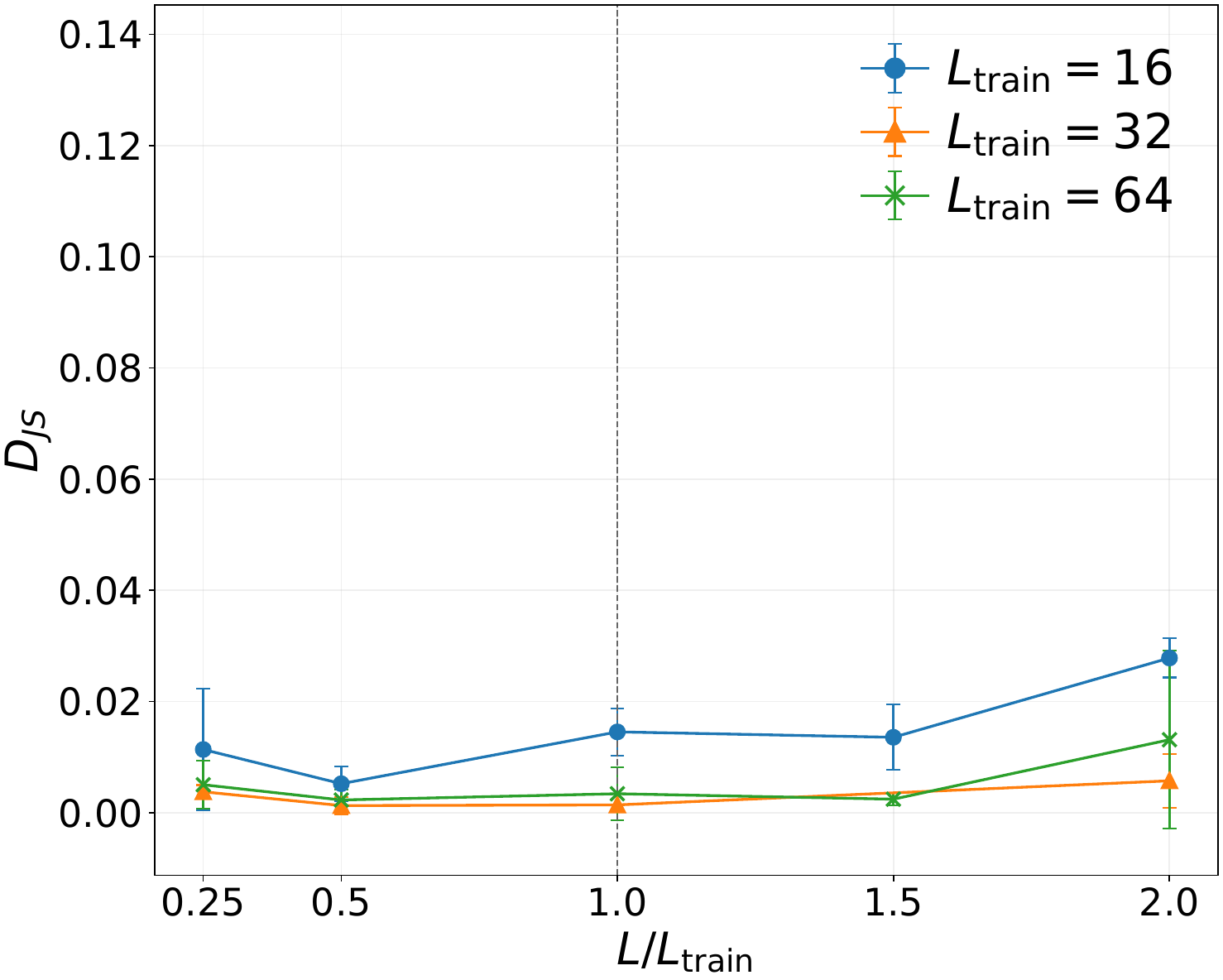}\par
 {\small (a) $T=1.5$\par}
\end{minipage}\hfill
\begin{minipage}[t]{0.32\textwidth}
 \vspace{0pt}\centering
 \includegraphics[width=\linewidth]{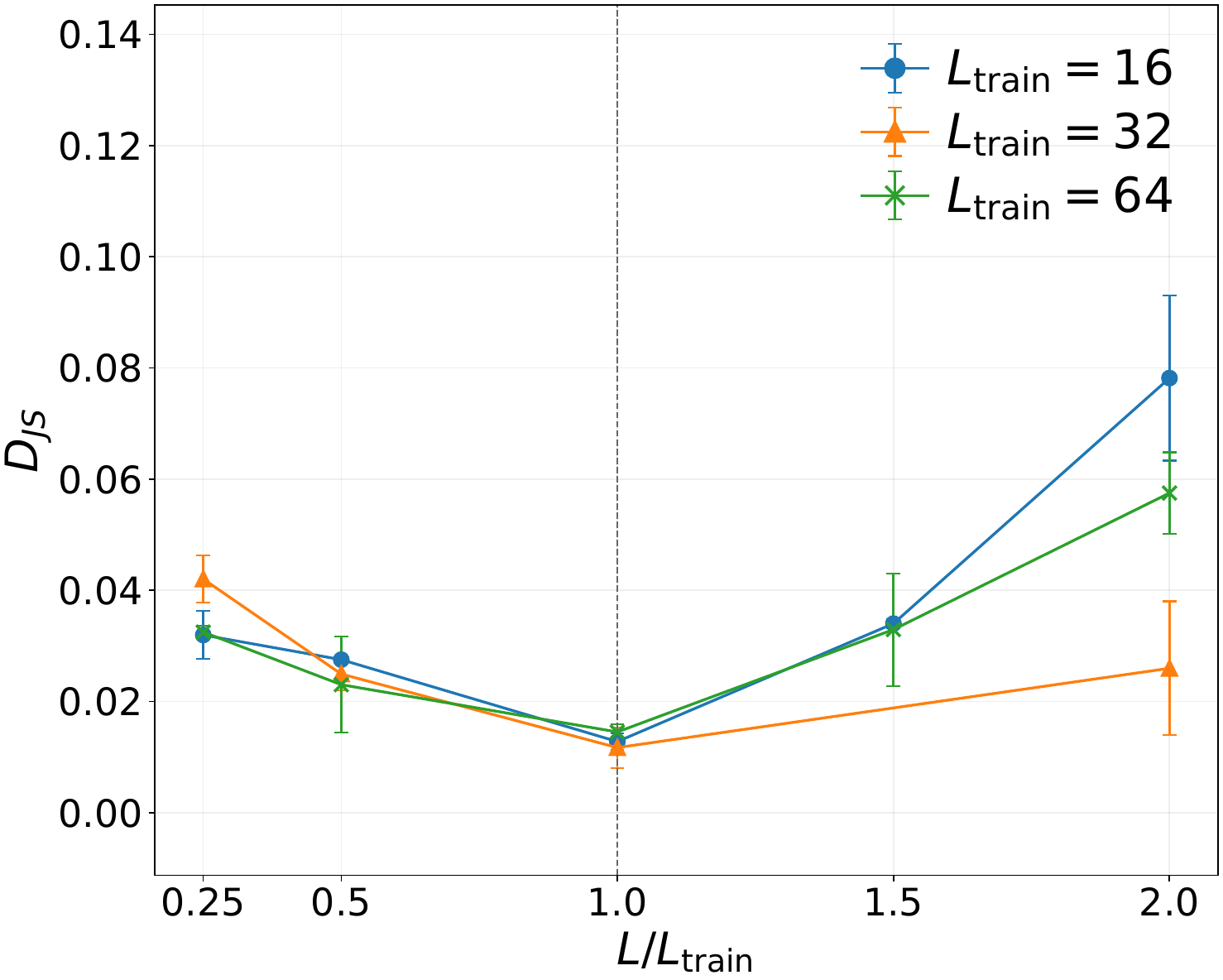}\par
 {\small (b) $T=T_c^{\mathrm{ex}}$\par}
\end{minipage}\hfill
\begin{minipage}[t]{0.32\textwidth}
 \vspace{0pt}\centering
 \includegraphics[width=\linewidth]{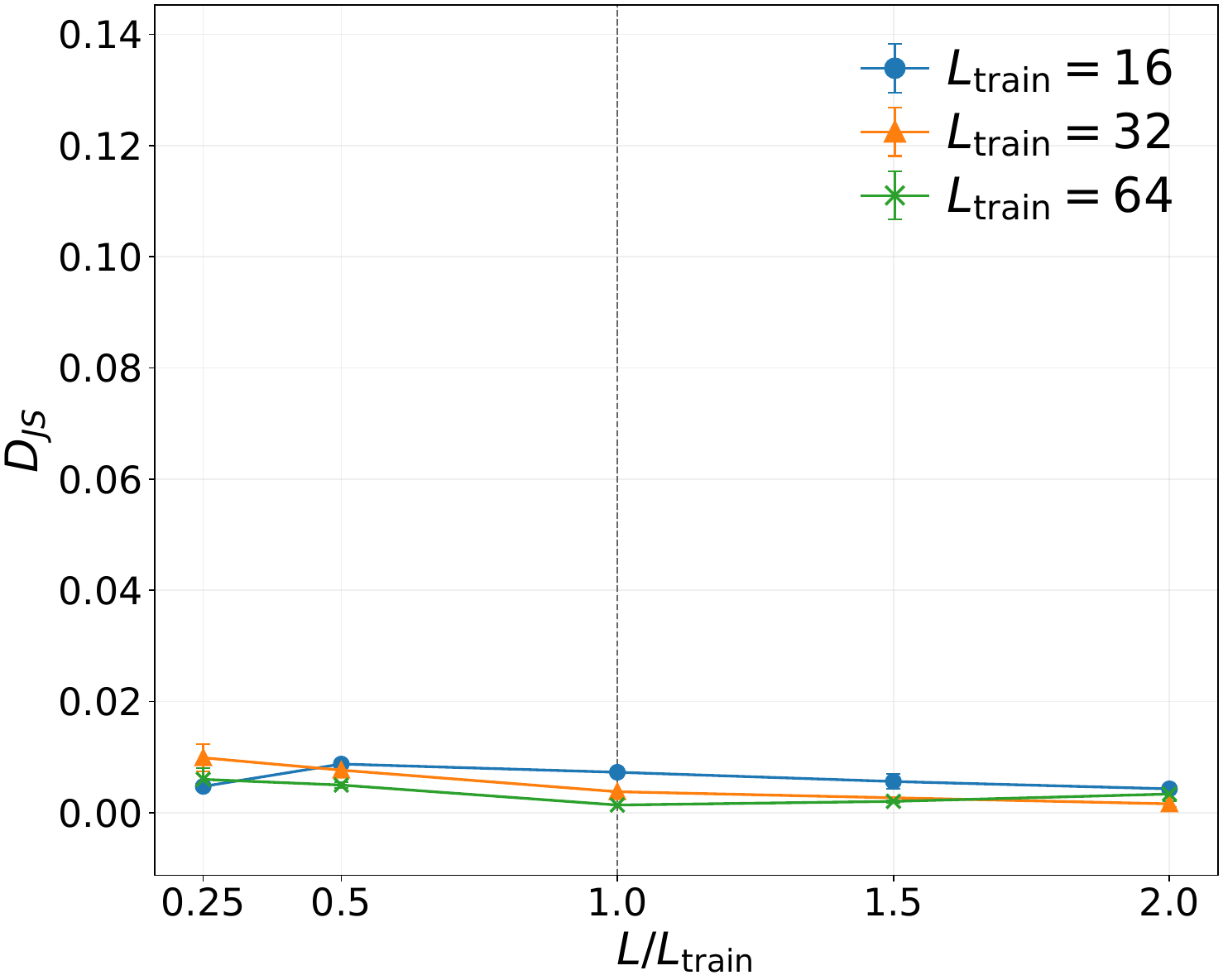}\par
 {\small (c) $T=3.0$\par}
\end{minipage}
\caption{Signed-magnetization distributions under size transfer
versus $L/L_{\mathrm{train}}$.
(a)--(c) Jensen--Shannon divergence between matched MC and CatFlow
signed-magnetization distributions at the indicated temperatures.
At spacing $0.05$, circles, triangles and crosses mark $L_{\mathrm{train}}=16,32,64$.
Equal-width bins on $[-1,1]$ and natural logarithms are used.
Points and bars give the mean and standard deviation
across pairs of CatFlow and MC runs. Seeds vary between pairs. See
Appendix~\ref{app:observables}.}
\label{fig:size-transfer-errors}
\label{fig:ising-cross-size-jsd}
\end{figure*}

Figure~\ref{fig:size-transfer-errors} compares
signed-magnetization distributions from CatFlow and MC using
the Jensen--Shannon divergence (JSD) \cite{Lin1991}, defined in
Appendix~\ref{app:observables}, at a low temperature, at
$T_c^{\mathrm{ex}}$, and at a high temperature [panels (a)--(c)]. At each
$T$, we vary $L/L_{\mathrm{train}}$ for models trained
separately at $L_{\mathrm{train}}=16,32,64$. A ratio of one
denotes the training size (Appendix~\ref{app:matched}).

The clearest dependence on size appears at $T=T_c^{\mathrm{ex}}$.
For all three training sizes, the mean JSD is smallest at a ratio
of one and increases as the lattice shrinks or expands. At twice
the training size, the largest mean discrepancy occurs for
$L_{\mathrm{train}}=16$ and the smallest for $L_{\mathrm{train}}=32$.
Thus the size ratio alone does not determine the accuracy of transfer.
At $L/L_{\mathrm{train}}=0.5$, however, enlarging the training
lattice from 16 to 64 does not consistently reduce the discrepancy
(Fig.~\ref{fig:size-transfer-errors}(b) and Fig.~\ref{fig:ising-spatial-transfer}),
so the present data do not yet show that training on larger systems
improves generation at smaller sizes.

At $T=1.5$ the mean JSD also increases upon doubling the lattice
size relative to its value at the training size, but the increase is
smaller than at the transition. At $T=3.0$ the mean JSD stays near
zero over the full range of ratios. Near the transition, the CatFlow Binder cumulants show no clear common crossing for $2.18\le
T\le2.38$. CatFlow overestimates the connected-correlation sum for $L<L_{\mathrm{train}}$ and underestimates it for $L>L_{\mathrm{train}}$
(Appendix~\ref{app:observables}, Figs.~\ref{fig:ising-transfer-diagnostics} and~\ref{fig:ising-spatial-transfer}).
Size transfer thus preserves the main trends but distorts
fluctuations near the transition, increasingly so away from the
training size. These distortions bear directly on the critical
exponents, which we examine next.

\subsection{\texorpdfstring{Critical exponents from finite-size scaling}{Critical exponents from finite-size scaling}}\label{sec:exponent-results}

\begin{figure}[!tb]
\centering
\includegraphics[width=0.9\linewidth]{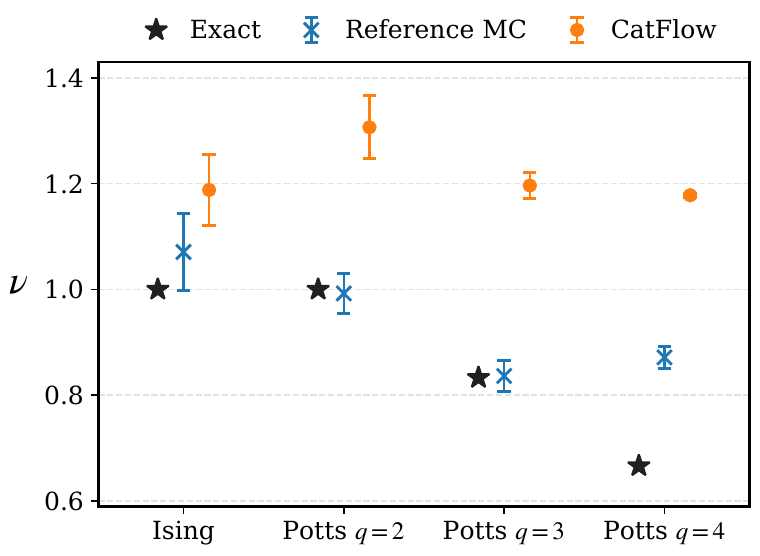}
\caption{Correlation-length exponent $\nu$ for Ising and Potts
$q=2,3,4$ from the size dependence of the $D_m$ peak height over
$L=16$--$32$. Stars denote exact values, crosses reference MC, and
circles CatFlow; bars give bootstrap standard deviations
(Table~\ref{tab:dm-critical-summary}). Pure power laws are used for
$q=4$.}
\label{fig:nu-vs-model}
\end{figure}

\phantomsection\label{back:tc-exponents}Identifying the universality
class requires the critical exponents of the generated systems. We
estimate $\nu$ from the size dependence of the peak height of
$D_m=|\partial_T\ln\langle m^2\rangle|$, which needs no energies, and
obtain $\beta$ and $\gamma$ from the magnetization and susceptibility
(Appendix~\ref{app:dm-fss}). Figure~\ref{fig:nu-vs-model} shows the
result for $\nu$, the exponent that distinguishes Ising and Potts
$q=2,3,4$, whose $\beta/\nu$ and $\gamma/\nu$ are nearly equal. MC
recovers the decrease of $\nu$ with $q$ except at $q=4$, where
logarithmic corrections are known to be large \cite{SalasSokal1997}, whereas CatFlow gives
nearly the same $\nu\approx1.2$ for all three Potts models under pure
power-law fits and thus cannot distinguish them. Including the leading
logarithmic correction for $q=4$ gives $\nu=0.720(14)$ for MC and
$0.9171(26)$ for CatFlow (Table~\ref{tab:dm-critical-summary}). The other exponents deviate further, most
strongly $\beta$, which reflects the excess magnetization of the smaller
generated lattices [Fig.~\ref{fig:ising-size-transfer}(a);
Table~\ref{tab:dm-critical-summary}]. Even with these exponents, the
extrapolated $T_c^\infty$ differs from MC by only $1.65\%$--$2.08\%$
(Table~\ref{tab:dm-tc-summary}).

Size transfer thus preserves the information needed to locate the
transition but not that needed to characterize the critical behavior;
Sec.~\ref{sec:discussion} discusses both findings.

\section{Discussion}\label{sec:discussion}

\subsection{\texorpdfstring{Reconstructing phase transitions from sparse temperature measurements}{Reconstructing phase transitions from sparse temperature measurements}}\label{sec:discussion-temperature}

The fixed-size results suggest a practical use: mapping the phase
boundary from sparse measurements. An experiment that scans a control
parameter, such as temperature, field, or doping, typically samples it
coarsely, and a narrow susceptibility peak can fall between the sampled
points. A generator trained on snapshots at those points locates the peak
more accurately than interpolation of the measured averages
(Fig.~\ref{fig:interpolation}), and it needs neither a model Hamiltonian
nor the energies required by histogram reweighting
\cite{FerrenbergSwendsen1988,FerrenbergSwendsen1989}. Repeating this along
a second control parameter would trace the transition line of a phase
diagram, and the reconstructed peak can guide where to measure next,
for example scanning near $T\simeq2.31$ instead of uniformly between
$2.0$ and $2.5$. The same results also mark the limits of this use. Peak
positions are reliable, but peak heights and the temperature dependence
near the transition are not (Fig.~\ref{fig:paired-errors},
Table~\ref{tab:effective-main}): errors in the width of the $|m|$
distribution change the height of $\chi_{|m|}=L^2\mathrm{Var}(|m|)/T$
with little shift in temperature. The generator can therefore locate a
phase boundary but cannot yet characterize the critical behavior along
it. Whether the spatial information in the snapshots, absent from a
spline, contributes to this advantage remains to be tested.

\subsection{\texorpdfstring{Transition temperatures and critical scaling under lattice-size transfer}{Transition temperatures and critical scaling under lattice-size transfer}}\label{sec:discussion-size}

Size transfer separates two kinds of information in the generated
ensembles. The positions of the susceptibility peaks, and hence the bulk
transition temperature, survive (Sec.~\ref{sec:tc-results}), whereas
fluctuation amplitudes and distributions near the transition do not
(Sec.~\ref{sec:fluct-results}).
The transition temperature is more robust because, over $L = 16$--$32$, different powers $L^{-p}$ can describe
similar shifts, and the fitted amplitude can partly offset changes in the shift exponent.

Locating the transition therefore does not require precise knowledge of $p$, which theory fixes through the universality class, although $T_c^\infty$ alone cannot identify it.
The same compensation explains why $T_c^\infty$ changes little even
when the fitted $\nu$ is far from its true value (Sec.~\ref{sec:exponent-results}).

The deviations that do appear share a common direction. Lattices
generated below the training size are too ordered, with higher
magnetization, lower susceptibility, a higher Binder cumulant, and an
overestimated correlation sum, whereas lattices above it are too
disordered (Figs.~\ref{fig:ising-size-transfer} and~\ref{fig:size-transfer-errors},
Appendix~\ref{app:observables}). This pattern suggests that the generator
carries a correlation scale set by $L_{\mathrm{train}}$ into lattices of
other sizes, so that a generated system behaves partly like the training
system. Because such a bias grows with the distance from
$L_{\mathrm{train}}$, it distorts the size dependence of amplitudes while
leaving peak positions largely intact.

Critical exponents are less reliable (Fig.~\ref{fig:nu-vs-model}), because accurate peak temperatures do not constrain peak heights. The size
dependence of the susceptibility and $D_m$ peak heights determines our estimates of $\gamma/\nu$ and $\nu$, respectively.
For example, doubling the susceptibility at all temperatures on the largest lattice alone leaves every peak
position unchanged but increases the slope of $\ln\chi_{\max}$ versus $\ln L$, raising the estimate of $\gamma/\nu$. The size-dependent bias above
acts in this way: the excess order of the smaller generated lattices
steepens the decrease of $\langle|m|\rangle$ and the increase of
$\chi_{\max}$ between $L=16$ and $32$, consistent with the overestimated
$\beta/\nu$ and $\gamma/\nu$.
The exponent errors may reflect an intrinsic limit of the generator or the small training size accessible here: a
narrow fitting range can obscure the limiting slope, while training at one size may distort long-range correlations. Within
$L_{\mathrm{train}}=16$--$64$, a larger training lattice does not yet
reduce the bias at fixed $L/L_{\mathrm{train}}$ (Sec.~\ref{sec:distribution-transfer}),
so training on substantially larger systems, as available in
experiments, is the natural next test.

These results complement earlier studies of temperature-conditioned generators, which showed that such models can sample across temperatures \cite{Singh2021,Kumar2025} and, with flow matching, generate configurations at larger sizes than those used in training \cite{Tuo2025,LeeWang2026}.
Tuo et al.~\cite{Tuo2025} reported poorer unguided size transfer at low
temperatures. Their guided approach extended the accessible temperature
range except near the transition. Our results likewise show increased
deviations near criticality. With training restricted to a few temperatures at one size and no energies or MC refinement, we find that transition temperatures remain reliable while critical exponents do not. When training data are sparse, transition temperatures are therefore the more trustworthy output of such generators.

Our MC snapshots model ideal measurements, and our error bars reflect sampling from a single trained
model per condition. Retraining with different seeds and adding readout noise and temperature calibration
errors would test how robust the reconstructed peaks and guided scans remain under realistic conditions.
\linespread{0.93}\selectfont
\needspace{9\baselineskip}
\section{Summary}\label{sec:conclusion}

We tested whether a generative model trained on configuration
snapshots, without a model Hamiltonian, can recover phase-transition
information beyond the temperatures and sizes at which the data were
taken. Using Monte Carlo snapshots of two-dimensional Ising and Potts
models as proxies for experimental data, we found a clear division. The
location of the transition is recovered: from a few sampled temperatures,
CatFlow reconstructs the susceptibility peak more accurately than
interpolation, and generated lattices of other sizes yield bulk
transition temperatures within $2\%$ of exact values without
assuming the universality class. The critical behavior is not yet
recovered: fluctuations near the transition are distorted under size
transfer, and the exponents, including $\nu$, cannot distinguish the
Potts universality classes. Generative models trained on experimental
snapshots could therefore already help map phase boundaries and guide
where to measure, while identifying the underlying effective model will
require training on larger systems and testing against realistic
measurement noise.

\vspace{-0.55cm}\begin{acknowledgments}\vspace{-0.31cm}
We thank Qian-Rui Lee, Chi-Ting Ho, and Po-Chung Chen for valuable
discussions and insightful suggestions. We are particularly grateful
to Po-Chung Chen for providing computational resources. We also thank
the National Center for High-Performance Computing in Taiwan for
providing the CPU and GPU computing resources used in this
work.
This work was supported by the National Science and
Technology Council~(NSTC) of Taiwan under
Grant No.~\mbox{NSTC 113-2112-M-007-036}.
\end{acknowledgments}

\vspace{-0.36cm}\section*{Data availability}\vspace{-0.22cm}
The code for generating and analyzing Ising and Potts configurations
is publicly available from our repository at
\mbox{\href{https://github.com/Jimmyhsuan/CatFlow-Phase-Transitions}{github.com/Jimmyhsuan/CatFlow-Phase-Transitions}}.

\vspace{-0.36cm}\section*{AI use disclosure}\vspace{-0.22cm}
The authors used \mbox{ChatGPT 6.3 Astra} (OpenAI) and \mbox{Claude Opus 5.5} (Anthropic) to help search the literature, write numerical code, and draft and edit the manuscript.
The authors directed the use of these tools, rigorously reviewed and edited all AI-generated content, and independently verified the relevant derivations and numerical procedures. The authors take full responsibility for the scientific content and accuracy of this paper.

\edef\cfRestoreDisplaySpacing{%
 \abovedisplayskip=\the\abovedisplayskip\relax
 \belowdisplayskip=\the\belowdisplayskip\relax}
\setlength{\abovedisplayskip}{2.75pt plus 2pt minus 1pt}
\setlength{\belowdisplayskip}{2.75pt plus 2pt minus 1pt}
\vspace{-0.55cm}\appendix
\section{Categorical flow matching and~implementation}\label{app:implementation-root}\vspace{-0.31cm}
We derive the temperature-conditioned CatFlow model of
Sec.~\ref{back:catflow-theory} and describe its implementation
and the datasets used in Sec.~\ref{back:training-data}.

\vspace{-0.45cm}\subsection{From continuous to categorical flow matching}\vspace{-0.26cm}
\label{app:catflow-theory}
We summarize the temperature-conditioned CatFlow construction used in Sec.~\ref{back:catflow-theory}; Appendix~\ref{app:implementation} describes numerical integration, endpoint regularization, and decoding.

Flow matching transports a Gaussian prior to the data distribution along a probability path generated by the marginal field
\begin{equation}
u_t(x, T) = \int u_t(x \mid x_1, T)\, p_t(x_1 \mid x, T)\, dx_1 ,
\label{eq:theory-marginal-field}
\end{equation}
where $t \in [0,1]$ is flow time, $T$ is physical temperature, $x$ is the continuous state at time $t$, and $p_t(x_1 \mid x, T)$ is the posterior over data endpoints $x_1$. Because the marginal field is intractable, conditional flow matching (CFM) regresses a network field onto the conditional field $u_t(x \mid x_1, T)$, which yields the same parameter gradients \cite{Lipman2023}. Variational flow matching instead approximates the endpoint posterior by $q_t^\theta(x_1 \mid x, T)$ and inserts it into the integral above; CatFlow takes this posterior to be categorical and trains it with a classification objective \cite{Eijkelboom2024}. The symbol $q_t^\theta$ is distinct from the Potts category count $q$.

\paragraph*{Linear interpolation and conditional endpoint means.}
For independent $x_0\sim\mathcal N(0,I)$ and
$x_1\sim p_{\mathrm{data}}(\cdot\mid T)$, define
\begin{equation}
x_t=(1-t)x_0+tx_1.
\end{equation}
The intermediate state need not be a spin configuration or a normalized
probability vector. Differentiating a path with fixed endpoints gives
$d x_t/dt=x_1-x_0$. Eliminating $x_0$ yields
\begin{equation}
u_t(x\mid x_1,T)=\frac{x_1-x}{1-t},\qquad t<1.
\end{equation}
Temperature enters through the endpoint distribution, rather than an
additional explicit term in this conditional field. Substitution into Eq.~\eqref{eq:theory-marginal-field}, with $p_t$ replaced by $q_t^\theta$ for the model field, gives
\begin{align}
u_t(x,T)&=\frac{\mathbb E_{p_t}[x_1\mid x,T]-x}{1-t},\\
v_t^\theta(x,T)&=\frac{\mathbb E_{q_t^\theta}[x_1\mid x,T]-x}{1-t}.
\label{eq:theory-mean-field}
\end{align}
Because conditional velocity is affine in the endpoint, only its
conditional first moment is needed. Matching the full posterior joint
distribution is sufficient but not necessary for matching the field
\cite{Eijkelboom2024}.

\paragraph*{Categorical endpoints and conditional independence.}
Let $x_{1,i}$ be the one-hot endpoint at site $i$. Its component
$x_{1,i,k}$ equals one for category $k$ and zero otherwise, with
$\sum_k x_{1,i,k}=1$. Ising has two categories; Potts has $q$.
Let $e_k$ be the $k$th one-hot basis vector. CatFlow uses the factorization
\begin{equation}
q_t^\theta(x_1\mid x,T)=\prod_i q_{t,i}^\theta(x_{1,i}\mid x,T),
\label{eq:theory-factorized-posterior}
\end{equation}
where
\begin{equation}
q_{t,i}^\theta(x_{1,i}\mid x,T)
=\operatorname{Cat}(x_{1,i};\mu_{t,i}^\theta(x,T)).
\end{equation}
Here $\operatorname{Cat}(z; \mu)$ denotes the categorical distribution of a one-hot variable $z$ with category probabilities $\mu$, so that
\begin{equation}
\mu_{t,i,k}^\theta(x,T)
=q_{t,i}^\theta(x_{1,i}=e_k\mid x,T).
\end{equation}

Equation~\eqref{eq:theory-factorized-posterior} is a conditional-independence
approximation: the approximate endpoint variables are independent
\emph{given the entire intermediate state}, flow time, and temperature.
It does not assume that the true posterior factorizes, or that the
unconditional generated spins are independent.

\paragraph*{Why the factorization can recover the exact field.}
The ideal site velocity requires only
\begin{equation}
\begin{aligned}
u_{t,i}(x,T)&=\frac{\mathbb E_{p_t}[x_{1,i}\mid x,T]-x_i}{1-t},\\
\mathbb E_{p_t}[x_{1,i}\mid x,T]
&=\sum_k e_k\,p_t(x_{1,i}=e_k\mid x,T).
\end{aligned}
\end{equation}
Consequently, if every conditional category marginal is correct,
\begin{equation}
\mu_{t,i,k}^\theta(x,T)=p_t(x_{1,i}=e_k\mid x,T),
\end{equation}
then $v_{t,i}^\theta=u_{t,i}$. This does not mean that the product posterior
recovers all posterior intersite covariances. Those joint statistics are
not required to average this affine conditional velocity. Correct
conditional marginals suffice, as established by the mean-field result
of Eijkelboom et al.~\cite{Eijkelboom2024}. Since the mean of a one-hot
variable is its probability vector, Eq.~\eqref{eq:theory-mean-field}
reduces to
\begin{equation}
v_t^\theta(x,T)=\frac{\mu_t^\theta(x,T)-x}{1-t},\qquad t<1.
\label{eq:theory-categorical-field}
\end{equation}

\paragraph*{Posterior approximation and cross entropy.}
Minimizing the forward posterior KL divergence
\begin{equation}
\mathcal{J}(\theta) = \mathbb{E}_{t,T,x}\, D_{\mathrm{KL}}\!\left[ p_t(x_1 \mid x, T) \,\|\, q_t^\theta(x_1 \mid x, T) \right]
\label{eq:theory-posterior-kl}
\end{equation}
over the factorized categorical posterior reduces, up to a $\theta$-independent constant, to the site-wise cross entropy \cite{Eijkelboom2024},
\begin{equation}
\mathcal{L}_{\mathrm{CatFlow}}(\theta) = -\mathbb{E}\Big[ \sum_{i,k} x_{1,i,k} \ln \mu^\theta_{t,i,k}(x_t, T) \Big].
\label{eq:theory-catflow-loss}
\end{equation}
At fixed $t$, $T$, and $x$, this objective is minimized when each $\mu^\theta_{t,i}$ equals the true conditional marginal $p_t(x_{1,i} = e_k \mid x, T)$, which supplies exactly the moments required by Eq.~\eqref{eq:theory-categorical-field}. Training needs no explicit posterior probabilities: sampling an endpoint, prior noise, and flow time and forming $x_t$ supplies a joint sample, with the endpoint category as the target label.

\paragraph*{Correlated outputs from coupled dynamics.}
Each $\mu_{t,i}^\theta(x,T)$ depends on the complete state, coupling
the generation equations across sites.
Hence
\begin{equation}
\frac{d x_{t,i}}{dt}
=\frac{\mu_{t,i}^\theta(x_t,T)-x_{t,i}}{1-t}
\end{equation}
can couple different sites; for $i\ne j$, it need not satisfy
$\partial v_{t,i}^\theta/\partial x_j=0$. In our network, convolutions,
multiscale processing, and attention provide paths for such dependencies.

Correct conditional marginals recover the ideal field, which under the corresponding transport and endpoint-limit conditions generates the target path, including its correlations. Discreteness concerns the data endpoints, whereas intermediate states and trajectories remain continuous.

\paragraph*{Numerical field.}
The ideal-field result uses accurate conditional marginals and affine
endpoint dependence. Our numerical inference uses
\begin{equation}
v_{t,\epsilon}^\theta(x,T)
=\frac{\mu_t^\theta(x,T)-x}{1-t+\epsilon}
\end{equation}
and finite integration steps followed by decoding, as detailed in
Appendix~\ref{app:implementation}. The regularization, integration steps, and decoding specify the
implemented transport. Magnetization, susceptibility, correlation, and
Binder diagnostics evaluate its generated ensembles.

\subsection{Network architecture, training, and inference}
\label{app:implementation}

We describe the classifier architecture and the
generation of spin configurations from endpoint
probabilities used in Sec.~\ref{back:implementation}. We
also give the training and checkpoint-selection protocol
used for the comparisons in Sec.~\ref{back:training-data}.
The posterior derivation is given in Appendix~\ref{app:catflow-theory}.
Algorithm~\ref{alg:catflow-generation} gives the inference procedure.
Notation follows the main text: $t\in[0,1]$ is flow time, $T$ is physical
temperature, $x_0$ is the Gaussian initial state, and $x_t$ is the
continuous state during integration.

\paragraph*{Training and optimization.}
We train each temperature-conditioned classifier for $35$ epochs using
shuffled mini-batches and the AdamW optimizer
\cite{LoshchilovHutter2019}. The batch size is $32$ for Ising and $64$
for Potts; the corresponding weight-decay coefficients are $0.01$ and
$0.1$. AdamW uses $(\beta_1, \beta_2) = (0.9, 0.999)$ and $\epsilon_{\mathrm{Adam}} = 10^{-8}$. We perform one optimizer
update per mini-batch, with gradient
accumulation set to one. The objective is the site-wise cross-entropy
in the CatFlow loss, averaged over the configurations and lattice sites
in each mini-batch. At each update, we draw a fresh Gaussian initial
state and a flow time $t=\operatorname{sigmoid}(z)$ with
$z\sim\mathcal N(0,1)$ to form the conditional state
$x_t=(1-t)x_0+tx_1$, following Appendix~\ref{app:catflow-theory}.
The data temperature $T$ remains the conditioning label of the target
configuration.

For selected Ising training sets, we applied offline data augmentation
using periodic translations, lattice rotations and reflections, and global
spin reversal. The augmentation factor varied across training sets.
The augmentation factors were chosen to keep the number of mini-batches
per epoch approximately comparable across the selected training sets.
Reported sample counts refer to the original MC configurations before
augmentation. For each Potts model ($q=2,\ldots,6$), the 216,000
original configurations gave 3,375 mini-batches per epoch without
augmentation.

The peak learning rate is $2\times10^{-4}$. A linear warm-up over the
first $5$ epochs raises the learning rate from one eighth of this value,
$2.5\times10^{-5}$, to the peak. A single cosine-annealing schedule
then decreases it over the remaining $30$ epochs toward
$10^{-15}$ \cite{LoshchilovHutter2017}. The scheduler advances once
at the end of each epoch.

\paragraph*{Checkpoint selection and reuse.}
We select the checkpoint saved at the final epoch of the prescribed
training run. The training routine saves after every epoch, updating
the checkpoint with model parameters, optimizer and scheduler states,
the completed epoch, and the training-loss and learning-rate histories.
These histories monitor optimization, and the stored states allow
training to resume from the saved epoch. Each evaluated model is held
fixed during generation: temperature interpolation changes the
conditioning temperature, and size transfer changes the spatial input
dimensions while reusing the same parameters. Each Potts $q$ has its
own trained classifier.

\paragraph*{Randomness and evaluation repeats.}
As in Sec.~\ref{back:training-data}, all inference runs for a given
training condition use the same checkpoint. For finite-size scaling, $r$ denotes the original run
index (starting at one) and $L$ the target size. For Ising, CatFlow and
MC use the same seed $s_r=3407+(r-1)$ at every size. For Potts, the seeds are
\begin{equation*}
\begin{aligned}
s_{\mathrm{CF}}(r,L)&=20\,261\,024+10^5r+L,\\
s_{\mathrm{MC}}(r,L)&=s_{\mathrm{CF}}(r,L)+1.
\end{aligned}
\end{equation*}
In both cases, we resample all sizes with the same run index $r$ together.

\paragraph*{Network architecture and spatial scales.}
As shown in Fig.~\ref{fig:network-architecture}, the classifier uses
conditionally modulated convolutional and attention residual blocks.
Its encoder, bottleneck, and decoder preserve a spatial representation
throughout. The configured feature-channel schedule is $32$, $32$, and
$64$ at resolutions $L$, $L/2$, and $L/4$; the decoder restores $32$
channels at $L/2$ and $L$ before the final category projection.
Skip features connect matching encoder and decoder resolutions
\cite{Ronneberger2015}.

Downsampling combines local convolution, channel projection, and pixel
unshuffle, which rearranges neighboring spatial positions into channels
and halves each spatial dimension. Upsampling uses channel projection
and pixel shuffle to restore spatial resolution \cite{Shi2016}.
These are feature-processing operations, not an identified physical
renormalization-group transformation.
\begin{figure*}[!t]
\centering
\includegraphics[width=.88\textwidth]{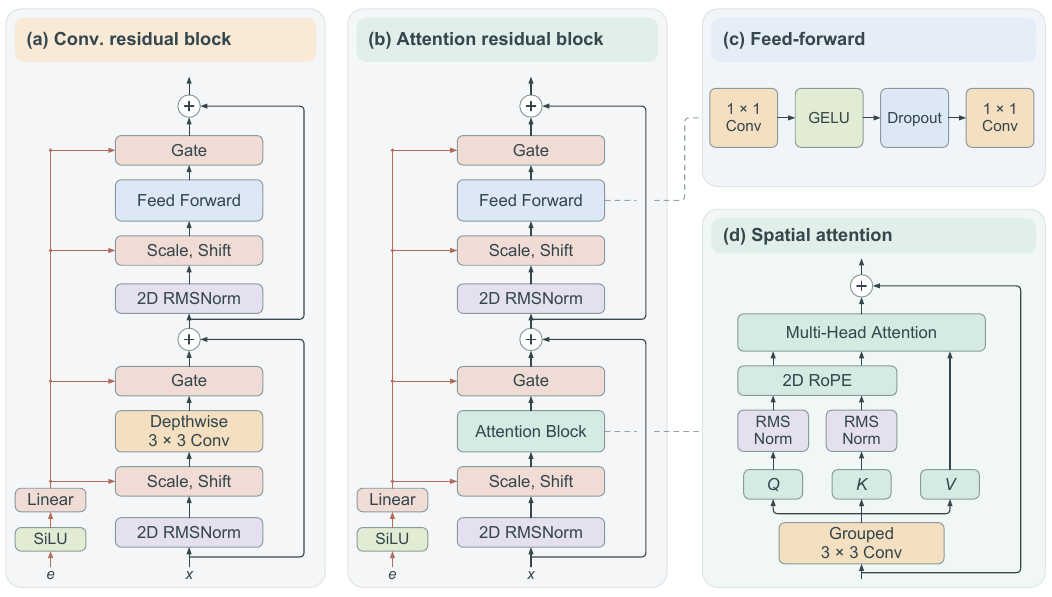}
\caption{Building blocks of the temperature-conditioned endpoint classifier. The architecture draws on Lee and Wang's \mbox{Flow-to-Field} U-Net (\href{https://github.com/ToelUl/Flow-to-Field/blob/main/phyflow/phy_flow_matching/models/flow_unet.py}{\texttt{flow\_unet.py}})~\cite{LeeWang2026}.
(a) Convolutional residual block with depthwise $3\times3$ convolution.
(b) Attention residual block. In both blocks, a conditioning embedding $e$ generates channel-wise scales, shifts, and gates for residual updates. Here $x$ denotes an internal
feature tensor rather than the full CatFlow state $x_t$.
(c) The feed-forward branch mixes channels through $1\times1$
convolutions, GELU activation, and dropout.
(d) Spatial attention obtains query ($Q$), key ($K$), and value ($V$)
features from grouped $3\times3$ convolution. Query and key features
undergo RMS normalization and two-dimensional rotary position encoding
before multi-head attention. Plus signs indicate residual addition.
See the text for the
encoder--decoder path.}
\label{fig:network-architecture}
\par\medskip
\begin{minipage}{\textwidth}
\SetAlFnt{\small}
\begin{algorithm}[H]
\caption{CatFlow inference at a target lattice size}\label{alg:catflow-generation}
\KwIn{Trained classifier $z_\theta$; model type (Ising or Potts);
category channels $q$ ($q=2$ for Ising); target size $L$;
physical temperature $T$.}
\KwOut{Discrete spin configurations at size $L$ and temperature $T$.}
Set $\epsilon\leftarrow0.005$, $h\leftarrow0.1$, and $K\leftarrow10$\;
Set $\mathcal S\leftarrow\texttt{heun3}$ (third-order Heun) for both models\;
Set $t_j\leftarrow jh$ for $j=0,\ldots,K$\;
Draw $x_0\sim\mathcal N(0,I)$ with $q$ category channels at each site of the target lattice\;
Define $\mu^\theta_t(x,T)\leftarrow\operatorname{softmax}_{k}z_\theta(x,t,T)$\;
Define $v^\theta_{t,\epsilon}(x,T)\leftarrow[\mu^\theta_t(x,T)-x]/(1-t+\epsilon)$\;
\For{$j\leftarrow0$ \KwTo $K-1$}{
 Advance $x_{t_{j+1}}\leftarrow
 \operatorname{Step}_{\mathcal S}(v^\theta_{\cdot,\epsilon},x_{t_j},t_j,h,T)$,
 evaluating the classifier at each internal solver stage with $T$ fixed\;
}
Decode $k_i^*\leftarrow\arg\max_k x_{1,i,k}$ at each site\;
For Ising, set $s_i\leftarrow2k_i^*-1$; for Potts, set $\sigma_i\leftarrow k_i^*+1$\;
\KwReturn{the decoded spin configurations}\;
\end{algorithm}
\end{minipage}
\end{figure*}

\paragraph*{Shared convolutions and variable lattice sizes.}
A convolution can be written as
\begin{equation}
h'_{a,\mathbf r}=b_a+
\sum_b\sum_{\boldsymbol\delta\in\mathcal N}
W_{ab,\boldsymbol\delta}\,h_{b,\mathbf r+\boldsymbol\delta}.
\label{eq:architecture-convolution}
\end{equation}
Here $h_{b,\mathbf r}$ and $h'_{a,\mathbf r}$ are input and output
features, $a,b$ index channels, $\mathcal N$ contains kernel offsets,
and $W,b_a$ are weights and biases. Circular padding evaluates spatial
indices periodically. Parameter shapes depend on channels and kernel
size, not the number of spatial locations. Depthwise convolutions
process local features within channels, while channel projections mix
channel information. Thus changing the lattice extent does not require
new convolution weights.

\paragraph*{Attention and spatial position information.}
Bottleneck self-attention exchanges information across the coarse grid
using features derived from the current state \cite{Vaswani2017}.
The spatial rotary encoding in the primary network definition is
computed from the current two-dimensional coordinates rather than a
learned position table with one entry for every training-grid location
\cite{Heo2024}. This permits constructing attention on other grid sizes.
The number and range of attention positions follow the evaluation grid.

\paragraph*{Time and temperature conditioning.}
Flow time and physical temperature are mapped through sinusoidal
embeddings and small multilayer perceptrons and combined into a
conditioning vector. These dense transformations act on fixed-dimensional
conditioning features, not a flattened lattice. The conditioning vector
modulates normalized feature channels, for example through
\begin{equation}
\widetilde h_{a,\mathbf r}
=[1+s_a(t,T)]\operatorname{Norm}(h)_{a,\mathbf r}+b_a(t,T).
\label{eq:architecture-modulation}
\end{equation}
Here $s_a$ and $b_a$ are conditional channel scales and shifts, shared
across spatial locations. They are distinct from the convolution bias
in Eq.~\eqref{eq:architecture-convolution}. RMS normalization acts
across feature channels at each site; conditional gates additionally
control residual-branch updates. Time and temperature can therefore
change configuration processing without fixing its spatial dimensions.

\paragraph*{Scope of weight reuse.}
Weight reuse means changing the input lattice size of a trained model
while preserving category channels and internal channel settings. Each Potts category count $q$ uses its corresponding model. The two pixel-unshuffle stages require each side to be divisible
by four. Larger grids also require more memory and attention computation.

\paragraph*{Numerical inference.}

For target size $L$ and temperature $T$, we draw $x_0\sim\mathcal N(0,I)$
with real-valued category channels at each lattice site. Ising uses two
channels and Potts uses $q$. The trained network takes $x_t$, $t$, and
$T$ and returns category logits $z^\theta_{t,i,k}(x_t,T)$. Softmax over
categories gives endpoint probabilities
\begin{equation}
\mu^\theta_{t,i,k}(x_t,T)=
\frac{\exp z^\theta_{t,i,k}(x_t,T)}
 {\sum_{\ell=0}^{q-1}\exp z^\theta_{t,i,\ell}(x_t,T)}.
\label{eq:implementation-softmax}
\end{equation}
Here $i$ labels sites and $k$ categories; Ising has $q=2$ for this representation. Probabilities sum to one at each site. The conditional
U-Net described in Methods lets a prediction depend on the intermediate configuration through convolutions and self-attention.

For the linear path in Methods, the endpoint posterior mean determines the CatFlow vector field \cite{Lipman2023,Eijkelboom2024}. The numerical
implementation uses the denominator stabilizer $\epsilon=0.005$ and integrates
\begin{equation}
\begin{aligned}
v^\theta_{t,\epsilon}(x_t,T)
 &=\frac{\mu^\theta_t(x_t,T)-x_t}{1-t+\epsilon},\\
\frac{dx_t}{dt}&=v^\theta_{t,\epsilon}(x_t,T).
\end{aligned}
\label{eq:implementation-ode}
\end{equation}
At $t=1$, its denominator is
$0.005$ rather than zero. Physical temperature $T$ stays fixed along
the trajectory. Randomness enters through $x_0$; conditional on that
state and $T$, the solver follows the learned vector field.

Both Ising and Potts inference use the third-order Heun method (\texttt{heun3}) in \texttt{torchdiffeq}, with fixed step size $h=0.1$
from $t=0$ to $t=1$ \cite{Torchdiffeq}. At each internal solver stage, the network is evaluated at the stage state and flow time, with $T$
held fixed. The state remains continuous throughout integration; no argmax projection is fed back into the ODE.

At $t=1$, each site is decoded using the largest final-state component,
\begin{equation}
k_i^*=\operatorname*{arg\,max}_{k}x_{1,i,k}.
\label{eq:implementation-decoding}
\end{equation}
Ising maps the categories to $s_i=2k_i^*-1$. Potts code labels $k_i^*=0,\ldots,q-1$ correspond to the paper's physical labels
$\sigma_i=k_i^*+1$. Independent Gaussian initial states generate further configurations. For lattice-size transfer, the initial state has the
target spatial dimensions and the same trained weights act on that grid.

\subsection{\texorpdfstring{Datasets and sampling protocols}{Datasets and sampling protocols}}\label{app:sampling}
The finite-size fits in Appendix~\ref{app:dm-fss} use the models trained on the grids in Sec.~\ref{back:training-data}. The Ising model used for size transfer was trained separately
from those in Figs.~\ref{fig:interpolation} and~\ref{fig:paired-errors}, with
6,450 original configurations at each of 31 temperatures from $1.5$ to
$3.0$. The 199,950 original configurations alone give 6,249
mini-batches per epoch, within the target range.
For each Potts model ($q = 2, \ldots, 6$), we use 9,000 MC configurations at each of 24 equally spaced temperatures, corresponding to 216,000 configurations per model.

For the Ising training sets in Table~\ref{tab:ising-augmentation},
let $n$ denote the original number of configurations per temperature
and $N_T$ the number of temperatures. A uniform augmentation factor
$A$, including the originals, gives $B=\lceil A N_T n/32\rceil$
mini-batches per epoch.

\noindent\begin{minipage}{\columnwidth}
\makeatletter\def\@captype{table}%
\def\fnum@table{\tablename~\thetable}\makeatother
\caption{Ising augmentation factors $A$ and mini-batches per epoch
$B$ (in parentheses) at $L=32$. We aimed for roughly 6,000--7,000
mini-batches per epoch across training sets. In Fig.~\ref{fig:interpolation},
$n=6{,}480$, $1{,}600$, and $6{,}450$ in (a), (b), and (c),
respectively. The entry for (a) is inferred from the archived
checkpoint. For Fig.~\ref{fig:paired-errors}, we obtained four factors
from training records and reconstructed the other eight from the
training protocol.}
\label{tab:ising-augmentation}
\centering\footnotesize
\begin{tabular*}{\linewidth}{@{\extracolsep{\fill}}ccccc@{}}
\hline\hline
$\Delta T_{\rm train}$ & $N_T$ & Fig.~\ref{fig:interpolation} & \multicolumn{2}{c}{Fig.~\ref{fig:paired-errors}} \\
\cline{4-5}
 & & & $n=1{,}600$ & $n=6{,}450$ \\
\hline
0.05 & 31 & (a) $1\times$ (6,278) & $4\times$ (6,200) & $1\times$ (6,249) \\
0.10 & 16 & & $8\times$ (6,400) & $2\times$ (6,450) \\
0.125 & 13 & & $10\times$ (6,500) & $2\times$ (5,241) \\
0.25 & 7 & (b) $19\times$ (6,650) & $19\times$ (6,650) & $5\times$ (7,055) \\
0.30 & 6 & & $22\times$ (6,600) & $5\times$ (6,047) \\
0.50 & 4 & (c) $8\times$ (6,450) & $32\times$ (6,400) & $8\times$ (6,450) \\
\hline\hline
\end{tabular*}
\end{minipage}\par\smallskip

We evaluate CatFlow and reference MC on grids with spacing $0.01$ over $[1.50,3.00]$ for Ising and $[1.00,1.35]$, $[0.90,1.10]$, $[0.80,1.00]$, $[0.75,0.95]$, and $[0.70,0.90]$ for Potts $q=2,3,4,5,6$, respectively.
Adding $T_c^{\mathrm{ex}}$ to each grid gives 152 Ising temperatures, 37 for $q=2$, and 22 for each remaining $q$.
Figure~\ref{fig:interpolation}(a) uses the original 150-point grid.
Panels (b) and (c) use all 152 temperatures.

At each $(T,L)$, a reference MC run yields 50 configurations from each of 30 chains.
For Potts, each chain undergoes $50L^2$ thermalization sweeps and $10L$ sweeps between records (51,200 and 320 sweeps, respectively, at $L=32$).
For Ising, each chain undergoes $5L^2$ thermalization sweeps and $L$ sweeps between records.

\section{Reconstruction errors at the training~lattice~size}\label{app:matched}
We extend the reconstruction tests in Sec.~\ref{back:matched-errors}
(Fig.~\ref{fig:paired-errors}) by measuring peak and curve errors for models
trained and evaluated at the same size, $L=L_{\mathrm{train}}$. These
results provide a baseline for the transfer tests in Secs.~\ref{sec:transfer}
and~\ref{sec:distribution-transfer} (Fig.~\ref{fig:ising-size-transfer}),
where we evaluate a single trained model at several lattice sizes.\par
\begin{figure*}[!ht]
\centering
\begin{minipage}[t]{0.32\textwidth}
 \centering
 \includegraphics[width=\linewidth]{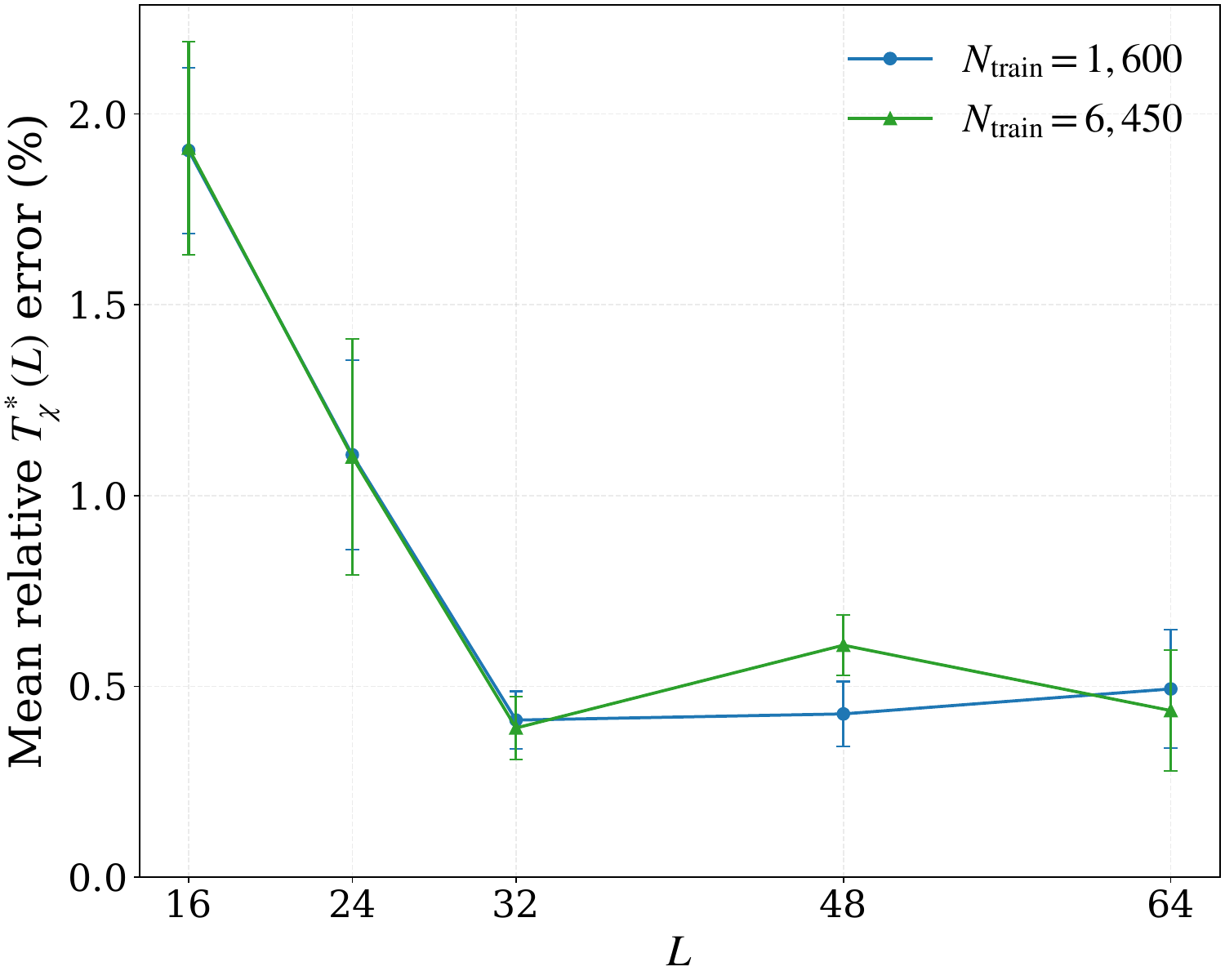}\par
 \small (a) Peak-temperature error
\end{minipage}\hfill
\begin{minipage}[t]{0.32\textwidth}
 \centering
 \includegraphics[width=\linewidth]{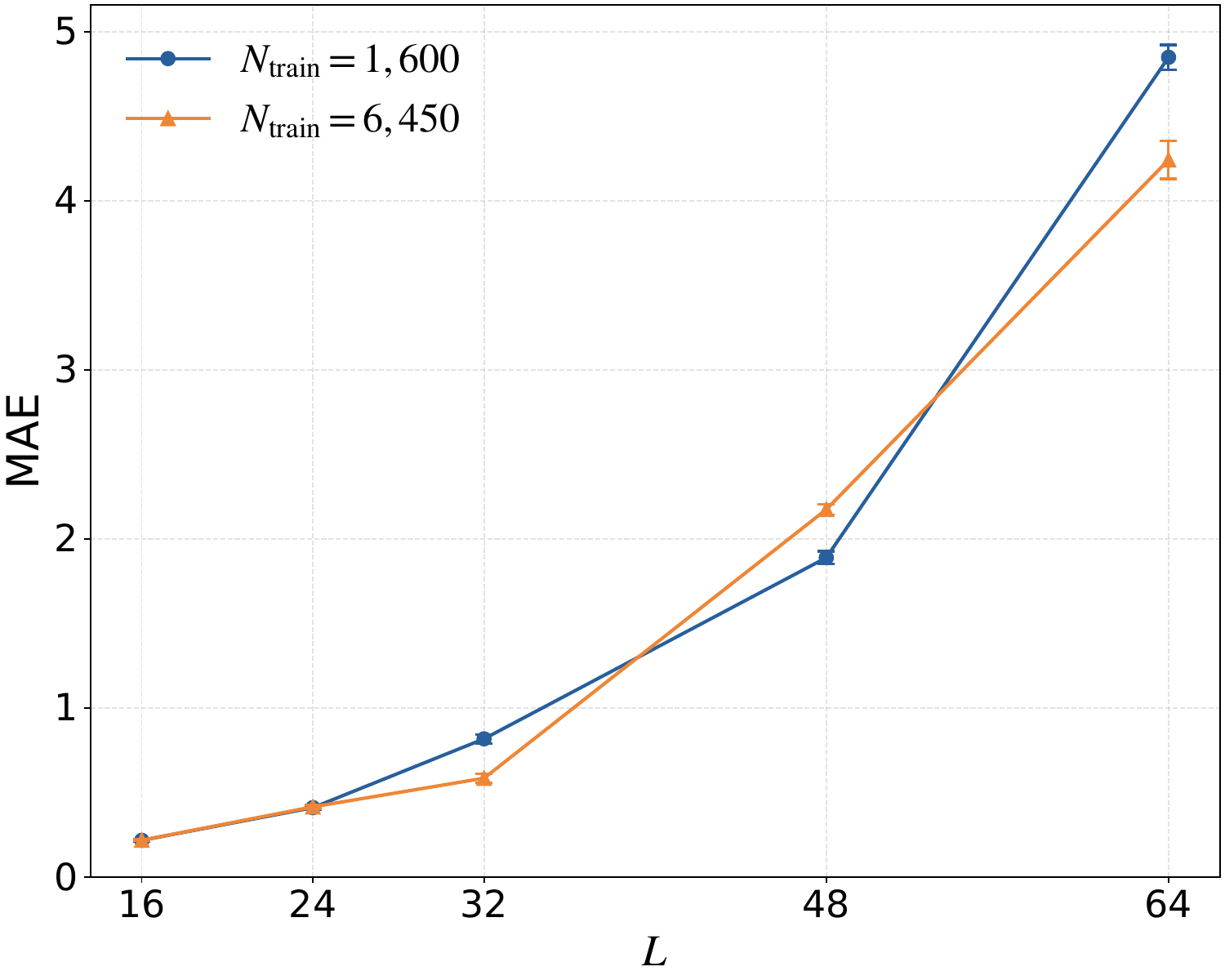}\par
 \small (b) Susceptibility MAE
\end{minipage}\hfill
\begin{minipage}[t]{0.32\textwidth}
 \centering
 \includegraphics[width=\linewidth]{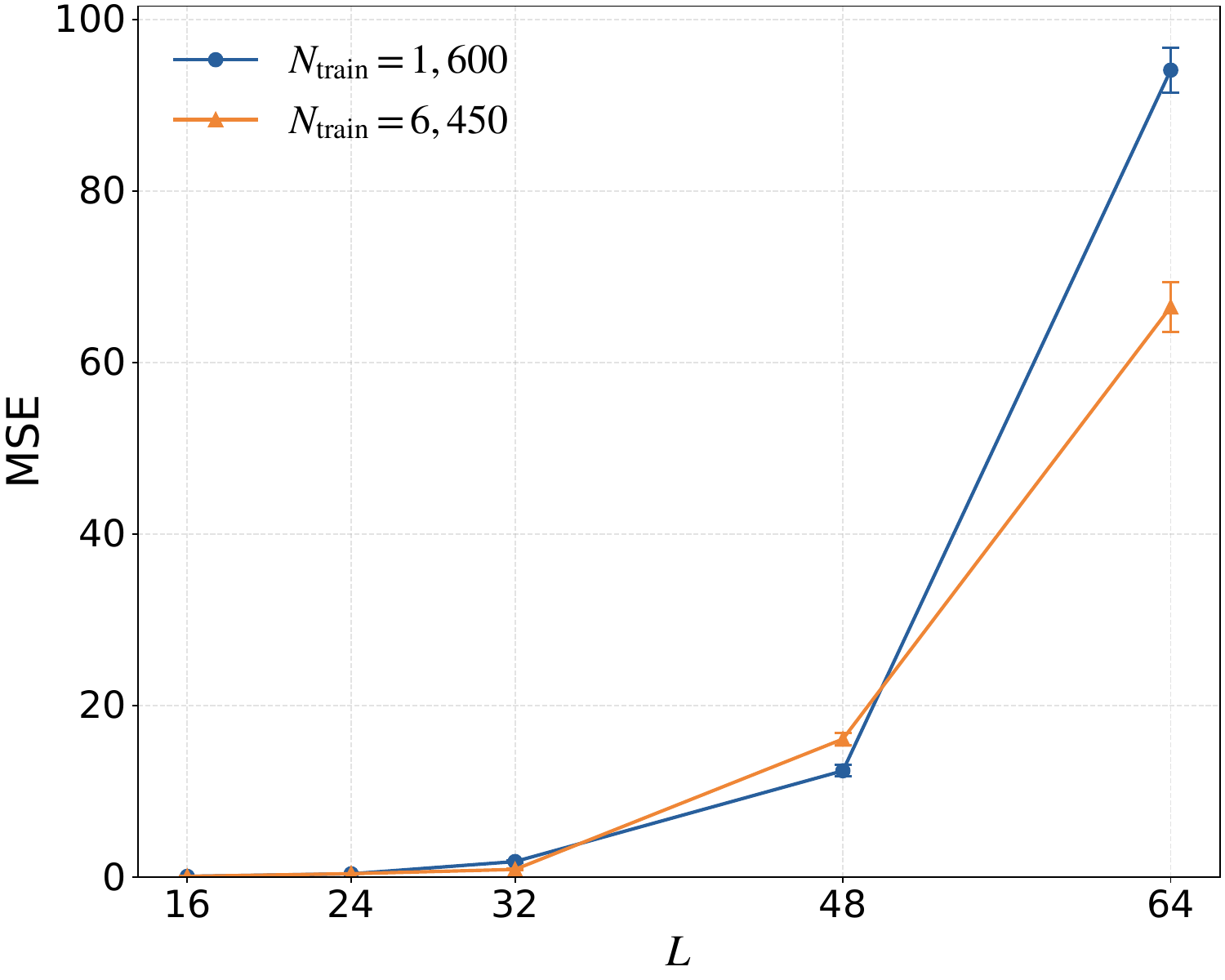}\par
 \small (c) Susceptibility MSE
\end{minipage}
\caption{Ising susceptibility reconstruction errors at matched training
and evaluation sizes. The training-temperature spacing is fixed at
$\Delta T_{\mathrm{train}}=0.05$, the horizontal axis is
$L=L_{\mathrm{train}}=16,24,32,48,64$, and curves distinguish the
training ensembles (circles for 1,600 and triangles for 6,450 configurations per temperature). Panels show (a) mean absolute relative error in
the susceptibility-peak temperature, (b) mean absolute error (MAE),
and (c) mean squared error (MSE) of the modified susceptibility curve
$\chi_{|m|}(T)$. All panels use common evaluation temperatures over
$T=1.8$--$2.5$, including a regular grid with spacing $0.01$ and the
exact critical temperature. Peaks are estimated by quadratic
interpolation of the grid maximum and its neighboring points.
Each paired relative peak error uses the corresponding MC peak
temperature as its denominator, before averaging across pairs.
MAE and MSE are first averaged equally over temperatures within each
pair, then averaged across pairs. Error bars give the SEM across matched run pairs.
Seeds vary between runs while model weights stay fixed. In (a), $T_\chi^*(L)$ denotes the
finite-size susceptibility-peak temperature.}
\label{fig:matched-peak-vs-size}
\end{figure*}
\begin{figure*}[tb]
\centering
\begin{minipage}[t]{.32\textwidth}
\centering
\includegraphics[width=\linewidth]{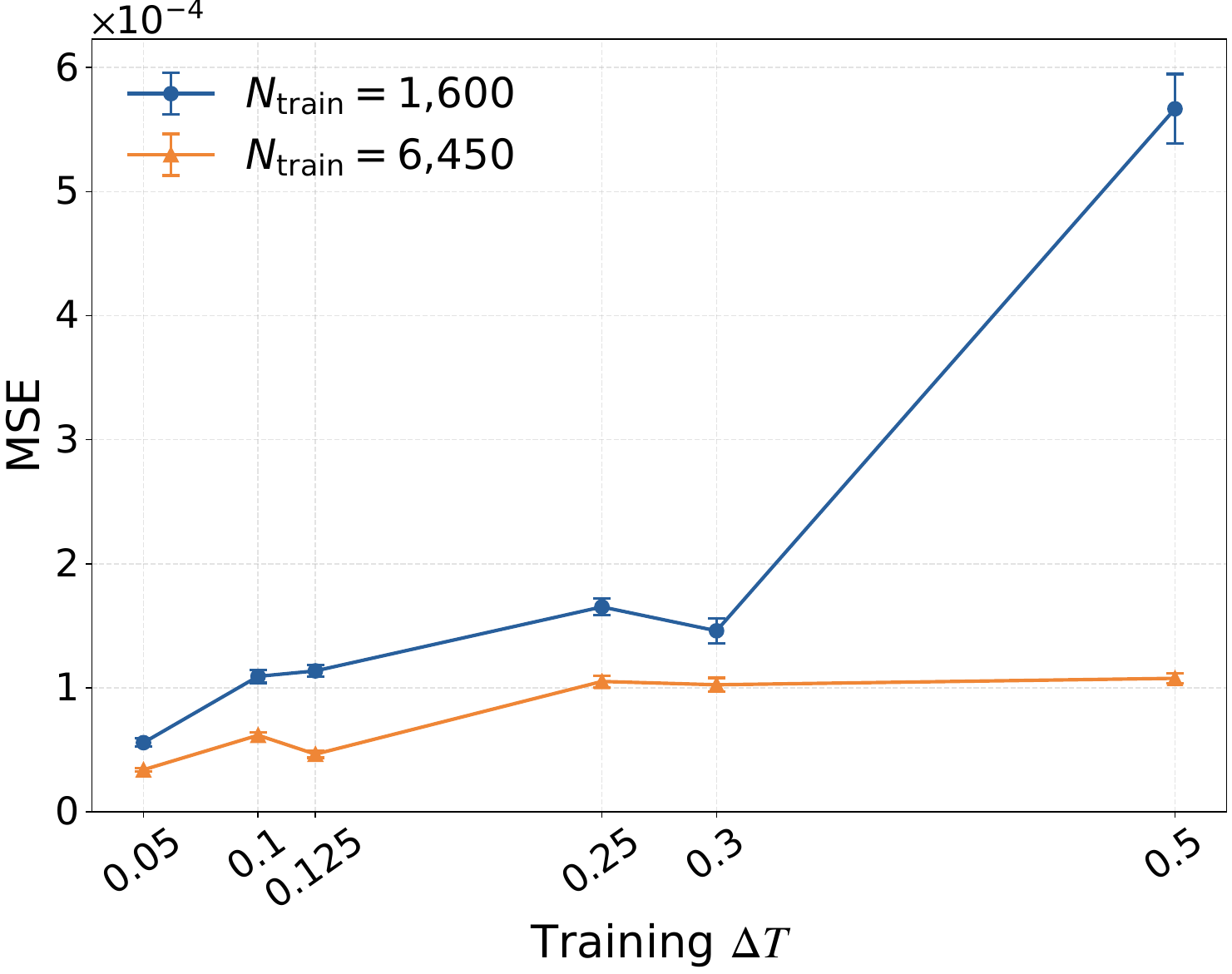}\par\small (a) Magnetization MSE
\end{minipage}\hfill
\begin{minipage}[t]{.32\textwidth}
\centering
\includegraphics[width=\linewidth]{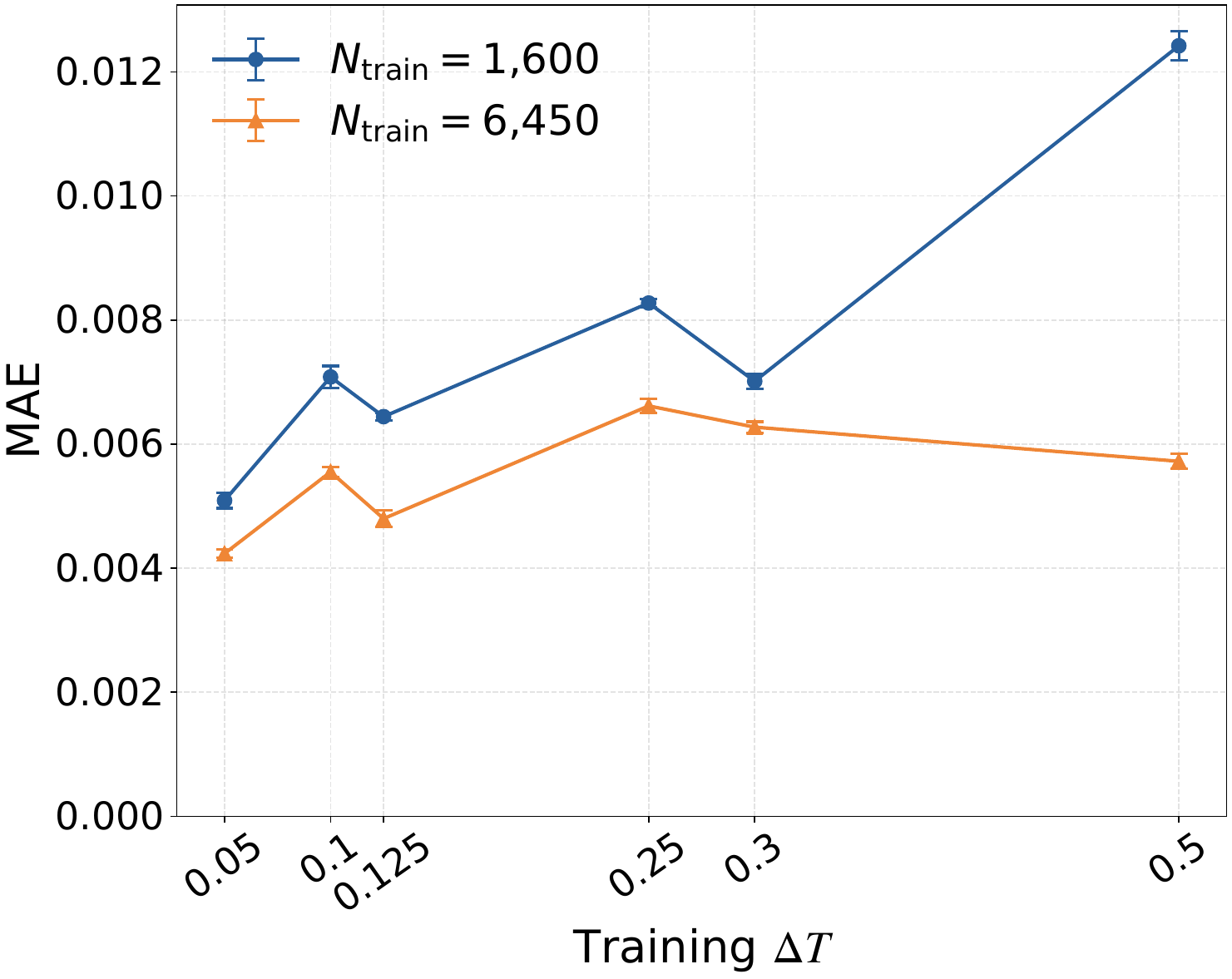}\par\small (b) Magnetization MAE
\end{minipage}\hfill
\begin{minipage}[t]{.32\textwidth}
\centering
\includegraphics[width=\linewidth]{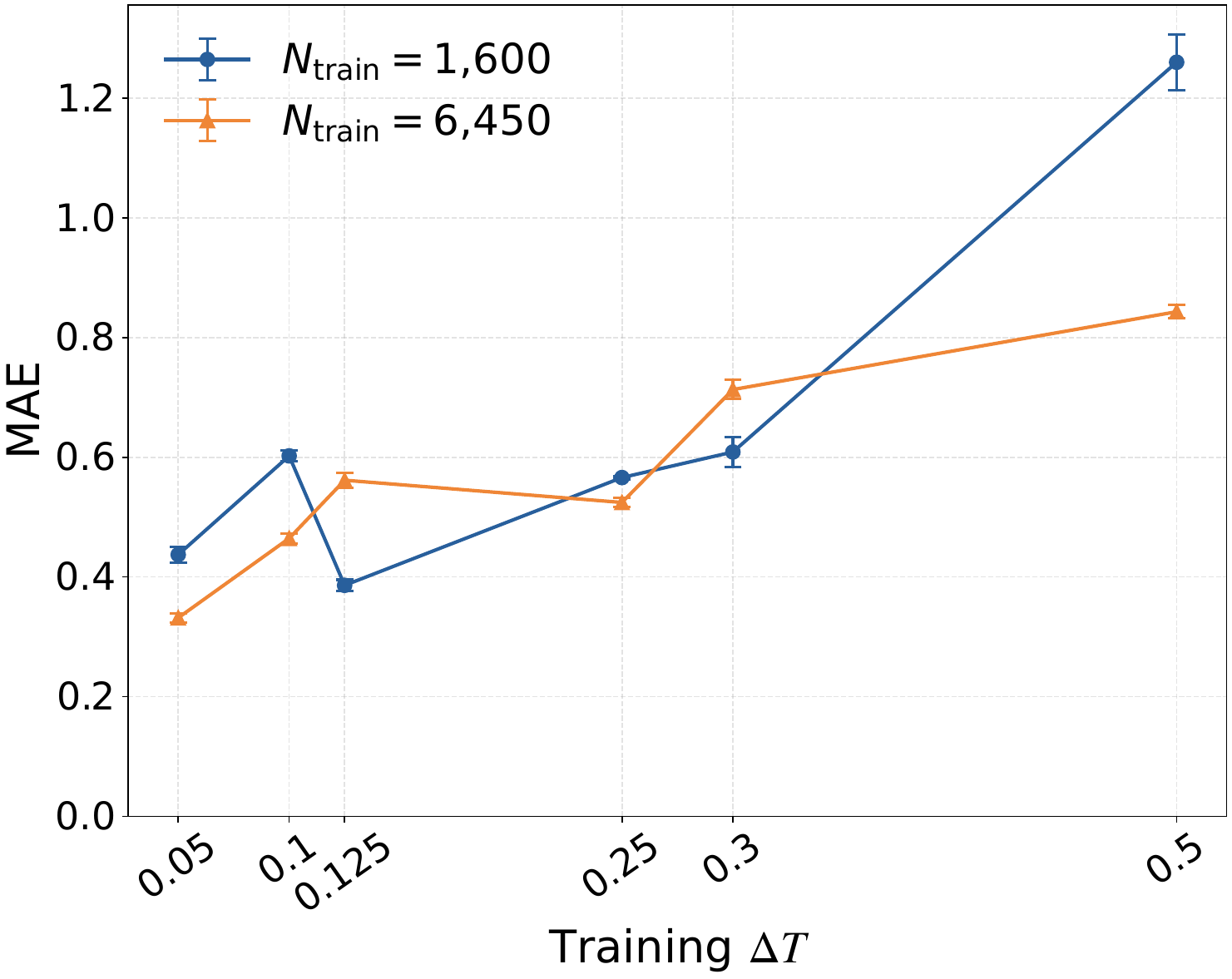}\par\small (c) Susceptibility MAE
\end{minipage}
\caption{Ising curve reconstruction errors at $L=L_{\mathrm{train}}=32$
for 1,600 (circles) and 6,450 (triangles) training configurations per temperature at six spacings.
Panels (a) and (b) show the mean squared and mean absolute errors in
magnetization. Panel (c) shows the mean absolute error in
$\chi_{|m|}(T)$ for the same 59 pairs and 152 temperatures as
Fig.~\ref{fig:paired-errors}(c). Each pair receives equal weight
after averaging over $T=1.5$--$3.0$. Error bars give the SEM across matched CatFlow--MC
run pairs. Seeds vary between runs. Panel (c) complements the MSE in Sec.~\ref{back:matched-errors}.}
\label{fig:matched-observable-curve-errors}
\end{figure*}

Peak-position and curve errors have different size dependences.
Susceptibility MAE and MSE also depend on the scale of the observable,
so their growth alone does not establish poorer relative accuracy.
At $L=32$, Fig.~\ref{fig:matched-observable-curve-errors} compares
magnetization errors with the susceptibility MAE. At training spacing
$0.50$, the latter falls from $1.26$ to $0.84$ as the training ensemble
increases, consistent with the MSE in Fig.~\ref{fig:paired-errors}(c).

\section{Effective critical exponents at fixed~lattice~size}
\label{app:effective}
We use the fitting procedure in Sec.~\ref{back:effective} to obtain the
effective exponents in Sec.~\ref{sec:single-size}
(Table~\ref{tab:effective-main}). At $L=L_{\mathrm{train}}=32$,
we fit magnetization, susceptibility, and correlation length [Eq.~\eqref{eq:second-moment-length}]
as functions of temperature and compare the fitted exponents with their exact values.

Training covers
$T=1.5$--$3.0$, with $\Delta T_{\mathrm{train}}=0.50$.
This is the $\Delta T_{\mathrm{train}}=0.50$ condition
included in Fig.~\ref{fig:paired-errors}.
Inference uses $L=32$ over the same range with
$\Delta T_{\mathrm{eval}}=0.01$, additionally including
$T_c^{\mathrm{ex}}$, before fitting the selected window.

\begin{figure*}[t]
\noindent\begin{minipage}[t]{\textwidth}
\vspace{0pt}
\makeatletter\def\@captype{figure}\makeatother
\centering
 \begin{minipage}[t]{0.32\textwidth}
 \centering
 \includegraphics[width=\linewidth]{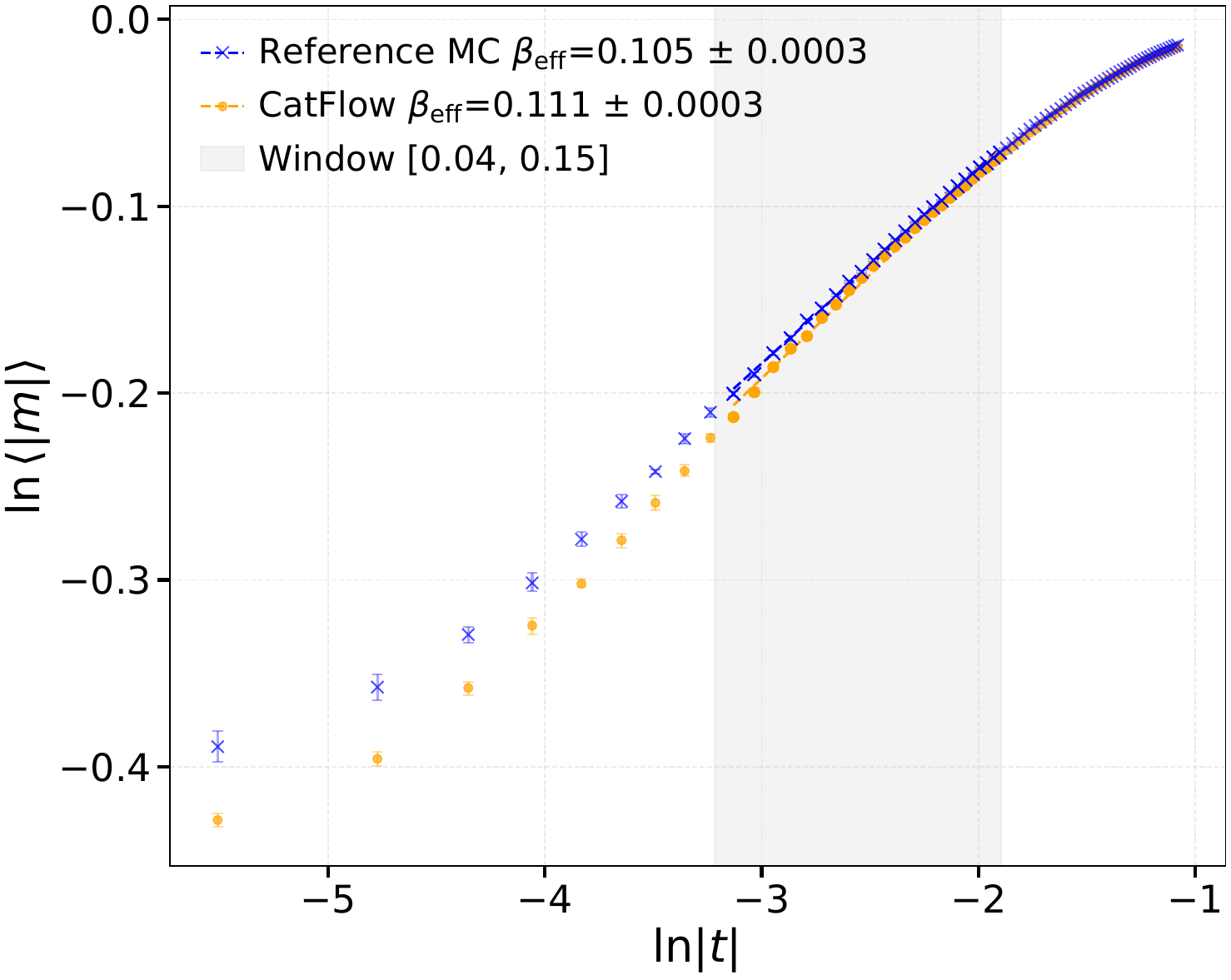}\par
 \small (a) $\beta_{\mathrm{eff}}$
 \end{minipage}\hfill
 \begin{minipage}[t]{0.32\textwidth}
 \centering
 \includegraphics[width=\linewidth]{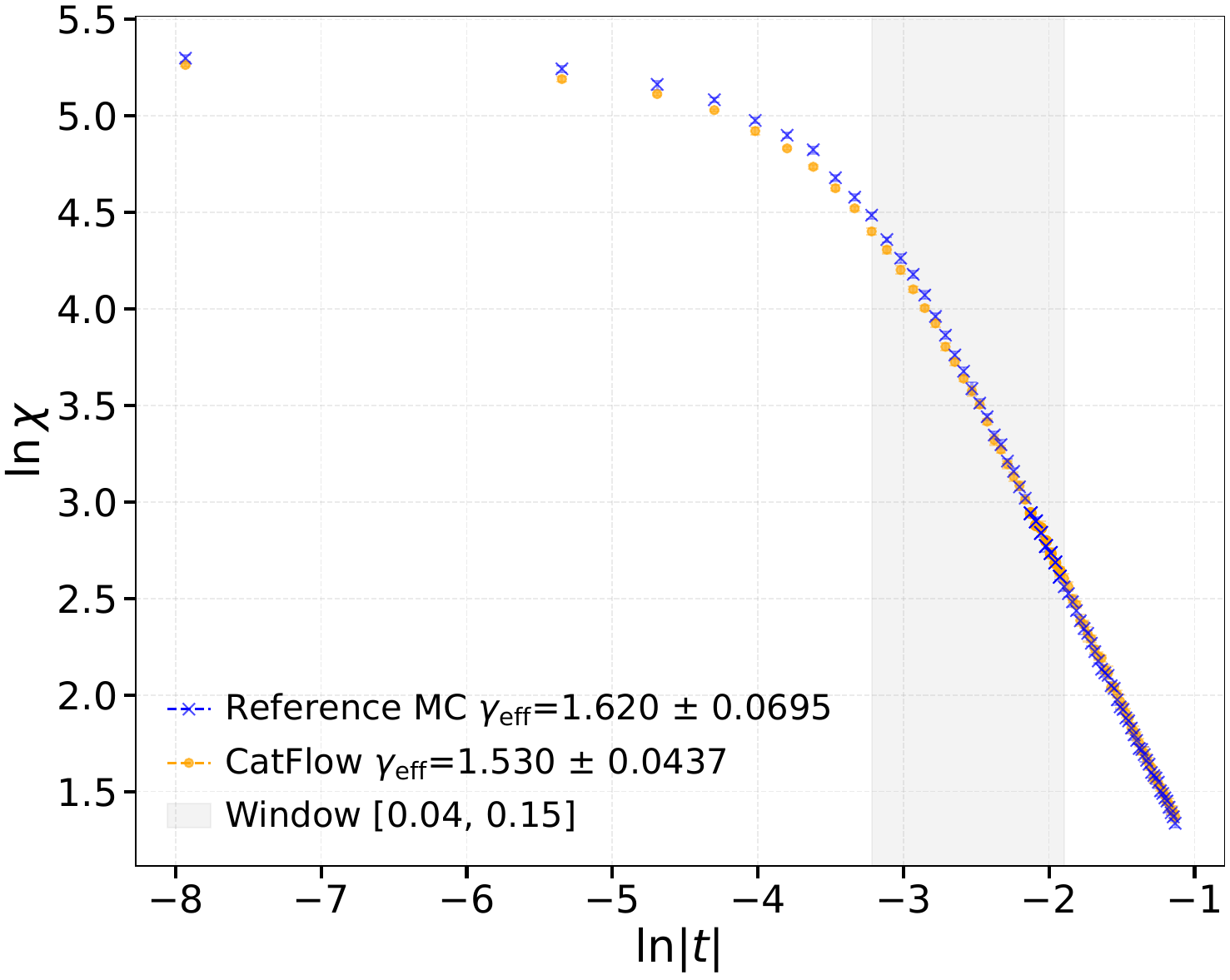}\par
 \small (b) $\gamma_{\mathrm{eff}}$
 \end{minipage}\hfill
 \begin{minipage}[t]{0.32\textwidth}
 \centering
 \includegraphics[width=\linewidth]{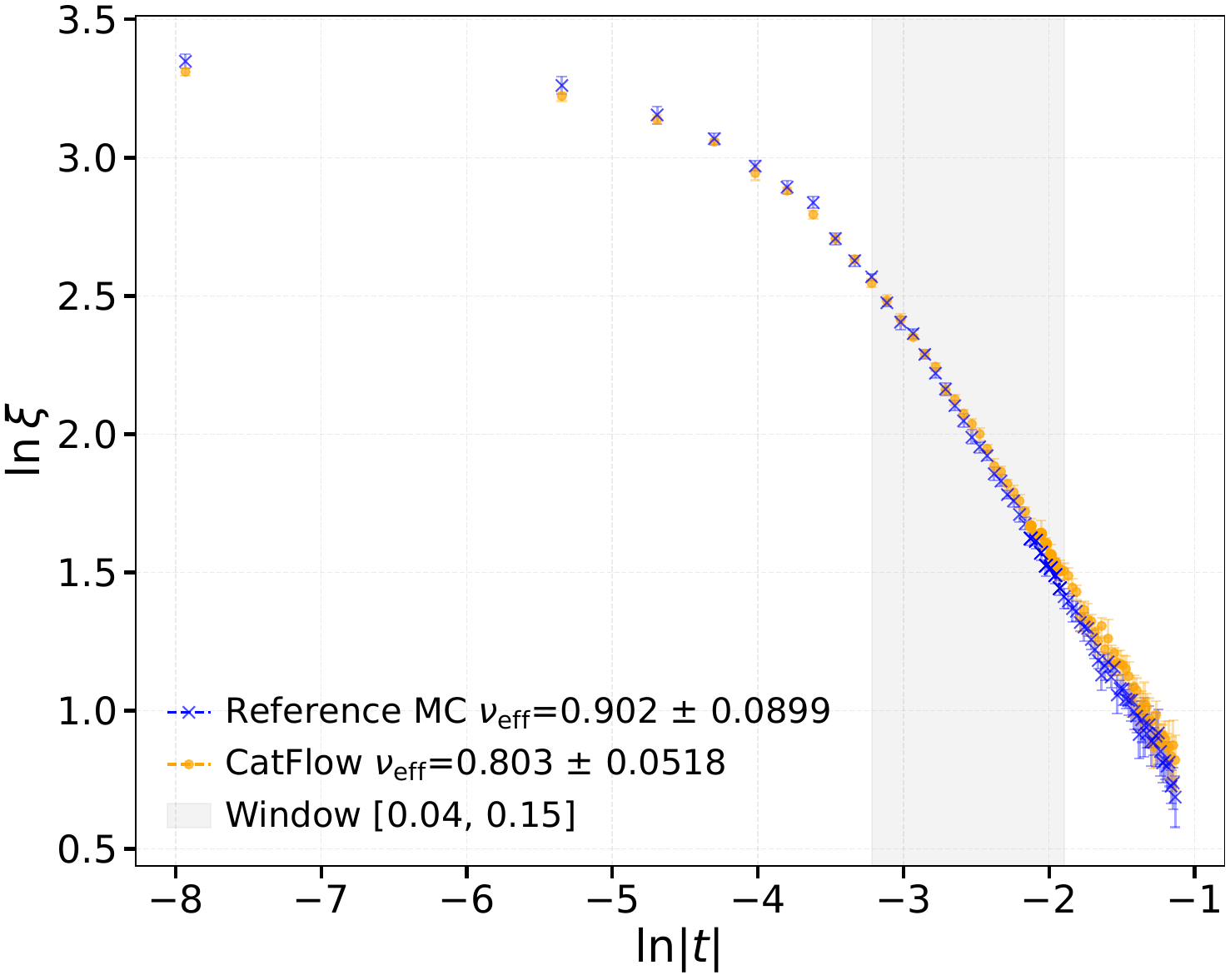}\par
 \small (c) $\nu_{\mathrm{eff}}$
 \end{minipage}
 \caption{Fixed-size Ising fits for Sec.~\ref{sec:single-size} at $L=L_{\mathrm{train}}=32$
 for a CatFlow model trained with
 $\Delta T_{\mathrm{train}}=0.50$, corresponding to the sparse
 training condition included in Fig.~\ref{fig:paired-errors}.
 Panels show (a) absolute magnetization below $T_c^{\mathrm{ex}}$,
 (b) susceptibility computed from the variance of signed
 magnetization above $T_c^{\mathrm{ex}}$, (c) second-moment
 correlation length above $T_c^{\mathrm{ex}}$. Blue crosses denote reference MC
 and orange circles denote CatFlow. Gray shading indicates
 the reduced-temperature window, and dashed lines show the fits
 to the selected temperatures. Error bars show pointwise $95\%$
 bootstrap intervals, and the uncertainties in the legends are
 bootstrap standard deviations of the fitted slopes. We resample whole runs
 with different seeds separately for CatFlow and MC.}
 \label{fig:ising-fixed-size-effective}
\end{minipage}
\end{figure*}

The fitting forms follow the critical behavior of the
two-dimensional Ising model. In the thermodynamic limit and
sufficiently close to the critical temperature,
\begin{equation}
\begin{aligned}
m_{\mathrm{sp}}&\propto(-t)^\beta &&(t<0),\\
\chi&\propto t^{-\gamma},\qquad
\xi\propto t^{-\nu} &&(t>0),
\end{aligned}
\label{eq:fixed-size-critical-forms}
\end{equation}
where $t=(T-T_c^{\mathrm{ex}})/T_c^{\mathrm{ex}}$.
The exact exponents are $\beta_{\mathrm{th}}=1/8$, $\gamma_{\mathrm{th}}=7/4$, and $\nu_{\mathrm{th}}=1$
\cite{Yang1952,WuMcCoyTracyBarouch1976}.
These exact results specify the target bulk behavior.
The use of these forms at a fixed finite $L$ requires a
separate finite-size-scaling argument
\cite{FisherBarber1972,XuSalasDeng2025}.
Neglecting subleading corrections and analytic backgrounds,
the leading susceptibility scaling form is
\begin{equation}
\chi(L,t)\simeq L^{\gamma/\nu}F_\chi(x),
\qquad x=tL^{1/\nu}.
\label{eq:fixed-size-fss-chi}
\end{equation}
Here the thermal scaling field is retained to leading order;
its nonuniversal metric factor is absorbed into the scaling
function. Above $T_c^{\mathrm{ex}}$, matching to bulk behavior
outside the finite-size rounding region requires
$F_\chi(x)\sim C_\chi x^{-\gamma}$ for large positive $x$.
Substitution gives
\begin{equation}
\begin{aligned}
\chi(L,t)\sim C_\chi L^{\gamma/\nu}
(tL^{1/\nu})^{-\gamma}
=C_\chi t^{-\gamma}.
\end{aligned}
\label{eq:fixed-size-fss-matching}
\end{equation}
Thus, a fixed-size temperature scan can approximate the bulk
power law over a window with sufficient scale separation,
$a\ll\xi_\infty(t)\ll L$, where $a$ is the lattice spacing
and $\xi_\infty$ is the bulk correlation length.
The first inequality requires proximity to criticality on
microscopic scales; the second excludes the region dominated
by finite-size rounding. Moving farther from $T_c^{\mathrm{ex}}$
without retaining the first condition does not justify the
power law. This matching regime and the finite-size rounding
window are discussed explicitly by Xu et al.
\cite{XuSalasDeng2025}.

The same argument applies to the other observables:
\begin{equation}
\begin{aligned}
\langle|m|\rangle(L,t)&\simeq L^{-\beta/\nu}F_m(x),\\
\xi(L,t)&\simeq L F_\xi(x).
\end{aligned}
\label{eq:fixed-size-fss-m-xi}
\end{equation}
Below the transition, $F_m(x)\sim C_m(-x)^\beta$ yields
$\langle|m|\rangle\sim C_m(-t)^\beta$; above it,
$F_\xi(x)\sim C_\xi x^{-\nu}$ yields
$\xi\sim C_\xi t^{-\nu}$. These are the fixed-size matching
conditions underlying Eq.~\eqref{eq:fixed-size-critical-forms}.
We use absolute magnetization because the signed mean can
vanish in a finite zero-field system through spin-inversion
symmetry \cite{Binder1981}. The susceptibility instead uses
the variance of signed magnetization, rather than the
variance of $|m|$ used in Fig.~\ref{fig:paired-errors}.

The opposite limit, $t\to0$ at fixed $L$, gives $x\to0$ and
\begin{equation}
\chi(L,0)\simeq L^{\gamma/\nu}F_\chi(0).
\label{eq:fixed-size-fss-rounding}
\end{equation}
For finite $F_\chi(0)$, the susceptibility remains finite.
Consequently, including the points closest to the critical
temperature in a bulk power-law fit can introduce a
finite-size bias rather than improve the estimate.

Within the matching regime, taking logarithms gives
\begin{equation}
\begin{aligned}
\ln\langle|m|\rangle&\simeq\ln C_m+\beta\ln(-t),\\
\ln\chi&\simeq\ln C_\chi-\gamma\ln t,\\
\ln\xi&\simeq\ln C_\xi-\nu\ln t.
\end{aligned}
\label{eq:fixed-size-log-fits}
\end{equation}
We therefore fit $\ln Q=a_Q+p_Q\ln|t|$ by unweighted
ordinary least squares, obtaining
$\beta_{\mathrm{eff}}=p_m$, $\gamma_{\mathrm{eff}}=-p_\chi$,
and $\nu_{\mathrm{eff}}=-p_\xi$ from the respective slopes.
Residual corrections and a finite fitting window can shift
these slopes, so they are reported as effective exponents.
The bulk forms provide the equilibrium benchmark for these fits.

We use the window $0.04\le|t|\le0.15$. For the susceptibility
and correlation-length fits, the selected temperatures
satisfy $2\le\xi\le L/6$ for both MC and CatFlow.
This screen seeks to reduce lattice-scale effects and the
influence of correlations approaching the system size.
At $L=32$, the finite-system $\xi$ provides a practical screen for
the effective-exponent fitting window.
The reported susceptibility and correlation-length fits use
seven selected temperatures. The narrower window
$0.025\le|t|\le0.10$ contains none of these selected temperatures. The magnetization fit uses the stated
temperature window without this correlation-length screen
and is treated as an exploratory finite-window comparison.

As shown in Fig.~\ref{fig:ising-fixed-size-effective}(a),
CatFlow gives $\beta_{\mathrm{eff}}\simeq0.111$, below the
exact value $1/8$. Figures~\ref{fig:ising-fixed-size-effective}(b)
and~\ref{fig:ising-fixed-size-effective}(c) give
$\gamma_{\mathrm{eff}}\simeq1.530$ and
$\nu_{\mathrm{eff}}\simeq0.803$, also below their exact values.
Within the selected window, the fitted power laws thus have
smaller exponent magnitudes than the corresponding asymptotic
forms. A constant multiplicative change in an observable
would shift its logarithmic intercept without changing its
slope; these deviations concern temperature dependence.

Table~\ref{tab:effective-main} summarizes the fits.
The MC baseline is closer to theory for $\gamma_{\mathrm{eff}}$ and
$\nu_{\mathrm{eff}}$, whereas CatFlow is closer for
$\beta_{\mathrm{eff}}$. 

\begin{samepage}
For each effective exponent $x$, the absolute relative deviation
from its theoretical value is
\begin{equation}
\delta_{s,\mathrm{th}}=100
\frac{|x_s-x_{\mathrm{th}}|}{|x_{\mathrm{th}}|},\quad s\in\{\mathrm{MC},\mathrm{CF}\}.
\label{eq:fixed-size-relative-errors}
\end{equation}
\end{samepage}
The deviations are $11.15\%$, $12.56\%$, and $19.71\%$ for
$\beta_{\mathrm{eff}}$, $\gamma_{\mathrm{eff}}$, and
$\nu_{\mathrm{eff}}$, respectively. They include finite-size
and fitting-window effects as well as any discrepancy in
the generated distribution.
We estimate statistical uncertainty by bootstrap resampling
of whole sampling runs separately for MC and CatFlow and refitting
each resampled curve \cite{Efron1979}. The reported uncertainties are bootstrap
standard deviations of the fitted effective exponents,
not $95\%$ confidence intervals. They do not include
systematic effects from the fitting window, finite size,
or numerical integration.

\section{Magnetization distributions, Binder~cumulants, and spatial correlations}\label{app:observables}\label{app:jsd}
We detail the tests outlined in Sec.~\ref{back:transfer-method}.
The Jensen--Shannon divergence in Sec.~\ref{sec:distribution-transfer}
(Fig.~\ref{fig:size-transfer-errors}) compares signed-magnetization
distributions. We also test the Binder cumulant and spatial
correlations under size transfer
(Sec.~\ref{sec:discussion-size}).\par The Binder ratio
$U_4=1-\langle m^4\rangle/(3\langle m^2\rangle^2)$ is calculated within
each run before averaging \cite{Binder1981,SalasSokal2000}.
\begin{figure}[!t]
\centering
\includegraphics[width=\linewidth]{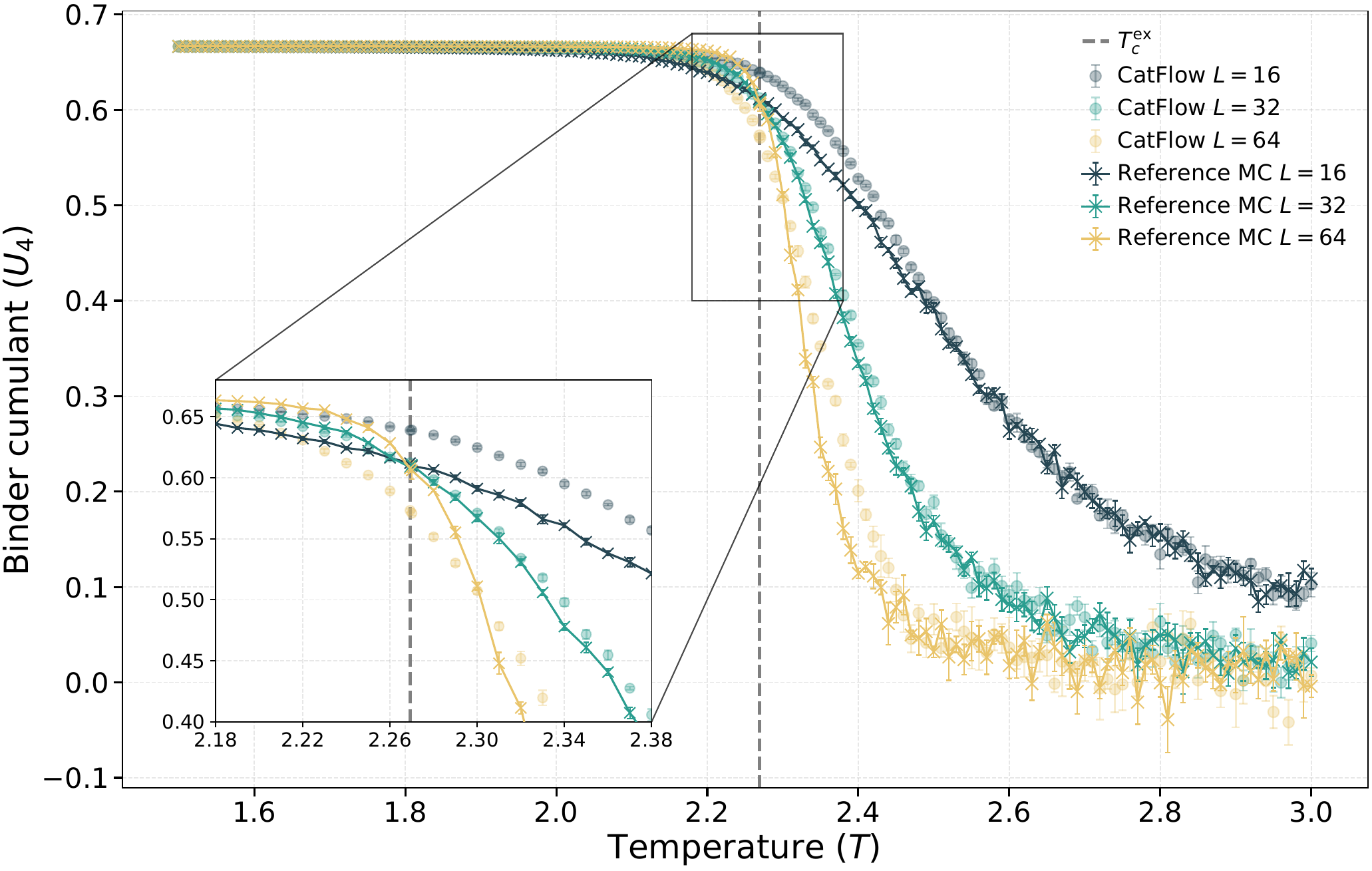}
\caption{Binder cumulant $U_4(T)$ for Ising size transfer (Sec.~\ref{sec:distribution-transfer}) at
$L_{\mathrm{train}}=32$ and evaluation sizes $L=16,32,64$, compared with
matched-size reference MC. Circles denote CatFlow and crosses connected by
lines denote MC; colors identify sizes. Points and bars give the mean and SEM of the
cumulants across runs with different seeds for each source. The dashed
line marks the exact critical temperature; the lower-left inset enlarges
$2.18\le T\le2.38$.}
\label{fig:ising-transfer-diagnostics}
\label{fig:ising-binder}
\end{figure}
Near the reference transition temperature, CatFlow's Binder ratio is
higher than MC at $L=16$, close at $L=32$, and lower at $L=64$.
Within $2.18\le T\le2.38$, adjacent MC sizes have candidate crossings,
while no clear common crossing is found for CatFlow.

\begin{figure*}[!t]
\centering
\begin{minipage}[t]{0.32\textwidth}
\centering
\includegraphics[width=\linewidth]{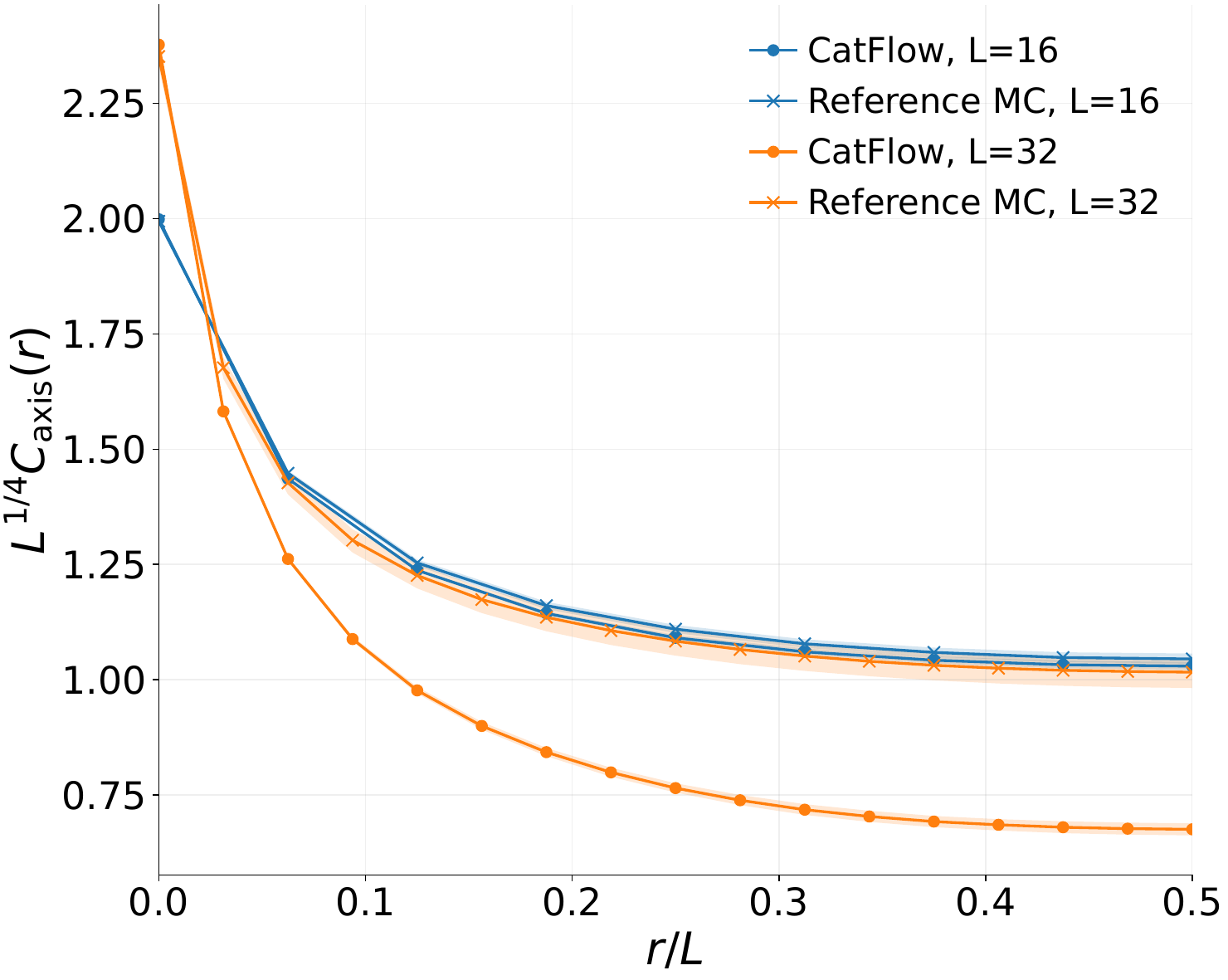}\par
{\small (a) $L_{\mathrm{train}}=16$\par}
\end{minipage}
\hfill
\begin{minipage}[t]{0.32\textwidth}
\centering
\includegraphics[width=\linewidth]{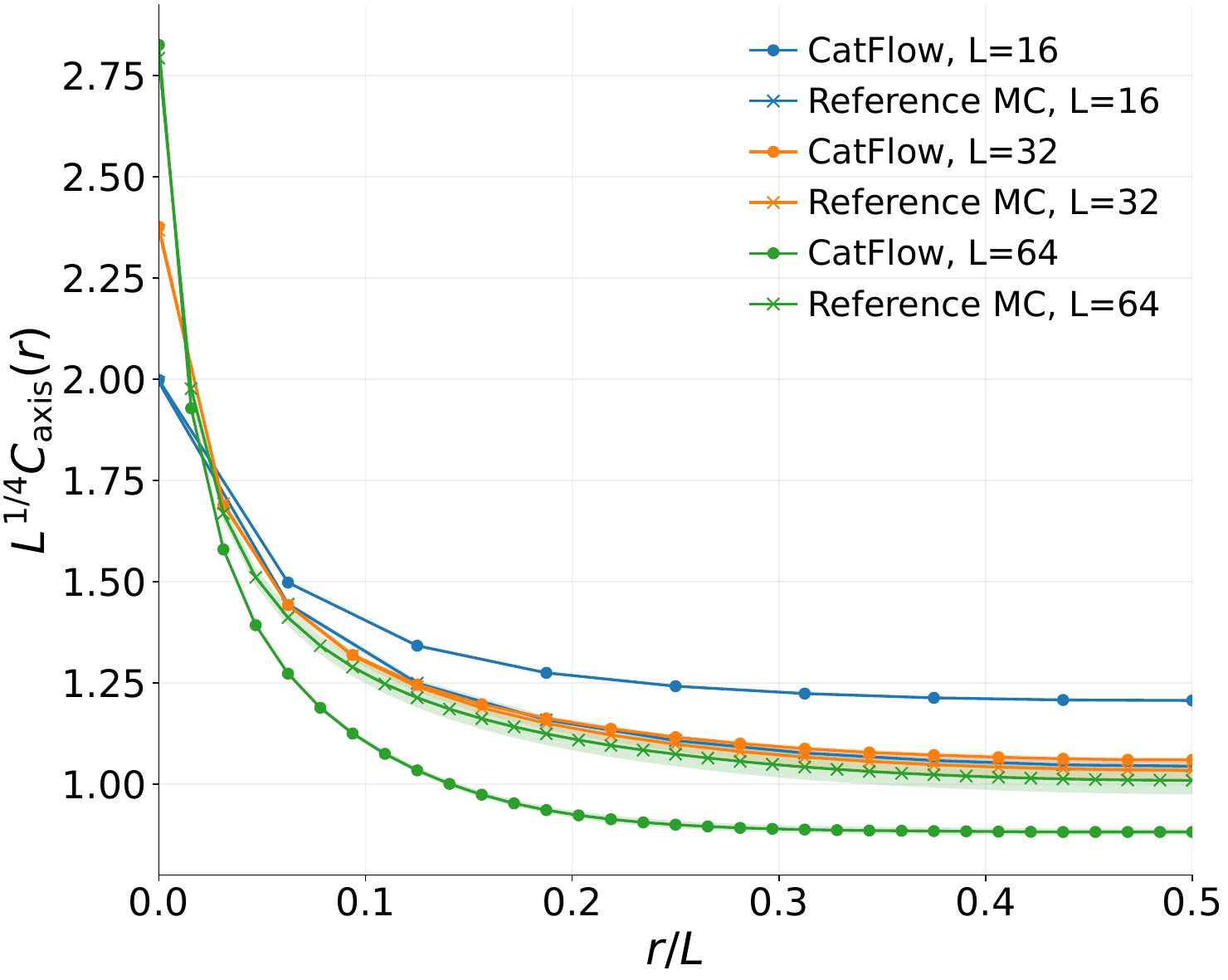}\par
{\small (b) $L_{\mathrm{train}}=32$\par}
\end{minipage}
\hfill
\begin{minipage}[t]{0.32\textwidth}
\centering
\includegraphics[width=\linewidth]{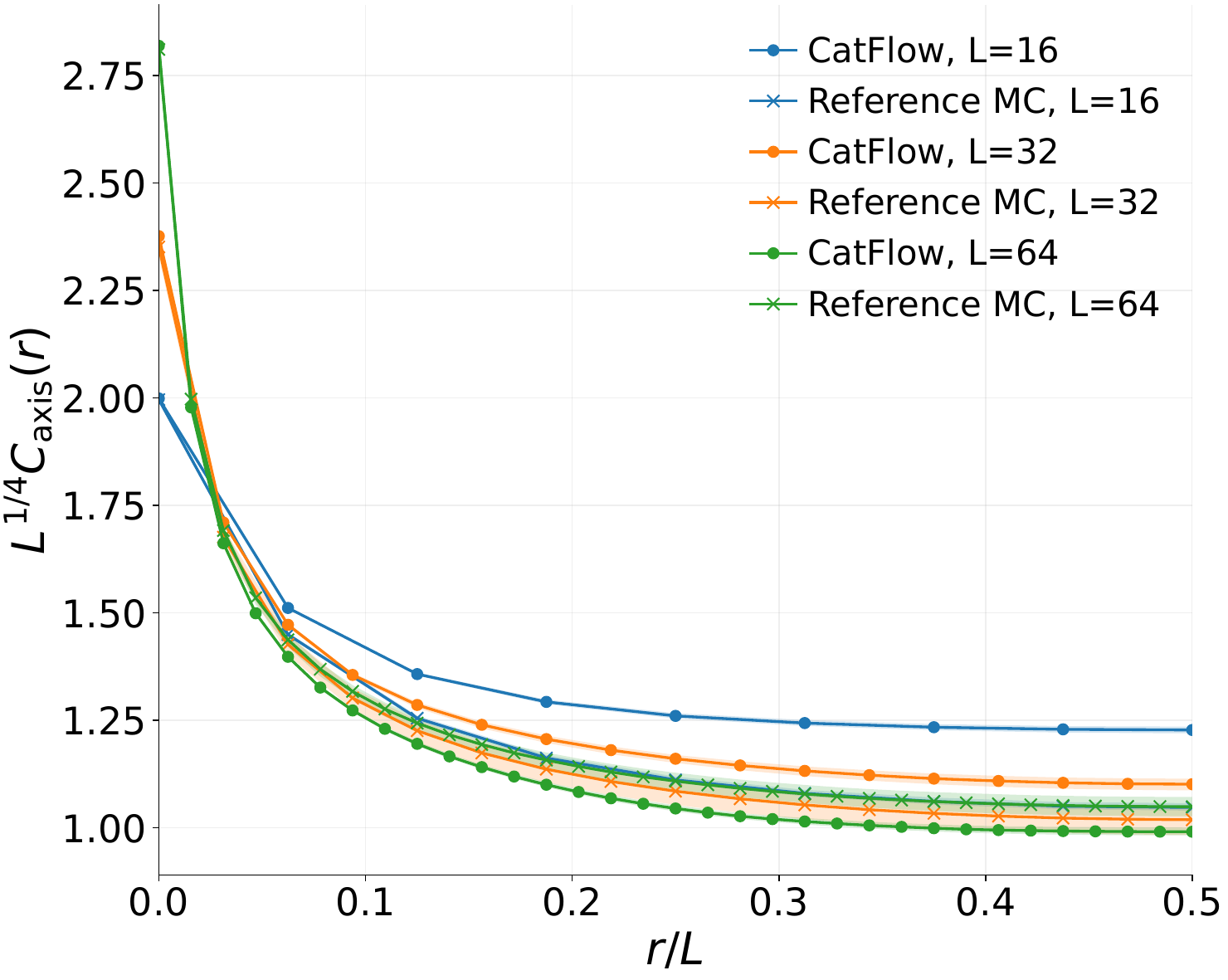}\par
{\small (c) $L_{\mathrm{train}}=64$\par}
\end{minipage}
\par\medskip
\begin{minipage}[t]{0.32\textwidth}
\centering
\includegraphics[width=\linewidth]{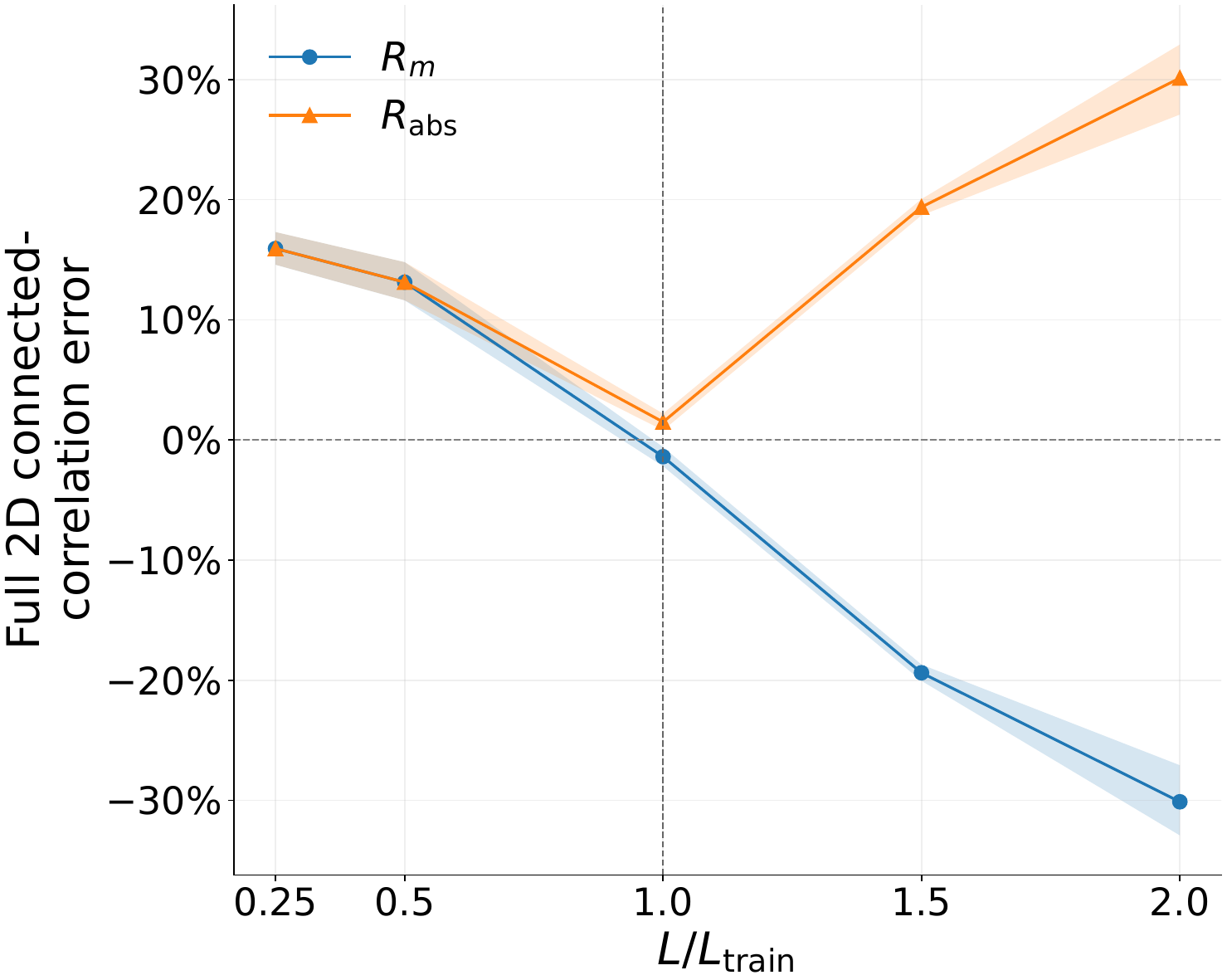}\par
{\small (d) $L_{\mathrm{train}}=16$\par}
\end{minipage}
\hfill
\begin{minipage}[t]{0.32\textwidth}
\centering
\includegraphics[width=\linewidth]{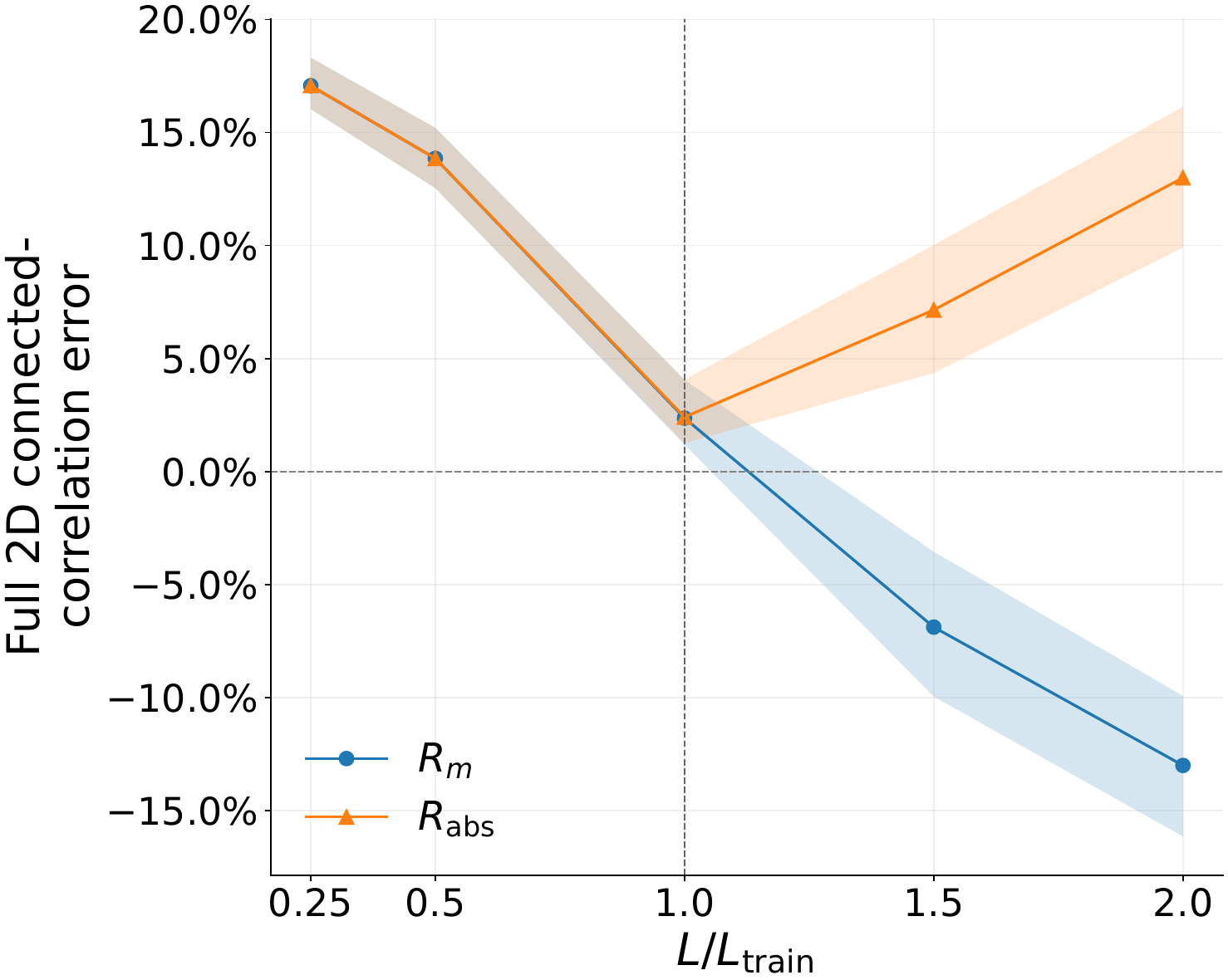}\par
{\small (e) $L_{\mathrm{train}}=32$\par}
\end{minipage}
\hfill
\begin{minipage}[t]{0.32\textwidth}
\centering
\includegraphics[width=\linewidth]{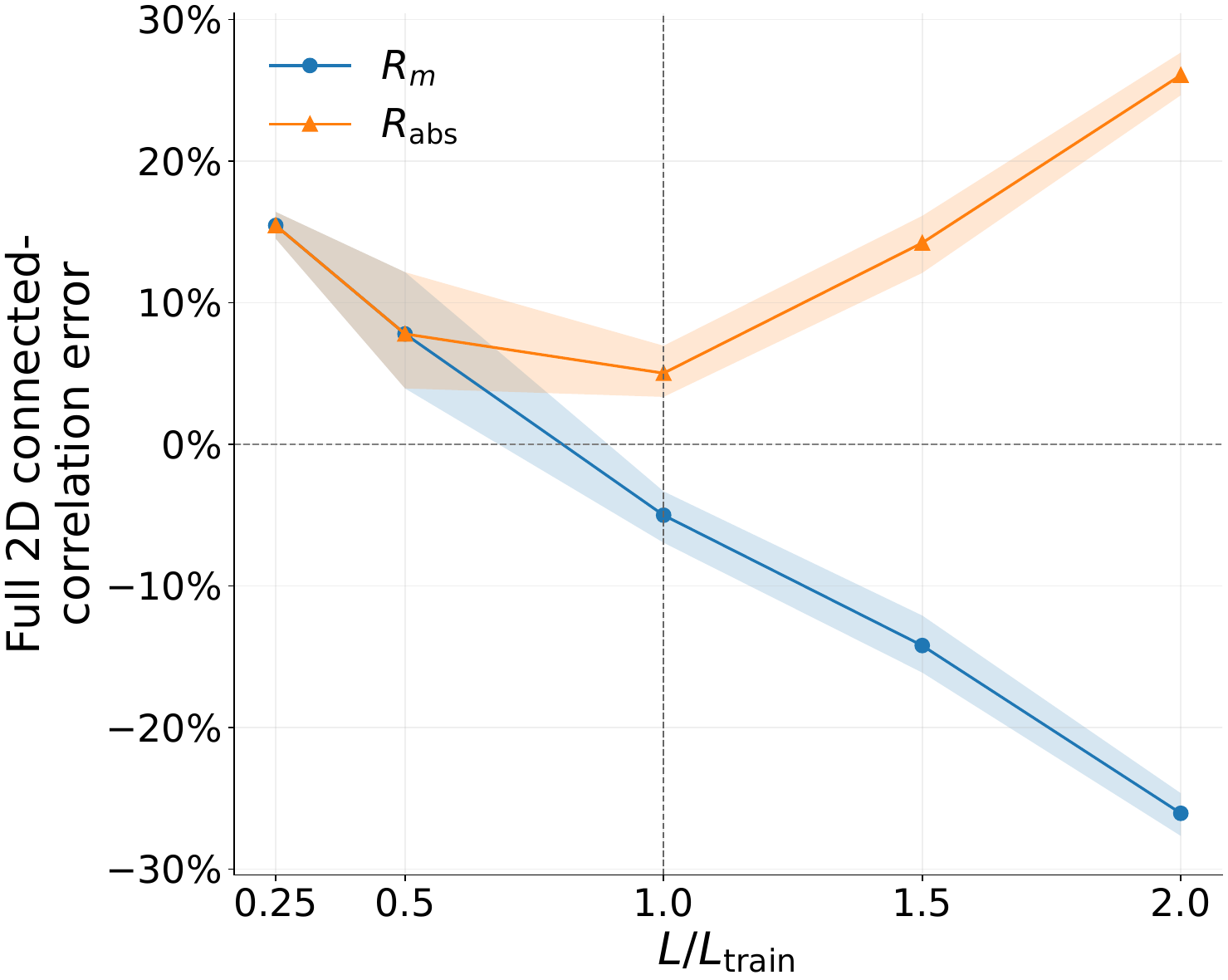}\par
{\small (f) $L_{\mathrm{train}}=64$\par}
\end{minipage}
\par\medskip
\caption{Ising spatial-correlation diagnostics (Sec.~\ref{sec:distribution-transfer}) for
$L_{\mathrm{train}}=16$, $32$, and $64$ from left to right.
(a)--(c) Axial connected profiles $L^{1/4}C_{\mathrm{axis}}(r)$ versus $r/L$
near the exact critical temperature, including zero displacement.
Colors identify evaluation sizes; solid lines with circles denote CatFlow,
and lines with crosses denote reference MC.
(d)--(f) Signed correlation-sum discrepancy $R_m$ and normalized summed
absolute error $R_{\mathrm{abs}}$ versus $L/L_{\mathrm{train}}$.
Both sum over all two-dimensional periodic displacements and use the MC
connected-correlation sum as denominator. Circles and triangles denote
$R_m$ and $R_{\mathrm{abs}}$, respectively. Dashed lines mark zero error and the training
size. We average estimates across runs with different seeds.
Shading shows pointwise $95\%$ bootstrap percentile intervals
obtained by resampling matched CatFlow--MC run pairs~\cite{Efron1979}.
Each training size uses its own matched CatFlow--MC comparison.
Definitions are given in Eq.~\eqref{eq:appendix-correlation-errors}.}
\label{fig:ising-spatial-transfer}
\label{fig:ising-correlation-transfer-errors}
\end{figure*}

For connected correlations we use
\begin{equation}
C(\mathbf r)=N^{-1}\sum_i[\langle s_is_{i+\mathbf r}\rangle
-\langle s_i\rangle\langle s_{i+\mathbf r}\rangle].
\end{equation}
The full sum is $N\operatorname{Var}(m)$, involving signed $m$.
Figure~\ref{fig:ising-spatial-transfer} compares the spatial diagnostics
across the three training sizes.
With $\delta C=C_{\mathrm{CF}}-C_{\mathrm{MC}}$, define
\begin{equation}
R_m=\frac{\sum_{\mathbf r}\delta C}{\sum_{\mathbf r}C_{\mathrm{MC}}},\qquad
R_{\mathrm{abs}}=\frac{\sum_{\mathbf r}|\delta C|}{\sum_{\mathbf r}C_{\mathrm{MC}}}.
\label{eq:appendix-correlation-errors}
\end{equation}
All displacements are included. The sum is overestimated at smaller
sizes and underestimated under enlargement. The factor $L^{1/4}$ uses the exact Ising exponent $\eta = 1/4$ for display only.

JSD is $\tfrac12D_{\mathrm{KL}}(P\Vert R)+\tfrac12D_{\mathrm{KL}}(Q\Vert R)$,
where $R=(P+Q)/2$, and is bounded by $\ln2$. It measures marginal
shape differences rather than full configuration-distribution fidelity.

\section{Finite-size scaling with data-driven~critical~exponents}
\label{app:dm-fss}

We detail the two steps in Sec.~\ref{back:tc-exponents}. We estimate $\nu_s$ from
$D_{m,s}$ and extrapolate the susceptibility peaks at $L=16,20,24,28,32$
($L_{\mathrm{train}}=32$). Section~\ref{sec:discussion-size} interprets these fits.
Appendix~\ref{app:effective} treats the single-size case. Appendix~\ref{app:shift-scan} tests
the sensitivity to $p$ reported in Secs.~\ref{sec:introduction} and~\ref{back:tc-scan}.

\subsection{Finite-size scaling and uncertainty estimation}
For each $s\in\{\mathrm{MC},\mathrm{CF}\}$, we average the magnetic
moments over runs at each size and temperature and compute
\begin{equation}
\begin{aligned}
m_s(T,L)&=\langle|m|\rangle_s,\\
\chi_s(T,L)&=\frac{L^2}{T}
\left[\langle m^2\rangle_s-\langle|m|\rangle_s^2\right],\\
D_{m,s}(T,L)&=\left|\partial_T\ln\langle m^2\rangle_s\right|.
\end{aligned}
\label{eq:dm-scaling-observables}
\end{equation}
Here $m$ inside the averages is the signed Ising magnetization
or the normalized Potts order parameter $m_{\mathrm P}$. We use no energy,
Hamiltonian estimator, or Binder ratio. The size dependence of
the peak height of $D_{m,s}$ gives $1/\nu_s$
\cite{FerrenbergLandau1991}. We estimate the derivative by
fitting a local cubic to $\ln\langle m^2\rangle_s$ with
a temperature half-window of $0.04$.
Both $D_m$ and susceptibility peaks are refined by a quadratic
through the grid maximum and its two neighbors. Boundary,
nonconcave, or otherwise unresolved peaks are rejected.

We estimate the exponents for each source by unweighted
logarithmic regression \cite{FisherBarber1972},
\begin{equation}
\begin{aligned}
m_s(T_c^{\mathrm{ex}},L)&\simeq A_{m,s}L^{-b_s},\\
\chi_{s,\max}(L)&\simeq A_{\chi,s}L^{g_s},\\
D_{m,s,\max}(L)&\simeq A_{D,s}L^{p_s}.
\end{aligned}
\label{eq:dm-primary-scaling}
\end{equation}
We linearly interpolate $m_s(T,L)$ at $T_c^{\mathrm{ex}}$ for the magnetization fit.
The fits impose no exact value on $\nu_s$ or $T_{c,s}^\infty$.
The fitted powers give
\begin{equation}
\nu_s=1/p_s,\quad \beta_s=b_s\nu_s,\quad
\gamma_s=g_s\nu_s.
\label{eq:dm-derived-exponents}
\end{equation}

We use six Ising runs at $\Delta T_{\mathrm{train}}=0.05$ and
three runs per Potts model and source. We resample whole runs to preserve each temperature
scan, using the same indices across sizes and
observables~\cite{Efron1979}.
For each of $500$ Ising draws and all $3^3=27$ ordered Potts
resamples, we recompute the moment curves, peaks, $\nu_s$,
$\beta_s$, $\gamma_s$, and $T_{c,s}^\infty$.
Uncertainties are bootstrap standard deviations for the
retained runs and chosen fits.
The tabulated differences are $\delta_{\mathrm{CF,MC}}=100|x_{\mathrm{CF}}-x_{\mathrm{MC}}|/|x_{\mathrm{MC}}|$.

\cfRestoreDisplaySpacing\linespread{1}\selectfont\onecolumngrid
\subsection{Critical exponents of the Ising and Potts models}
Figure~\ref{fig:dm-grouped-ising-q2} collects the Ising and Potts
$q=2,3,4$ fits in a common three-column layout. Each row is one
model. From left to right, the panels show magnetization at the
reference transition temperature, the susceptibility peak, and the
$D_m$ peak. The slopes are $-b_s$, $g_s$, and $p_s$ in
Eq.~\eqref{eq:dm-primary-scaling}. Comparing these slopes separates
differences in the fitted ratios from differences in
the derived critical exponents.

The CatFlow estimates of $\gamma/\nu$ agree more closely with MC
than those of $\beta/\nu$. The $D_m$ column determines
$\nu_s$, which enters both conversions in
Eq.~\eqref{eq:dm-derived-exponents}. Thus a difference between
$\nu_{\mathrm{CF}}$ and $\nu_{\mathrm{MC}}$ affects both $\beta_s$ and $\gamma_s$
even if the fitted ratios are close.
Table~\ref{tab:dm-critical-summary}, following the scaling figures,
summarizes these converted estimates and their sampling errors.

For $q=4$, we also retain the leading-logarithm prescription
\cite{SalasSokal1997},
\begin{equation}
\begin{aligned}
m_s(T_c^{\mathrm{ex}},L)&\simeq A_{m,s}L^{-b_s}(\ln L)^{-1/16},\\
\chi_{s,\max}(L)&\simeq A_{\chi,s}L^{g_s}(\ln L)^{-1/8},\\
D_{m,s,\max}(L)&\simeq A_{D,s}L^{p_s}(\ln L)^{-3/4}.
\end{aligned}
\label{eq:dm-log-scaling}
\end{equation}
The logarithmic powers are fixed and the size powers are fitted.
Figure~\ref{fig:dm-grouped-q4-log} uses the same measured points as
the pure-power $q=4$ row in
Fig.~\ref{fig:dm-grouped-ising-q2}. CatFlow gives
$\nu_{\mathrm{CF}}=0.9171(26)$ with logarithms, compared with
$1.1780(43)$ under the pure-power prescription.

\par\addvspace{8pt}
\noindent\begin{minipage}{\textwidth}
\makeatletter\def\@captype{figure}\makeatother
\centering
\includegraphics[width=0.98\textwidth]{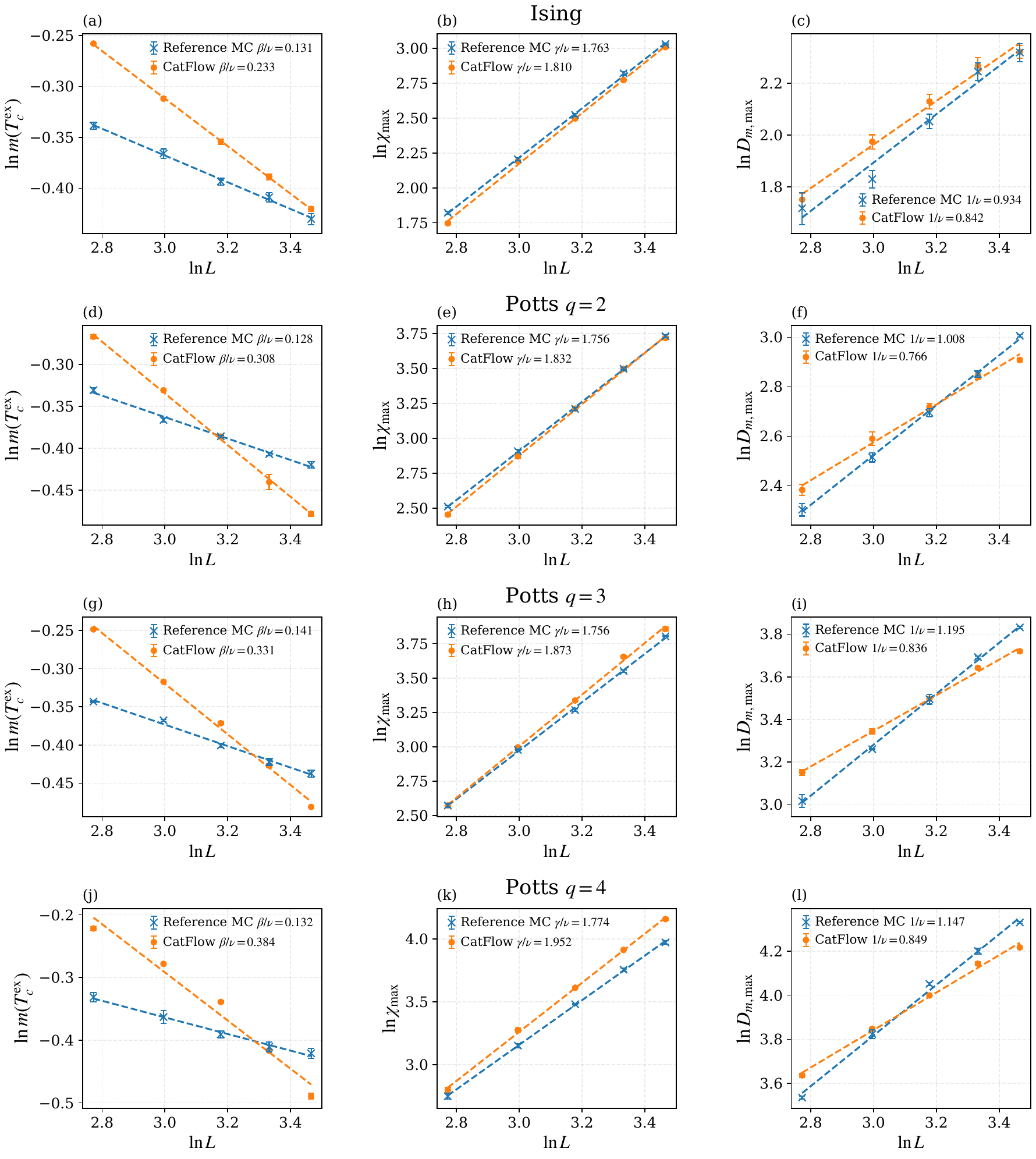}
\caption{Finite-size critical behavior in a common three-column layout.
Rows from top to bottom show Ising and Potts $q=2,3,4$.
Columns show $m_s(T_c^{\mathrm{ex}},L)$, $\chi_{s,\max}(L)$, and
$D_{m,s,\max}(L)$ on logarithmic axes. Blue crosses denote reference MC and
orange circles denote CatFlow. Dashed curves fit
Eq.~\eqref{eq:dm-primary-scaling}. Legends identify the source and give $\beta_s/\nu_s$,
$\gamma_s/\nu_s$, and $1/\nu_s$. We bootstrap whole runs with different
seeds for each source. Error bars show one bootstrap standard deviation
with endpoints transformed to the log scale.
All panels use $L=16,20,24,28,32$.}
\label{fig:dm-grouped-ising-q2}
\label{fig:dm-grouped-q3-q4}
\end{minipage}\par\addvspace{8pt}

\par\addvspace{10pt}
\noindent\begin{minipage}{\textwidth}
\makeatletter\def\@captype{figure}\makeatother

\centering
\includegraphics[width=\textwidth]{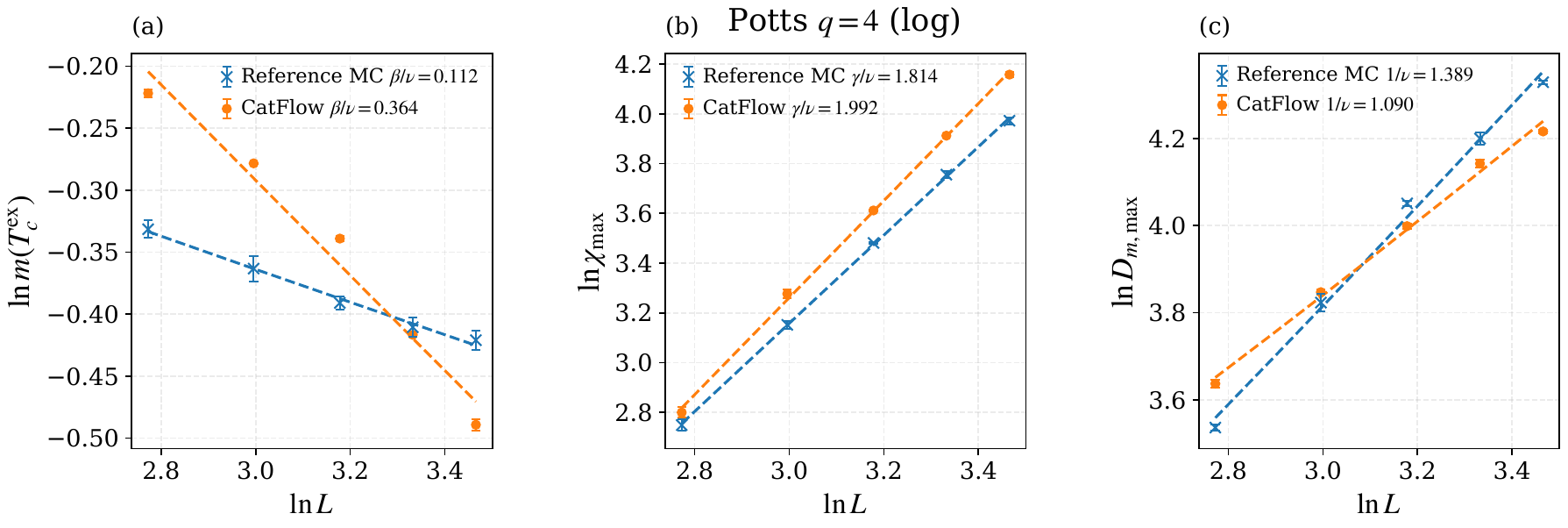}
\caption{Potts $q=4$ with the logarithmic factors in
Eq.~\eqref{eq:dm-log-scaling}. Columns and colors follow
Fig.~\ref{fig:dm-grouped-ising-q2}; measured points match the
$q=4$ row in Fig.~\ref{fig:dm-grouped-q3-q4}. The same runs, each with its own seed, yield the same bootstrap standard deviations.
Legends give the fitted exponents with logarithmic corrections.}
\label{fig:dm-grouped-q4-log}

\end{minipage}\par\addvspace{10pt}

The same measured points are used for the two $q=4$ prescriptions,
so their difference comes from the scaling form rather than a new
configuration ensemble.

\par\addvspace{10pt}
\noindent\begin{minipage}{\textwidth}
\makeatletter\def\@captype{table}\makeatother

\caption{Critical exponents from the grouped scaling fits in Sec.~\ref{back:tc-exponents}.
Each source uses its own $D_m$ estimate of $\nu$ to obtain $\beta$ and $\gamma$.
For $q=4$, log denotes the prescription in Eq.~\eqref{eq:dm-log-scaling}.
Numbers in parentheses give bootstrap standard deviations in the last
digits of each estimate. The final column gives the absolute relative
CatFlow--MC difference in percent.}
\label{tab:dm-critical-summary}
\centering\footnotesize\setlength{\tabcolsep}{5pt}
\begin{tabular}{llcccc}
\hline\hline
Model & Quantity & Theory & MC & CatFlow & $\delta_{\mathrm{CF,MC}}$ (\%)\\
\hline
Ising & $\beta$ & $1/8$ & $0.140(15)$ & $0.277(15)$ & 97.3 \\
 & $\gamma$ & $7/4$ & $1.89(13)$ & $2.15(12)$ & 13.9 \\
 & $\nu$ & $1$ & $1.071(73)$ & $1.188(68)$ & 11.0 \\
\hline
Potts $q=2$ & $\beta$ & $1/8$ & $0.1270(87)$ & $0.403(16)$ & 217.0 \\
 & $\gamma$ & $7/4$ & $1.743(50)$ & $2.39(13)$ & 37.3 \\
 & $\nu$ & $1$ & $0.992(38)$ & $1.306(59)$ & 31.6 \\
\hline
Potts $q=3$ & $\beta$ & $1/9$ & $0.1176(80)$ & $0.3965(67)$ & 237.1 \\
 & $\gamma$ & $13/9$ & $1.469(62)$ & $2.240(54)$ & 52.5 \\
 & $\nu$ & $5/6$ & $0.837(29)$ & $1.196(24)$ & 43.0 \\
\hline
Potts $q=4$ & $\beta$ & $1/12$ & $0.115(16)$ & $0.4526(62)$ & 292.0 \\
 & $\gamma$ & $7/6$ & $1.546(47)$ & $2.299(29)$ & 48.7 \\
 & $\nu$ & $2/3$ & $0.872(20)$ & $1.1780(43)$ & 35.1 \\
\hline
Potts $q=4$ (log) & $\beta$ & $1/12$ & $0.081(12)$ & $0.3339(45)$ & 312.7 \\
 & $\gamma$ & $7/6$ & $1.307(34)$ & $1.827(24)$ & 39.8 \\
 & $\nu$ & $2/3$ & $0.720(14)$ & $0.9171(26)$ & 27.4 \\
\hline
\hline
\end{tabular}

\end{minipage}\par\addvspace{10pt}

\subsection{\texorpdfstring{Extrapolating $T_c^\infty$ with fitted $\nu$}{Extrapolating Tc∞ with fitted ν}}
For each source, we fix $\nu_s$ at the value obtained from $D_{m,s}$ and fit
\begin{equation}
T_{\chi,s}^*(L)=T_{c,s}^\infty+a_s L^{-1/\nu_s},
\label{eq:dm-tc-fit}
\end{equation}
with free intercept and amplitude for Ising and Potts $q=2,3,4$. The
$q=4$ logarithmic alternative replaces the shift variable by
$L^{-1/\nu_s}(\ln L)^{3/4}$. Neither fit imposes
$T_c^{\mathrm{ex}}$.

Figure~\ref{fig:dm-grouped-tc} shows CatFlow only, while
Table~\ref{tab:dm-tc-summary} retains the matched MC comparison.
Across the five fits, including both prescriptions
for $q=4$, the absolute relative differences from the corresponding MC estimates are
$97.3\%$--$312.7\%$ for $\beta_{\mathrm{CF}}$, $13.9\%$--$52.5\%$ for
$\gamma_{\mathrm{CF}}$, and $11.0\%$--$43.0\%$ for $\nu_{\mathrm{CF}}$
(Table~\ref{tab:dm-critical-summary}). The corresponding differences
in $T_c^\infty$ are $1.65\%$--$2.08\%$.
\par\addvspace{10pt}
\noindent\begin{minipage}{\textwidth}
\makeatletter\def\@captype{figure}\makeatother

\centering
\includegraphics[width=\textwidth]{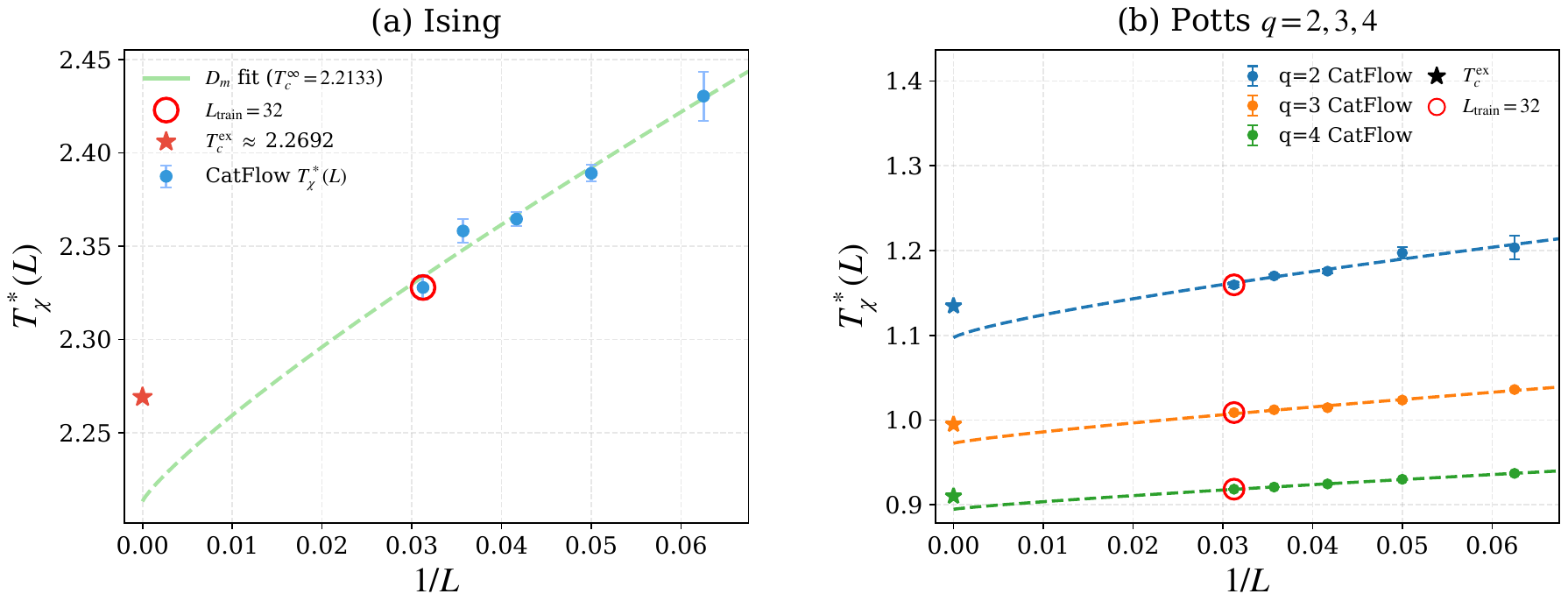}
\caption{CatFlow thermodynamic-limit extrapolations using the
exponent $\nu_{\mathrm{CF}}$ from $D_{m,\mathrm{CF}}$ for (a) Ising and (b) Potts $q=2$--$4$.
Points give susceptibility-peak temperatures. Error bars show
bootstrap standard deviations from resampling whole inference runs
with different seeds. Curves use Eq.~\eqref{eq:dm-tc-fit}.
Red rings mark $L=32$. Stars at $1/L=0$ show exact
reference temperatures. The Potts panel uses the common
pure-power prescription; the $q=4$ logarithmic intercept is
reported separately in Table~\ref{tab:dm-tc-summary}.}
\label{fig:dm-grouped-tc}

\end{minipage}\par\addvspace{10pt}

All five CatFlow intercepts lie below their matched MC estimates
(Table~\ref{tab:dm-tc-summary}). At $q=3$, the relative difference between
$\nu_{\mathrm{CF}}$ and $\nu_{\mathrm{MC}}$ reaches its maximum of $43.0\%$, while the difference
between $T_{c,\mathrm{CF}}^\infty$ and $T_{c,\mathrm{MC}}^\infty$ is $2.08\%$.
The bootstrap standard deviations include variation in $\nu_s$
because we repeat both fits in every draw.
\par\addvspace{5pt}
\noindent\begin{minipage}{\textwidth}
\makeatletter\def\@captype{table}\makeatother

\caption{Thermodynamic-limit transition temperatures from the
$D_{m,s}\rightarrow\nu_s\rightarrow T_{c,s}^\infty$ procedure using the
exponents in Table~\ref{tab:dm-critical-summary} (Sec.~\ref{back:tc-exponents}). Numbers in parentheses
give two-stage run-bootstrap standard deviations in the last digits
of each estimate. Exact temperatures are included for reference.
The final column gives the absolute relative CatFlow--MC difference in percent.}
\label{tab:dm-tc-summary}
\centering\footnotesize\setlength{\tabcolsep}{7pt}
\begin{tabular}{lcccc}
\hline\hline
Model & $T_c^{\mathrm{ex}}$ & $T_{c,\mathrm{MC}}^\infty$ & $T_{c,\mathrm{CF}}^\infty$ & $\delta_{\mathrm{CF,MC}}$ (\%)\\
\hline
Ising & 2.26919 & $2.260(20)$ & $2.213(24)$ & 2.07 \\
Potts $q=2$ & 1.13459 & $1.1165(53)$ & $1.097(24)$ & 1.74 \\
Potts $q=3$ & 0.99497 & $0.9933(21)$ & $0.9727(33)$ & 2.08 \\
Potts $q=4$ & 0.91024 & $0.90975(99)$ & $0.8948(17)$ & 1.65 \\
Potts $q=4$ (log) & 0.91024 & $0.90973(99)$ & $0.8947(16)$ & 1.65 \\
\hline\hline
\end{tabular}

\end{minipage}\par\vspace{-.8\baselineskip}

\subsection{\texorpdfstring{Sensitivity of $T_c^\infty$ to the shift exponent}{Sensitivity of Tc∞ to the shift exponent}}\label{app:shift-scan}
To test the sensitivity discussed in Secs.~\ref{sec:introduction}, \ref{back:tc-scan}, and~\ref{sec:discussion-size}, we use the same CatFlow peak temperatures as in Table~\ref{tab:critical-temperature-summary}
at $L=16,20,24,28,32$. In Eq.~\eqref{eq:peak-shift-fit}, we replace the model-specific $X(L)$ of Eq.~\eqref{eq:shift}
by $L^{-p}$ for all six models, omitting the logarithmic factor for Potts $q=4$. We thus fit
{%
\setlength{\abovedisplayskip}{3.5pt}
\setlength{\belowdisplayskip}{3.5pt}
\begin{equation}
T_{\chi,\mathrm{CF}}^*(L)=T_{c,\mathrm{CF}}^\infty(p)+a_{\mathrm{CF}}(p)L^{-p}.
\label{eq:trial-shift-fit}
\end{equation}}
The shift exponent $p$ controls how fast the peak temperature approaches $T_c^\infty$ as $L$ increases.
Equation~\eqref{eq:dm-tc-fit} uses $p=1/\nu_s$ from $D_{m,s}$.
Here, for each fixed $p=0.6,0.7,\ldots,3.0$, we refit only the intercept $T_{c,\mathrm{CF}}^\infty(p)$
and amplitude $a_{\mathrm{CF}}(p)$ by unweighted least squares.
For $q=5,6$, the transitions are first order and we assign no critical exponent $\nu$.

Figure~\ref{fig:tc-shift-sensitivity} compares the extrapolated temperatures with the exact values.
For Potts $q=4$ at $p=3/2$, the pure power law gives $T_{c,\mathrm{CF}}^\infty=0.9087$
($0.17\%$ error), compared with $0.9052$ ($0.56\%$ error) with the logarithmic correction.
At $p=p_{\mathrm{th}}$ for each model, the largest error remains $1.54\%$ (Potts $q=2$).

We focus on the range $1\le p\le2$, which spans the leading shift exponents
of the systems studied here. For the continuous transitions, $p=1/\nu$ ranges
from $1$ to $3/2$, while for the first-order transitions, $p=d=2$. Over $1\le p\le2$, the largest
error among the six models is $1.97\%$ (Potts $q=5$ at $p=1$), and for five of the six models the
exact temperature lies within the range of $T_{c,\mathrm{CF}}^\infty(p)$.
For Ising, the estimate rises from $2.2413$ at $p=1$ to $2.3082$ at $p=2$,
crossing the exact value $2.2692$.

The sensitivity to $p$ varies across models. At $p=0.6$, the Ising error is $5.19\%$. At $p=3.0$, the error is $2.68\%$ for Ising
but only $0.26\%$ for Potts $q=5$ and $0.64\%$ for $q=6$.
Over the size range $L=16$--$32$, several choices of $p$ can thus
yield a transition temperature close to the exact value. Agreement
in $T_c^\infty$ alone cannot identify the shift exponent.

\par\addvspace{8pt}
\noindent\begin{minipage}{\textwidth}
\makeatletter\def\@captype{figure}%
\def\fnum@figure{\figurename~\thefigure}\makeatother
\centering
\includegraphics[width=\textwidth]{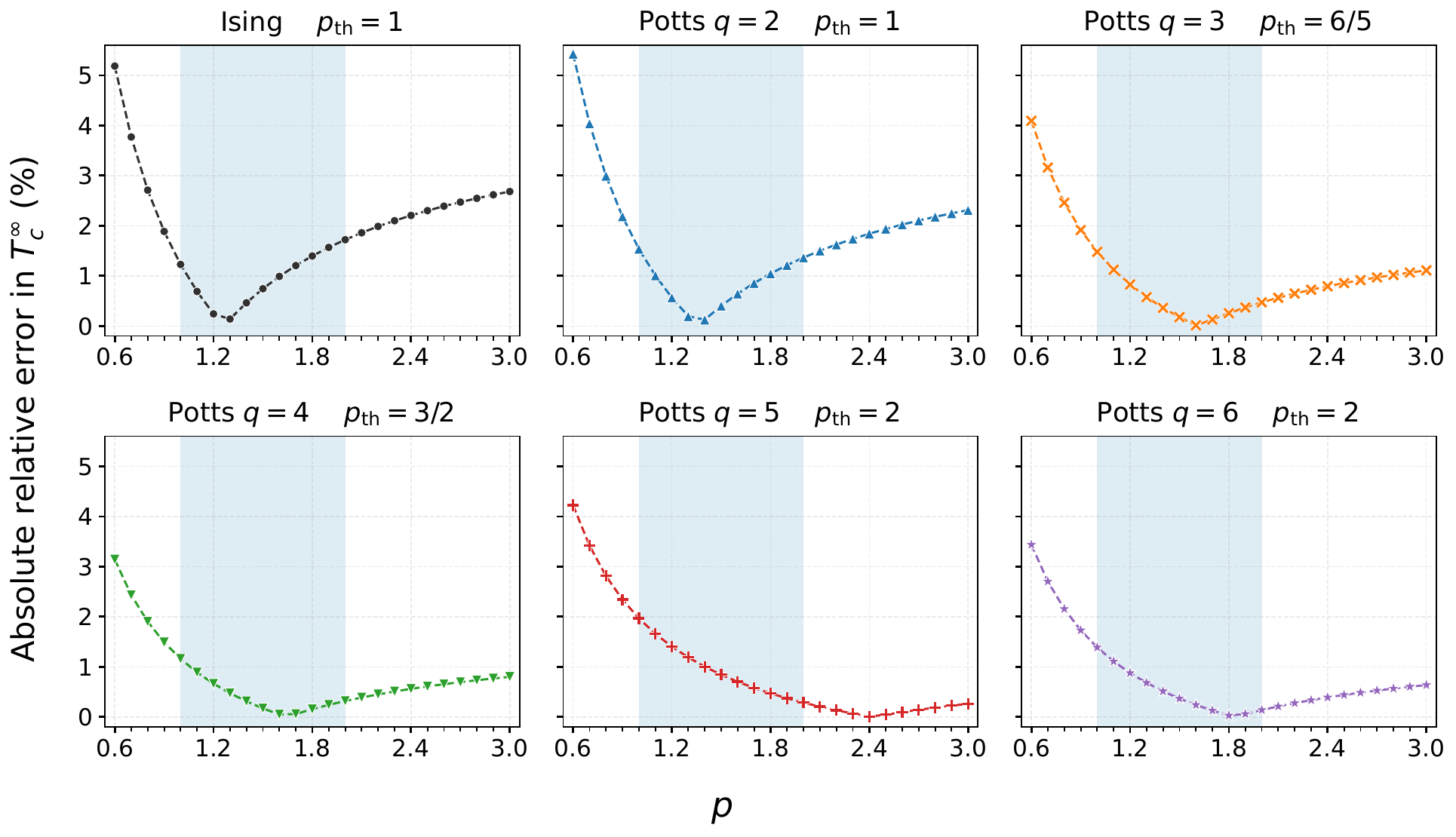}
\caption{Absolute relative error
$100|T_{c,\mathrm{CF}}^\infty(p)-T_c^{\mathrm{ex}}|/T_c^{\mathrm{ex}}$
in the CatFlow transition temperature for Ising and Potts $q=2$--$6$.
Each point is a fit to Eq.~\eqref{eq:trial-shift-fit} at fixed $p$. All six models use $L^{-p}$ without logarithmic corrections.
Panel titles give $p_{\mathrm{th}}$ for reference. The shaded band indicates the common range of trial exponents, $1\le p\le2$. See Secs.~\ref{back:tc-scan} and~\ref{sec:discussion-size}.}
\label{fig:tc-shift-sensitivity}
\end{minipage}\par\addvspace{10pt}

\twocolumngrid

\renewcommand{\bibfont}{\footnotesize}
\bibliography{refs}

@article{Potts1952,
  author = {Potts, R. B.},
  title = {Some generalized order-disorder transformations},
  journal = {Mathematical Proceedings of the Cambridge Philosophical Society},
  volume = {48},
  number = {1},
  pages = {106--109},
  year = {1952},
  doi = {10.1017/S0305004100027419}
}

@article{Baxter1973,
  author = {Baxter, R. J.},
  title = {{Potts} model at the critical temperature},
  journal = {Journal of Physics C: Solid State Physics},
  volume = {6},
  number = {23},
  pages = {L445--L448},
  year = {1973},
  doi = {10.1088/0022-3719/6/23/005}
}

@article{Wu1982,
  author = {Wu, F. Y.},
  title = {The {Potts} model},
  journal = {Reviews of Modern Physics},
  volume = {54},
  number = {1},
  pages = {235--268},
  year = {1982},
  doi = {10.1103/RevModPhys.54.235}
}

@misc{Lipman2023,
  author = {Lipman, Yaron and Chen, Ricky T. Q. and Ben-Hamu, Heli
            and Nickel, Maximilian and Le, Matt},
  title = {Flow Matching for Generative Modeling},
  year = {2023},
  eprint = {2210.02747},
  archivePrefix = {arXiv},
  primaryClass = {cs.LG},
  doi = {10.48550/arXiv.2210.02747}
}

@inproceedings{Eijkelboom2024,
  author = {Eijkelboom, Floor and Bartosh, Grigory and Naesseth, Christian A.
            and Welling, Max and van de Meent, Jan-Willem},
  title = {Variational Flow Matching for Graph Generation},
  booktitle = {Advances in Neural Information Processing Systems},
  volume = {37}, year = {2024},
  doi = {10.52202/079017-0374},
  url = {https://papers.nips.cc/paper_files/paper/2024/hash/15b780350b302a1bf9a3bd273f5c15a4-Abstract-Conference.html}
}

@article{FerrenbergLandau1991,
  author = {Ferrenberg, Alan M. and Landau, D. P.},
  title = {Critical behavior of the three-dimensional {Ising} model: A high-resolution {Monte Carlo} study},
  journal = {Physical Review B}, volume = {44}, pages = {5081},
  year = {1991}, doi = {10.1103/PhysRevB.44.5081}
}

@article{SalasSokal1997,
  author = {Salas, Jes{\'u}s and Sokal, Alan D.},
  title = {Logarithmic Corrections and Finite-Size Scaling in the Two-Dimensional 4-State {Potts} Model},
  journal = {Journal of Statistical Physics}, volume = {88},
  pages = {567--615}, year = {1997},
  doi = {10.1023/B:JOSS.0000015164.98296.85},
  eprint = {hep-lat/9607030}, archivePrefix = {arXiv}
}

@article{Lin1991,
  author = {Lin, Jianhua},
  title = {Divergence measures based on the {Shannon} entropy},
  journal = {IEEE Transactions on Information Theory},
  volume = {37}, number = {1}, pages = {145--151}, year = {1991},
  doi = {10.1109/18.61115}
}

@article{FisherBarber1972,
  title = {Scaling Theory for Finite-Size Effects in the Critical Region},
  author = {Fisher, Michael E. and Barber, Michael N.},
  journal = {Phys. Rev. Lett.},
  volume = {28},
  issue = {23},
  pages = {1516--1519},
  numpages = {0},
  year = {1972},
  month = {Jun},
  publisher = {American Physical Society},
  doi = {10.1103/PhysRevLett.28.1516},
  url = {https://link.aps.org/doi/10.1103/PhysRevLett.28.1516}
}

@article{WuMcCoyTracyBarouch1976,
  author = {Wu, Tai Tsun and McCoy, Barry M. and Tracy, Craig A. and Barouch, Eytan},
  title = {Spin-spin correlation functions for the two-dimensional {Ising} model: Exact theory in the scaling region},
  journal = {Physical Review B},
  volume = {13}, number = {1}, pages = {316--374}, year = {1976},
  doi = {10.1103/PhysRevB.13.316}
}

@article{Rancon2026,
  author = {Ran{\c{c}}on, Adam and Ran{\c{c}}on, Ulysse and Ivek, Tomislav and Balog, Ivan},
  title = {Dreaming up scale invariance via inverse renormalization group},
  journal = {Physical Review E},
  volume = {113}, number = {5}, pages = {055302}, year = {2026},
  doi = {10.1103/3njc-5tlx}
}

@article{Tuo2025,
  author = {Tuo, Ping and Zeng, Zezhu and Chen, Jiale and Cheng, Bingqing},
  title = {Scalable Multitemperature Free Energy Sampling of Classical {Ising} Spin States},
  journal = {Journal of Chemical Theory and Computation},
  volume = {21},
  number = {22},
  pages = {11427--11435},
  year = {2025},
  doi = {10.1021/acs.jctc.5c01248}
}

@article{LeeWang2026,
  author = {Lee, Qian-Rui and Wang, Daw-Wei},
  title = {Efficient identification of critical regions via flow matching-based {Monte Carlo} initialization},
  journal = {Machine Learning: Science and Technology}, volume = {7},
  pages = {045059}, year = {2026}, doi = {10.1088/2632-2153/ae9690}
}

@article{Onsager1944,
  author = {Onsager, Lars},
  title = {Crystal Statistics. {I}. A Two-Dimensional Model with an Order-Disorder Transition},
  journal = {Physical Review}, volume = {65}, pages = {117--149},
  year = {1944}, doi = {10.1103/PhysRev.65.117}
}

@article{Binder1981,
  author = {Binder, K.},
  title = {Finite size scaling analysis of {Ising} model block distribution functions},
  journal = {Zeitschrift f{\"u}r Physik B Condensed Matter},
  volume = {43}, pages = {119--140}, year = {1981},
  doi = {10.1007/BF01293604}
}

@article{Efron1979,
  author = {Efron, B.},
  title = {Bootstrap Methods: Another Look at the Jackknife},
  journal = {The Annals of Statistics}, volume = {7}, number = {1},
  pages = {1--26}, year = {1979}, doi = {10.1214/aos/1176344552}
}

@article{Challa1986,
  author = {Challa, Murty S. S. and Landau, D. P. and Binder, K.},
  title = {Finite-size effects at temperature-driven first-order transitions},
  journal = {Physical Review B}, volume = {34}, pages = {1841--1852},
  year = {1986}, doi = {10.1103/PhysRevB.34.1841}
}

@article{Torlai2016,
  author = {Torlai, Giacomo and Melko, Roger G.},
  title = {Learning thermodynamics with {Boltzmann} machines},
  journal = {Physical Review B}, volume = {94}, pages = {165134},
  year = {2016}, doi = {10.1103/PhysRevB.94.165134}
}

@misc{LeeIsing2024,
  author = {Lee, Brian H. and Nykiel, Kat and Hallberg, Ava E.
            and Rider, Brice and Strachan, Alejandro},
  title = {Thermodynamic Fidelity of Generative Models for {Ising} System},
  year = {2024}, eprint = {2412.03764}, archivePrefix = {arXiv},
  primaryClass = {cond-mat.stat-mech}, doi = {10.48550/arXiv.2412.03764}
}

@article{Efthymiou2019,
  author = {Efthymiou, Stavros and Beach, Matthew J. S. and Melko, Roger G.},
  title = {Super-resolving the {Ising} model with convolutional neural networks},
  journal = {Physical Review B}, volume = {99}, pages = {075113},
  year = {2019}, doi = {10.1103/PhysRevB.99.075113}
}

@article{SalasSokal2000,
  author = {Salas, Jes{\'u}s and Sokal, Alan D.},
  title = {Universal Amplitude Ratios in the Critical Two-Dimensional {Ising} Model on a Torus},
  journal = {Journal of Statistical Physics},
  volume = {98}, pages = {551--588}, year = {2000},
  doi = {10.1023/A:1018611122166},
  eprint = {cond-mat/9904038}, archivePrefix = {arXiv}
}

@inproceedings{Ronneberger2015,
  author = {Ronneberger, Olaf and Fischer, Philipp and Brox, Thomas},
  title = {{U-Net}: Convolutional Networks for Biomedical Image Segmentation},
  booktitle = {Medical Image Computing and Computer-Assisted Intervention -- MICCAI 2015},
  pages = {234--241},
  year = {2015},
  publisher = {Springer},
  doi = {10.1007/978-3-319-24574-4_28},
  eprint = {1505.04597},
  archivePrefix = {arXiv}
}

@misc{Torchdiffeq,
  author = {Chen, Ricky T. Q.},
  title = {{torchdiffeq}},
  year = {2018},
  howpublished = {Software},
  url = {https://github.com/rtqichen/torchdiffeq},
  note = {Fixed-grid solvers: third-order Heun and fourth-order Runge--Kutta}
}

@article{Yang1952,
  author = {Yang, C. N.},
  title = {The Spontaneous Magnetization of a Two-Dimensional {Ising} Model},
  journal = {Physical Review}, volume = {85}, pages = {808--816},
  year = {1952}, doi = {10.1103/PhysRev.85.808}
}

@article{XuSalasDeng2025,
  author = {Xu, Yihao and Salas, Jes{\'u}s and Deng, Youjin},
  title = {Finite-Size Corrections from the Subleading Magnetic Scaling Field for the {Ising} and {Potts} Models in Two Dimensions},
  journal = {Entropy}, volume = {27}, number = {4}, pages = {418},
  year = {2025}, doi = {10.3390/e27040418},
  eprint = {2503.07117}, archivePrefix = {arXiv}
}

@inproceedings{Vaswani2017,
 author = {Vaswani, Ashish and Shazeer, Noam and Parmar, Niki and Uszkoreit, Jakob and Jones, Llion and Gomez, Aidan N. and Kaiser, Lukasz and Polosukhin, Illia},
 title = {Attention Is All You Need},
 booktitle = {Advances in Neural Information Processing Systems},
 volume = {30}, year = {2017}, eprint = {1706.03762}, archivePrefix = {arXiv}
}

@inproceedings{Heo2024,
 author = {Heo, Byeongho and Park, Song and Han, Dongyoon and Yun, Sangdoo},
 title = {Rotary Position Embedding for Vision Transformer},
 booktitle = {European Conference on Computer Vision}, year = {2024},
 eprint = {2403.13298}, archivePrefix = {arXiv}
}

@inproceedings{Shi2016,
 author = {Shi, Wenzhe and Caballero, Jose and Husz{\'a}r, Ferenc and Totz, Johannes and Aitken, Andrew P. and Bishop, Rob and Rueckert, Daniel and Wang, Zehan},
 title = {Real-Time Single Image and Video Super-Resolution Using an Efficient Sub-Pixel Convolutional Neural Network},
 booktitle = {Proceedings of the IEEE Conference on Computer Vision and Pattern Recognition},
 year = {2016}, pages = {1874--1883}, eprint = {1609.05158}, archivePrefix = {arXiv}
}

@book{deBoor2001,
  author = {de Boor, Carl},
  title = {A Practical Guide to Splines},
  edition = {Revised},
  series = {Applied Mathematical Sciences}, volume = {27},
  publisher = {Springer}, address = {New York}, year = {2001},
  isbn = {9780387953663},
  url = {https://link.springer.com/book/9780387953663}
}

@inproceedings{LoshchilovHutter2019,
  author = {Loshchilov, Ilya and Hutter, Frank},
  title = {Decoupled Weight Decay Regularization},
  booktitle = {International Conference on Learning Representations},
  year = {2019},
  eprint = {1711.05101},
  archivePrefix = {arXiv},
  url = {https://arxiv.org/abs/1711.05101}
}

@inproceedings{LoshchilovHutter2017,
  author = {Loshchilov, Ilya and Hutter, Frank},
  title = {{SGDR}: Stochastic Gradient Descent with Warm Restarts},
  booktitle = {International Conference on Learning Representations},
  year = {2017},
  eprint = {1608.03983},
  archivePrefix = {arXiv},
  url = {https://arxiv.org/abs/1608.03983}
}

@article{Bakr2009,
  author = {Bakr, Waseem S. and Gillen, Jonathon I. and Peng, Amy
            and F{\"o}lling, Simon and Greiner, Markus},
  title = {A quantum gas microscope for detecting single atoms in a {Hubbard}-regime optical lattice},
  journal = {Nature}, volume = {462}, pages = {74--77}, year = {2009},
  doi = {10.1038/nature08482}
}

@article{Mazurenko2017,
  author = {Mazurenko, Anton and Chiu, Christie S. and Ji, Geoffrey
            and Parsons, Maxwell F. and Kan{\'a}sz-Nagy, M{\'a}rton
            and Schmidt, Richard and Grusdt, Fabian and Demler, Eugene
            and Greif, Daniel and Greiner, Markus},
  title = {A cold-atom {Fermi--Hubbard} antiferromagnet},
  journal = {Nature}, volume = {545}, pages = {462--466}, year = {2017},
  doi = {10.1038/nature22362}
}

@article{Ebadi2021,
  author = {Ebadi, Sepehr and Wang, Tout T. and Levine, Harry
            and Keesling, Alexander and Semeghini, Giulia and Omran, Ahmed
            and Bluvstein, Dolev and Samajdar, Rhine and Pichler, Hannes
            and Ho, Wen Wei and Choi, Soonwon and Sachdev, Subir
            and Greiner, Markus and Vuleti{\'c}, Vladan and Lukin, Mikhail D.},
  title = {Quantum phases of matter on a 256-atom programmable quantum simulator},
  journal = {Nature}, volume = {595}, pages = {227--232}, year = {2021},
  doi = {10.1038/s41586-021-03582-4}
}

@article{Wang2006,
  author = {Wang, R. F. and Nisoli, C. and Freitas, R. S. and Li, J.
            and McConville, W. and Cooley, B. J. and Lund, M. S.
            and Samarth, N. and Leighton, C. and Crespi, V. H.
            and Schiffer, P.},
  title = {Artificial `spin ice' in a geometrically frustrated lattice of nanoscale ferromagnetic islands},
  journal = {Nature}, volume = {439}, pages = {303--306}, year = {2006},
  doi = {10.1038/nature04447}
}

@article{Carrasquilla2017,
  author = {Carrasquilla, Juan and Melko, Roger G.},
  title = {Machine learning phases of matter},
  journal = {Nature Physics}, volume = {13}, pages = {431--434},
  year = {2017}, doi = {10.1038/nphys4035}
}

@article{Bohrdt2019,
  author = {Bohrdt, Annabelle and Chiu, Christie S. and Ji, Geoffrey and Xu, Muqing
            and Greif, Daniel and Greiner, Markus and Demler, Eugene and Grusdt, Fabian and Knap, Michael},
  title = {Classifying snapshots of the doped {Hubbard} model with machine learning},
  journal = {Nature Physics}, volume = {15}, pages = {921--924},
  year = {2019}, doi = {10.1038/s41567-019-0565-x}
}

@article{Miles2023,
  author = {Miles, Cole and Samajdar, Rhine and Ebadi, Sepehr and Wang, Tout T.
            and Pichler, Hannes and Sachdev, Subir and Lukin, Mikhail D.
            and Greiner, Markus and Weinberger, Kilian Q. and Kim, Eun-Ah},
  title = {Machine learning discovery of new phases in programmable quantum simulator snapshots},
  journal = {Physical Review Research}, volume = {5}, pages = {013026},
  year = {2023}, doi = {10.1103/PhysRevResearch.5.013026}
}

@article{Singh2021,
  author = {Singh, Japneet and Scheurer, Mathias S. and Arora, Vipul},
  title = {Conditional generative models for sampling and phase transition indication in spin systems},
  journal = {SciPost Physics}, volume = {11}, pages = {043},
  year = {2021}, doi = {10.21468/SciPostPhys.11.2.043}
}

@article{Kumar2025,
  author = {Kumar, Abhishek and Bishnu, Partha Sarathi and Deb, Debabrata},
  title = {Temperature-conditioned deep generative framework for scalable {Ising} spin configuration synthesis with physics-informed constraints},
  journal = {Physical Review E}, volume = {112}, pages = {035316},
  year = {2025}, doi = {10.1103/7qbv-4y2s}
}

@article{ShiinaInverse2021,
  author = {Shiina, Kenta and Mori, Hiroyuki and Tomita, Yusuke and Lee, Hwee Kuan and Okabe, Yutaka},
  title = {Inverse renormalization group based on image super-resolution using deep convolutional networks},
  journal = {Scientific Reports}, volume = {11}, pages = {9617},
  year = {2021}, doi = {10.1038/s41598-021-88605-w}
}

@article{Metropolis1953,
  author = {Metropolis, Nicholas and Rosenbluth, Arianna W. and Rosenbluth, Marshall N.
            and Teller, Augusta H. and Teller, Edward},
  title = {Equation of state calculations by fast computing machines},
  journal = {The Journal of Chemical Physics}, volume = {21}, pages = {1087--1092},
  year = {1953}, doi = {10.1063/1.1699114}
}

@article{FerrenbergSwendsen1988,
  author = {Ferrenberg, Alan M. and Swendsen, Robert H.},
  title = {New {Monte Carlo} technique for studying phase transitions},
  journal = {Physical Review Letters}, volume = {61}, pages = {2635},
  year = {1988}, doi = {10.1103/PhysRevLett.61.2635}
}

@article{FerrenbergSwendsen1989,
  author = {Ferrenberg, Alan M. and Swendsen, Robert H.},
  title = {Optimized {Monte Carlo} data analysis},
  journal = {Physical Review Letters}, volume = {63}, pages = {1195},
  year = {1989}, doi = {10.1103/PhysRevLett.63.1195}
}

@article{Bairey2019,
  author = {Bairey, Eyal and Arad, Itai and Lindner, Netanel H.},
  title = {Learning a Local {Hamiltonian} from Local Measurements},
  journal = {Physical Review Letters},
  volume = {122},
  pages = {020504},
  year = {2019},
  doi = {10.1103/PhysRevLett.122.020504}
}

@article{Cooper1982,
  author  = {Cooper, Fred and Freedman, Bruce and Preston, Dale},
  title   = {Solving $\phi^4_{1,2}$ field theory with {M}onte {C}arlo},
  journal = {Nuclear Physics B},
  volume  = {210},
  number  = {2},
  pages   = {210--228},
  year    = {1982},
  doi     = {10.1016/0550-3213(82)90240-1}
}

@article{White1992,
  author  = {White, Steven R.},
  title   = {Density matrix formulation for quantum renormalization groups},
  journal = {Physical Review Letters},
  volume  = {69},
  pages   = {2863--2866},
  year    = {1992},
  doi     = {10.1103/PhysRevLett.69.2863}
}
\end{document}